\documentclass[10pt,twocolumn,superscriptaddress,aps,prd,amsmath,amssymb,nofootinbib,floatfix,preprintnumbers]{revtex4-2}
\usepackage{iftex,ifpdf}
\ifpdf
  \usepackage{graphicx,xcolor}
\else
  \ifXeTeX
    \usepackage{graphicx,xcolor}
  \else
    \usepackage[dvipdfmx]{graphicx,xcolor}
    \PassOptionsToPackage{dvipdfmx}{hyperref}
  \fi
\fi
\graphicspath{{./}{figures/}{PRD/}{PRD/figures/}}
\usepackage{bm,booktabs,mathtools,placeins,mathrsfs,overpic}
\usepackage[bookmarks=true,bookmarksopen=true,bookmarksopenlevel=2,pdfpagemode=UseOutlines,colorlinks=true,linkcolor=blue,citecolor=blue,urlcolor=blue]{hyperref}

\numberwithin{equation}{section}
\renewcommand{\theequation}{\arabic{section}.\arabic{equation}}
\newcommand{\Mp}{M_{\rm Pl}}
\newcommand{\cF}{\mathcal F}
\newcommand{\cG}{\mathcal G}
\allowdisplaybreaks
\hypersetup{
pdftitle={Overtone excitation and ringdown of dyonic axion black holes},
pdfauthor={Jialun Zhao, Antonio De Felice, Shinji Tsujikawa},
pdfsubject={Einstein-Maxwell-axion quasinormal excitation and ringdown}}

\ifXeTeX
  \makeatletter
  \newbox\reviewoutlinebox
  \let\reviewreadbookmarks\ReadBookmarks
  \def\ReadBookmarks{%
    \global\setbox\reviewoutlinebox=\hbox{\reviewreadbookmarks}%
    \AtBeginShipoutFirst{%
      \unhbox\reviewoutlinebox}}
  \makeatother
\fi

\begin{document}

\preprint{YITP-26-188, WUCG-26-15}

\title{Overtone excitation and ringdown of dyonic axion black holes}

\author{Jialun Zhao}
\email{zhao@asagi.waseda.jp}
\affiliation{Department of Physics, Waseda University,
3-4-1 Okubo, Shinjuku, Tokyo 169-8555, Japan}
\author{Antonio De Felice}
\email{antonio.defelice@yukawa.kyoto-u.ac.jp}
\affiliation{Center for Gravitational Physics and Quantum Information,
Yukawa Institute for Theoretical Physics, Kyoto University, Kyoto 606-8502, Japan}
\author{Shinji Tsujikawa}
\email{tsujikawa@waseda.jp}
\affiliation{Department of Physics, Waseda University,
3-4-1 Okubo, Shinjuku, Tokyo 169-8555, Japan}

\begin{abstract}
We study quasinormal mode (QNM) excitation and gravitational radiation
from static dyonic black holes in Einstein--Maxwell--axion theory
with a massless axion. We compute the frequencies and complex
excitation coefficients of the fundamental mode and first two
overtones in all five quadrupolar families. For prescribed initial
data, the residues of the retarded Green function determine the
QNM amplitudes and phases without waveform fitting.
For a Gaussian pulse in the initial axion velocity, we fix the
charge-to-mass ratio at $Q/M=0.6$ and the dimensionless axion--photon
coupling at $\bar g=5$. At magnetic fraction $\eta=0.4$, we compare
the reconstructed early ringdown at a finite radius with direct time evolution.
Adding both overtones reduces the joint relative error from
$14.88\%$ to $1.24\%$ for the two gravitational master fields and
from $15.38\%$ to $1.31\%$ for the two metric amplitudes.
The improvement depends on the time window and pulse profile.
Over the same retarded-time interval, the reconstructed gravitational
energy at future null infinity is $0.63\%$ below our reference
time-domain estimate.
Destructive interference reduces this energy to about one fifth
of the sum of the individual mode energies.
The axion pulse excites even-parity gravitational radiation only
when both electric and magnetic charges are present.
Near the purely electric limit, the even-parity waveform scales linearly
with $\eta$ and its energy scales quadratically, as confirmed by
time-domain evolutions.
For the prompt response and ringdown combined, increasing the
magnetic fraction can shift the dominant contribution to the
gravitational-wave energy from odd to even parity while changing
the total energy only slightly.
\end{abstract}

\maketitle

\section{Introduction}
\label{sec:introduction}

Gravitational-wave observations of binary black hole (BH) mergers probe the nature of gravity in the strong-field regime \cite{LIGOScientific:2016aoc}. 
During ringdown, the remnant relaxes through damped oscillations associated 
with quasinormal modes (QNMs) \cite{Vishveshwara:1970scattering,Nollert:1999ji,Berti:2009kk,Konoplya:2011qq}.
The QNM frequencies of a Kerr BH depend only on its mass and spin
\cite{Teukolsky:1973perturbations,Leaver:1985ax}. Measurements of multiple
modes can therefore test the Kerr nature of the remnant
\cite{Dreyer:2004spectroscopy,BertiCardosoWill:2006spectroscopy}.
While the late ringdown of GW150914 was consistent with the least-damped
Kerr mode \cite{LIGO:2016tests}, GW250114 enabled a spectroscopic test
involving the dominant quadrupolar mode and its first overtone
\cite{LVK:2026GW250114}. BH spectroscopy can also probe additional fields
that affect the background and its perturbations \cite{Berti:2026spectroscopy}.

Overtones generally decay faster than fundamental modes but can contribute
significantly to the early ringdown, as shown by fits to numerical-relativity
waveforms near the signal peak \cite{Giesler:2019overtones,Cook:2020fits,FortezaMourier:2021overtones}.
The perturbation equations and boundary conditions on a given background
fix the QNM frequencies. The amplitudes and phases also depend on the
initial perturbation or source
\cite{Lim:2019modecontent,DellaRocca:2026excitation,Dorband:2006excitation}.
Extracting these quantities from waveform fits can be sensitive to the
fitting interval, the number of modes, and contributions not described by
linear QNMs \cite{Nee:2023overtones,Baibhav:2023agnostic,Zhu:2024transients,Giesler:2025nonlinear}.
Examples include the sensitivity of the evidence for an overtone
in GW150914 to the start time \cite{Isi:2019,Cotesta:2022} and
the presence of nonlinear modes in merger simulations
\cite{Cheung:2023NL,Mitman:2023NL}.
A complementary approach calculates excitation coefficients directly for
prescribed initial data and tests the resulting QNM waveforms against
independent time-domain solutions \cite{Zhang:2013excitation,OshitaCardoso:2025reconstruction,KubotaMotohashi:2026extraction}.

In this approach, the poles of the retarded Green function give the QNM
frequencies, while their residues determine the response to a prescribed
source \cite{Leaver:1986gd,SunPrice:1988excitation,Berti:2006excitation}.
Excitation factors characterize the residues in a chosen normalization.
The excitation coefficient of a mode also depends on the overlap with
the source and on the projection onto the observed field.
Such calculations have been performed for Schwarzschild
\cite{Andersson:1995excitation} and Kerr BHs
\cite{Berti:2006excitation,Zhang:2013excitation,Oshita:2021ef,Lo:2025ef}
and extended beyond general relativity \cite{Silva:2024excitation}.
Related bilinear formulations exist for Kerr perturbations
\cite{Green:2023currents}. A finite QNM sum omits higher modes
as well as contributions from other parts of the
inverse-frequency contour, including prompt propagation and late-time
tails \cite{Leaver:1986gd,Andersson:1997evolution,CasalsOttewill:2012branchcut}.

In theories with coupled gravitational and matter perturbations, an initial
perturbation in one field can excite QNMs that appear in other fields
\cite{McManus:2019qnm,Takahashi:2025resonance}.
Their excitation involves the matrix structure of the Green function
\cite{Macedo:2026coupledExcitation}. A related calculation with an
external source concerns the radiation from a plunging particle in
massive gravity \cite{OuldElHadj:2025massive}. Even when individual modes are strongly
excited, their superposition can yield a small waveform because of destructive
interference \cite{OshitaBertiCardoso:2025destructive}. Breaking odd--even
isospectrality can also affect gravitational-wave polarizations
\cite{Silva:2026isospectrality}.

An example of coupled perturbations is the electrically charged
Reissner--Nordstr\"om (RN) BH, for which gravitational and electromagnetic
perturbations mix within each parity sector. Gauge-invariant combinations
of the fields obey decoupled master equations
\cite{Zerilli:1974ai,Moncrief:1974gw,Moncrief:1974ng,Moncrief:1975sb,Chandrasekhar:1979RN}.
The higher overtones depend nontrivially on charge near
extremality \cite{Onozawa:1995vu,Andersson:1996xw}. At zero charge, the
two families reduce to the Schwarzschild gravitational and electromagnetic
modes \cite{Leaver:1990zz}, with the gravitational perturbations governed by
the Regge--Wheeler and Zerilli equations \cite{Regge:1957td,Zerilli:1970se}.

Magnetically charged BHs are motivated by magnetic monopoles
\cite{tHooft:1974monopole} and have been studied in connection with strong
magnetic fields and the Standard Model \cite{Maldacena:2020skw,Bai:2020spd,Bai:2020ezy}.
In Einstein--Maxwell theory, electric--magnetic duality relates dyonic RN
solutions with the same mass and total charge. Even though magnetic charge
mixes the conventional parity sectors, the QNM frequencies do not depend
on the electric-to-magnetic charge ratio at fixed mass and total charge
\cite{Pereniguez:2023wxf,DeFelice:2023rra}.

The axion--photon coupling breaks this duality. The QCD axion was introduced
to solve the strong CP problem \cite{Peccei:1977hh,Weinberg:1977ma,Wilczek:1977pj}.
Light axions are dark matter candidates \cite{Preskill:1982cy,Abbott:1982af,Dine:1982ah},
and axion-like particles can arise from string compactifications
\cite{Svrcek:2006yi,Arvanitaki:2009fg}. 
In Einstein--Maxwell--axion (EMA) theory, the axion interacts with the electromagnetic field through a coupling proportional to the scalar product of the electric and magnetic fields.
For a massless
axion vanishing at infinity, the purely electric background is RN, but the
axion perturbation couples to the odd-parity gravitational and electromagnetic
fields \cite{Boskovic:2018lkj}. In the dyonic case the electromagnetic fields
source a nonzero axion profile \cite{Lee:1991jw,Campbell:1991hair,Filippini:2019cqk,Fernandes:2019kmh}.
The reduced quadratic action and charge-dependent QNM spectrum were studied in
Ref.~\cite{DeFelice:2024axionQNM}. Reference~\cite{Zhao:2026dyonic} formulated
the five-field perturbation equations, calculated the fundamental frequencies,
and showed that odd--even isospectrality is broken even for purely electric
BHs. On a generic dyonic background, all five fields couple, so
an axion pulse can excite both parities of gravitational radiation.
Parity mixing on dyonic backgrounds also occurs in a broader class
of scalar--vector--tensor theories \cite{Taniguchi:2025dyonic}.

For the three-field odd sector of electric EMA BHs,
Ref.~\cite{Takahashi:2025resonance} calculated frequencies through the second
overtone and studied enhanced fundamental-mode excitation factors near
avoided crossings. Reference~\cite{Takahashi:2026ringdown} examined the
source-dependent excitation and interference of the three fundamental
modes near avoided crossings.
These three-field calculations leave open how overtones affect
the waveform and energy when magnetic charge couples the two
parity sectors.

We address this question for static, nonextremal BHs in minimal EMA
theory with a massless axion. Using the reduced action of
Ref.~\cite{Zhao:2026dyonic}, we express the Green-matrix residues in
terms of the frequency derivative of a radial matching matrix.
We first test the reconstruction on the electric benchmark of
Ref.~\cite{Takahashi:2026ringdown}. At a fixed charge-to-mass ratio, we use spectral collocation
on six backgrounds to compute the fundamental mode and first two
overtones in all five quadrupolar families. We check their frequencies
and excitation coefficients by direct radial matching.

We prescribe a Gaussian initial velocity in one field at a
time, keeping the dimensionless initial energy fixed. We compare
the resulting QNM waveforms with direct time evolutions without
fitting amplitudes, phases, or time shifts. We focus on an axion pulse to isolate the effect of
magnetic charge. Charge reversals constrain the radiation in both
parities, and an expansion about the electric RN solution predicts the
leading even-parity waveform. We test this prediction and examine
how interference among the excited modes affects the energy radiated
to future null infinity during early ringdown. We assess the waveforms and energies
separately because different waveforms can yield similar integrals
of the squared time derivative. Finally, we
include the prompt response in the time-domain calculation to
determine how much of the initial energy reaches infinity as
gravitational radiation in each parity.

Sections~\ref{sec:background} and~\ref{sec:response} present the theory,
perturbations, and excitation formalism. Section~\ref{sec:electric} tests
the electric benchmark, Sec.~\ref{sec:dyonic} studies dyonic excitation and
the first-order magnetic response, and Sec.~\ref{sec:waveforms} examines
waveform reconstruction, interference, and energy conversion. We conclude
in Sec.~\ref{sec:conclusions}. Appendices~\ref{app:metricflux}
and~\ref{app:localenergy} derive the radiative metric amplitudes and
the initial pulse normalization, respectively.
Appendix~\ref{app:residuecalculation} explains how we compute the
QNM frequencies, eigenfunctions, and pole residues. Appendix~\ref{app:numericalchecks}
tests the accuracy of the frequencies, excitation coefficients,
waveforms, and radiated energies. Appendix~\ref{app:paritycovariance}
derives the consequences of reversing either charge and the background
variations that drive the leading even-parity waveform.
We use $\hbar=c=1$ and signature $(-,+,+,+)$.

\section{Theory, background, and perturbations}
\label{sec:background}

\subsection{Minimal Einstein--Maxwell--axion theory}
\label{sec:ematheory}

We consider EMA theory given by the action
\begin{equation}
 S=\int {\rm d}^4x\sqrt{-g_{\rm M}}\left[
 \frac{\Mp^2}{2}R-\frac12(\nabla\phi)^2+\cF+g\phi\cG\right],
 \label{eq:action}
\end{equation}
where $g_{\rm M}=\det(g_{\mu\nu})$ is the determinant of the
metric tensor $g_{\mu\nu}$, $R$ is the Ricci scalar,
$\Mp^2=(8\pi G_N)^{-1}$ is the squared reduced Planck mass
with Newton's gravitational constant $G_N$, $\phi$ is the axion field,
and $g$ is the axion--photon coupling constant. We use
$(\nabla\phi)^2=g^{\mu\nu}\partial_\mu\phi\,\partial_\nu\phi$,
with Greek indices running over all four spacetime coordinates.
The electromagnetic invariants are defined by
$\cF=-F_{\mu\nu}F^{\mu\nu}/4$ and
$\cG=-F_{\mu\nu}\widetilde F^{\mu\nu}/4$, where
$F_{\mu\nu}=\partial_\mu A_\nu-\partial_\nu A_\mu$
is the electromagnetic field-strength tensor and $A_\mu$ is the
vector potential. The dual of $F_{\mu\nu}$ is defined by
$\widetilde F^{\mu\nu}=-\varepsilon^{\mu\nu\rho\sigma}
F_{\rho\sigma}/(2\sqrt{-g_{\rm M}})$, where
$\varepsilon^{\mu\nu\rho\sigma}$ is the Levi-Civita symbol with
$\varepsilon^{tr\theta\varphi}=+1$.
We set the axion potential to zero. 
We specialize the theory of Ref.~\cite{Zhao:2026dyonic} to
vanishing nonlinear electrodynamics (NED) corrections.

For static and spherically symmetric BHs, we adopt the line element
\begin{equation}
 {\rm d}s^2=-Nh\,{\rm d}t^2+h^{-1}{\rm d}r^2+r^2{\rm d}\Omega_2^2,
 \label{eq:backgroundmetric}
\end{equation}
where $N$ and $h$ are functions of the areal radius $r$, and
${\rm d}\Omega_2^2={\rm d}\theta^2+\sin^2\theta\,{\rm d}\varphi^2$
is the line element on the unit two-sphere.
The background vector potential and axion field profiles are given by
\begin{equation}
 A_\mu {\rm d}x^\mu=A_0(r){\rm d}t-q_M\cos\theta\,{\rm d}\varphi,
 \qquad \phi=\phi(r),
 \label{eq:backgroundfields}
\end{equation}
where $q_M$ is the magnetic charge of the BH.
We denote the signed radial electric and magnetic fields in a local
static orthonormal frame by $E=A_0'/\sqrt N$ and $B=q_M/r^2$,
respectively, where a prime denotes differentiation with respect to $r$. With our dual-tensor convention, $\cG=-EB$.
The background equations following from Eq.~\eqref{eq:action} are
\begin{align}
 E&=\frac{q_E+gq_M\phi}{r^2},\qquad B=\frac{q_M}{r^2}, \label{eq:backgroundelectric}\\
 \frac{N'}{N}&=\frac{r\phi'^2}{\Mp^2}, \label{eq:backgroundlapse}\\
 h'&=\frac{1-h}{r}-\frac{r}{2\Mp^2}\left(E^2+B^2+h\phi'^2\right), \label{eq:backgroundh}\\
 (r^2h\sqrt N\,\phi')'&=gq_M\sqrt N E,
 \label{eq:backgroundsystem}
\end{align}
where $q_E$ is an integration constant corresponding to the electric
charge of the BH.

At the nonextremal event horizon $r=r_h$, we have $h(r_h)=0$.
Regularity of the axion field then requires
$\phi'_h=gq_ME_h/(r_h^2h'_h)$, where the subscript $h$ denotes
quantities evaluated at the horizon.
For asymptotically flat solutions, we impose $N\to1$ and $\phi\to0$
as $r\to\infty$. The geometric mass $M$ is determined from the
asymptotic expansion $h=1-2M/r+O(r^{-2})$.

We introduce the geometric total charge $Q$, the dimensionless
magnetic fraction $\eta$, and the dimensionless axion--photon coupling
$\bar g$ as
\begin{equation}
 Q=\frac{\sqrt{q_E^2+q_M^2}}{\sqrt2\Mp},\qquad
 \eta=\frac{q_M}{\sqrt{q_E^2+q_M^2}},\qquad \bar g=g\Mp.
 \label{eq:parameters}
\end{equation}
For the five-field sequence at $Q/M=0.6$, we set $r_h=\Mp=1$ and choose
the nonnegative electric-charge branch
$q_E=\sqrt{2}\Mp Q\sqrt{1-\eta^2}$.
For each value of $\eta$, we adjust $Q$ to keep $Q/M$ fixed, so that
$M/r_h$ can vary along a dyonic sequence.
We adopt the time dependence $e^{-i\omega t}$ for the QNMs and
report their dimensionless frequencies as $\Omega=M\omega$,
with $\operatorname{Im}\Omega<0$ for damped modes.

\subsection{Dynamical perturbation fields and quadratic action}
\label{sec:dynamicalfields}

We expand the metric and vector potential as
$g_{\mu\nu}=g^{\rm bg}_{\mu\nu}+\delta g_{\mu\nu}$ and
$A_\mu=A^{\rm bg}_\mu+\delta A_\mu$, where $\mathrm{bg}$ labels
the background fields in Eqs.~\eqref{eq:backgroundmetric} and
\eqref{eq:backgroundfields}. The full axion field is written as
$\phi_{\rm full}=\phi(r)+\delta\phi_{\rm full}$.
We expand the perturbations in spherical harmonics $Y_{\ell m}$,
where $\ell$ is the angular multipole number.
Since the radial equations are independent of the azimuthal number $m$,
we choose the real harmonic $Y_\ell\equiv Y_{\ell0}$ with $\ell\geq2$,
normalized as $\int |Y_\ell|^2{\rm d}\Sigma=1$, where ${\rm d}\Sigma=\sin\theta\,{\rm d}\theta\,{\rm d}\varphi$ is the solid-angle element. We define
$L=\ell(\ell+1)$ and write $Y=Y_\ell$.

For the metric decomposition, we use indices $a,c=t,r$ and $A,B=\theta,\varphi$ on the $(t,r)$
submanifold and the unit sphere, respectively. We denote their covariant
derivatives by $\nabla_a$ and $D_A$, the unit-sphere metric by
$\gamma_{AB}$, and its volume form by $\varepsilon_{AB}$, with
$\varepsilon_{\theta\varphi}=\sin\theta$. We define the odd vector harmonic $X_A=-\varepsilon_A{}^BD_BY$.
The even and odd tensor harmonics are
$Y_{AB}=D_AD_BY+(L/2)\gamma_{AB}Y$ and
$X_{AB}=(D_AX_B+D_BX_A)/2$, respectively. Both tensor harmonics
are trace-free with respect to $\gamma_{AB}$. Before fixing the metric gauge,
we denote the even part of the mixed components by
$(\delta g_{aA})_{\rm even}=j_aD_AY$, where $j_a(t,r)$ is a covector
on the $(t,r)$ submanifold.
Following the gauge choice of Ref.~\cite{Zhao:2026dyonic}, we write the nonvanishing independent
components of the metric perturbation as
\begin{equation}
 \begin{aligned}
 \delta g_{tt}&=NhH_0Y_\ell, &\delta g_{tr}&=H_1Y_\ell,\\
 \delta g_{rr}&=h^{-1}H_2Y_\ell, &\delta g_{r\theta}&=h_1^{\rm e}\partial_\theta Y_\ell,\\
 \delta g_{t\varphi}&=-\mathcal Q\sin\theta\,\partial_\theta Y_\ell,
 &\delta g_{r\varphi}&=-\mathcal W\sin\theta\,\partial_\theta Y_\ell .
 \end{aligned}
 \label{eq:metricperturbations}
\end{equation}
Here $H_0$, $H_1$, $H_2$, and $h_1^{\rm e}$ are even-parity metric amplitudes,
whereas $\mathcal Q$ and $\mathcal W$ are odd-parity metric amplitudes.
The metric amplitude $\mathcal Q$ is distinct from the background charge $Q$.
In this gauge, $(j_t,j_r)=(0,h_1^{\rm e})$, and the purely angular
metric perturbations vanish.
Using the $U(1)$
gauge freedom to remove the even angular vector perturbation, we write
\begin{equation}
 \begin{aligned}
 \delta A_t&=\delta A_0Y_\ell, &\delta A_r&=\delta A_1Y_\ell,\\
 \delta A_\varphi&=-\delta A\sin\theta\,\partial_\theta Y_\ell,
 &\delta\phi_{\rm full}&=\delta\phi\,Y_\ell .
 \end{aligned}
 \label{eq:matterperturbations}
\end{equation}
The amplitudes $\delta A_0$ and $\delta A_1$ belong to the even
vector sector, $\delta A$ to the odd vector sector, and $\delta\phi$
is the axion perturbation amplitude. All perturbation amplitudes
depend on $(t,r)$.

To eliminate the nondynamical perturbations from the quadratic action,
we introduce the combinations
\begin{align}
 V={}&\delta A_0'-\dot{\delta A}_1
 +\frac12 A_0'(H_0-H_2)
 -\frac{gq_M\sqrt N}{r^2}\delta\phi, \label{eq:auxelectric}\\
 \Psi={}&rH_2-Lh_1^{\rm e}, \label{eq:auxeven}\\
 \chi={}&r\dot{\mathcal W}-r\mathcal Q'+2\mathcal Q
 -\frac{2r\sqrt N E}{\Mp^2}\delta A, \label{eq:auxodd}
\end{align}
where a dot denotes differentiation with respect to $t$.
Here $V$ is a generalized electric perturbation containing the metric
and axion contributions, $\Psi$ is a combination of even-parity
metric perturbations, and $\chi$ is a combination of odd-parity metric
perturbations with an electromagnetic contribution. Following
Eq.~(B.38) of Ref.~\cite{Zhao:2026dyonic}, we use the five rescaled
dynamical fields
\begin{equation}
 \bm\psi=(\psi_1,\psi_2,\psi_3,\psi_4,\psi_5)^{\rm T}\,,
\end{equation}
where
\begin{align}
 \psi_1&=r^2V,&\psi_2&=\frac{r-r_h}{r}\Psi,&\psi_3&=r\delta\phi,
 \nonumber\\
 \psi_4&=\chi,&\psi_5&=\delta A\,.
 \label{eq:fixedfields}
\end{align}
The superscript ${\rm T}$ denotes the ordinary transpose. In the purely
electric limit, $\psi_1$ and $\psi_2$ carry the even electromagnetic
and gravitational degrees of freedom, $\psi_3$ the axion degree of
freedom, and $\psi_4$ and $\psi_5$ the odd gravitational and
electromagnetic degrees of freedom, respectively. Fields of a given
parity can remain coupled even in this limit. A mode of a given
parity can therefore contain several of these fields.
We use the asymptotically normalized time of Eq.~\eqref{eq:backgroundmetric}
throughout. If horizon integration gives a lapse $N_{\rm raw}$ with
$C_\infty=N_{\rm raw}(\infty)\ne1$, we set $t=\sqrt{C_\infty}\,t_{\rm raw}$
and $N=N_{\rm raw}/C_\infty$. Under this rescaling, Eqs.~\eqref{eq:auxelectric}
and~\eqref{eq:auxodd} give $V=V_{\rm raw}/\sqrt{C_\infty}$ and
$\chi=\chi_{\rm raw}/\sqrt{C_\infty}$, while $\Psi$, $\delta\phi$, and
$\delta A$ are unchanged. Appendix~\ref{app:metricflux} derives the
radiative metric amplitudes from these normalized fields.

We expand Eq.~\eqref{eq:action} to second order, integrate over
the angles, and eliminate the nondynamical perturbations. The
reduced action for the five fields is
\begin{align}
 S^{(2)}=\int {\rm d}t\,{\rm d}r\bigl[&
 \dot{\bm\psi}^{\rm T}\widehat K\dot{\bm\psi}
 +\bm\psi_r^{\rm T}\widehat G\bm\psi_r\nonumber\\
 &+2\bm\psi^{\rm T}\widehat C\bm\psi_r
 +\bm\psi^{\rm T}\widehat M\bm\psi\bigr].
 \label{eq:quadraticaction}
\end{align}
Here $\bm\psi_r\equiv\partial_r\bm\psi$. The $5\times5$ matrices
$\widehat K$, $\widehat G$, $\widehat C$, and $\widehat M$ are
obtained from the reduced action of Ref.~\cite{Zhao:2026dyonic}
in the field basis \eqref{eq:fixedfields}, with the NED corrections
set to zero. The kinetic matrix $\widehat K$, the radial-gradient
matrix $\widehat G$, and the mass matrix $\widehat M$ are symmetric,
whereas the matrix $\widehat C$ of mixed field and radial-derivative
terms need not be symmetric. For vanishing initial field
displacements, only the kinetic term contributes to the initial
canonical energy. Appendix~\ref{app:localenergy} uses this term to
normalize the velocity pulses of Sec.~\ref{sec:initialsources}.

We denote the integrand of Eq.~\eqref{eq:quadraticaction} by
$\mathcal L^{(2)}$. On the static background, the Euler--Lagrange
equations for $\bm\psi$, divided by two, take the form
\begin{align}
-\widehat K\ddot{\bm\psi}
-\partial_r(\widehat G\bm\psi_r+\widehat C^{\rm T}\bm\psi)
 +\widehat C\bm\psi_r+\widehat M\bm\psi=0\,.
 \label{eq:lineareom}
\end{align}
Using the background equations
\eqref{eq:backgroundelectric}--\eqref{eq:backgroundsystem},
we obtain the relation
\begin{equation}
 \widehat G=-v^2\widehat K,\qquad v=h\sqrt N.
 \label{eq:kineticidentity}
\end{equation}
This relation holds exactly for $\ell\geq2$ in the minimal EMA theory.

We introduce the tortoise coordinate $r_*$ by
\begin{equation}
\frac{{\rm d} r_*}{{\rm d}r}=v^{-1}
=\frac{1}{h \sqrt{N}}\,,
\label{eq:tortoisecoordinate}
\end{equation}
and denote differentiation with respect to $r_*$ by $\partial_*$. 
We separate the time and radial dependence as
\begin{equation}
 \bm\psi(t,r)=\bm\psi_\omega(r)e^{-i\omega t}.
 \label{eq:timedecomposition}
\end{equation}
Here $\bm\psi_\omega(r)$ is the radial profile at frequency $\omega$.
Substituting Eq.~\eqref{eq:timedecomposition} into
Eq.~\eqref{eq:lineareom}, expressing the radial derivatives in terms of
$\partial_*=v\partial_r$, and multiplying by $\widehat K^{-1}$,
we obtain the coupled radial perturbation equations
\begin{equation}
 \partial_*^2\bm\psi_\omega+\mathcal A\partial_*\bm\psi_\omega
 +(\omega^2\mathbf{1}_5+\mathcal B)\bm\psi_\omega=0,
 \label{eq:normalform}
\end{equation}
where $\mathbf{1}_5$ is the $5\times5$ identity matrix, and the matrices
$\mathcal A$ and $\mathcal B$ are given by
\begin{align}
 \mathcal A&=v\widehat G^{-1}
 (\widehat G'-\widehat C+\widehat C^{\rm T})-v'\mathbf{1}_5, \label{eq:firstderivativeA}\\
 \mathcal B&=-v^2\widehat G^{-1}
 [\widehat M-(\widehat C^{\rm T})'].
 \label{eq:AB}
\end{align}
In Eq.~\eqref{eq:normalform}, the coefficient of $\omega^2$ is the
identity matrix as a consequence of Eq.~\eqref{eq:kineticidentity}.
In the five-field calculation we retain the first-derivative
term $\mathcal A\partial_*\bm\psi_\omega$ and work in the basis
\eqref{eq:fixedfields}. In the electric benchmark of
Sec.~\ref{sec:electric} we use an equivalent symmetric potential,
transforming both the initial data and the output fields
consistently.

In the purely electric limit ($\eta=0$), the even-parity electromagnetic
and gravitational fields ($\psi_1,\psi_2$) decouple from the axion
and odd-parity gravitational and electromagnetic fields
($\psi_3,\psi_4,\psi_5$). When both charges and the axion--photon
coupling are nonzero, all five fields generally couple. We label the QNM
families by their limits on electric RN at $\bar g=0$. The labels
$g_{\rm e}$ and $e_{\rm e}$ denote the even gravitational and
electromagnetic families, $g_{\rm o}$ and $e_{\rm o}$ their odd
counterparts, and $a$ the scalar family. We distinguish the
isospectral RN modes by their parity eigenfunctions. We continue
each mode first in $\bar g$ at $\eta=0$ and then in $\eta$ at
fixed $\bar g$, keeping its family and overtone labels
$(\lambda,n)$, with $n=0$ for the fundamental. At nonzero $\eta$
the labels refer to the RN origin of a mode, which can contain
both parities.

\section{Excitation coefficients and prescribed initial data}
\label{sec:response}

We derive the response to prescribed initial velocities from the
poles of the retarded Green matrix. We then specify how we compare
the reconstructed waveforms with direct time evolution and extract
the gravitational radiation.

\subsection{Momentum matching and retarded residues}
\label{sec:momentummatching}

\textit{Homogeneous QNM matching.}---
The quadratic action~\eqref{eq:quadraticaction} defines the radial
half-momentum as a linear function of the field and its derivative,
\begin{equation}
 \bm\pi(\bm\psi)\equiv
 \frac12\frac{\partial\mathcal L^{(2)}}{\partial\bm\psi_r}
 =\widehat G\bm\psi_r+\widehat C^{\rm T}\bm\psi,
 \label{eq:halfmomentum}
\end{equation}
where $\bm\psi_r=\partial_r\bm\psi$, $\mathcal L^{(2)}$ is the
action density, and we have used the symmetry of $\widehat G$.
With the time dependence in Eq.~\eqref{eq:timedecomposition},
$\bm\pi(\bm\psi)=\bm\pi_\omega(r)e^{-i\omega t}$, where
$\bm\pi_\omega=\bm\pi(\bm\psi_\omega)$.
Equations~\eqref{eq:lineareom} and~\eqref{eq:halfmomentum} give ten
first-order radial equations for $(\bm\psi_\omega,\bm\pi_\omega)$
[Eqs.~\eqref{eq:fieldfirstorder} and~\eqref{eq:momentumfirstorder}
in Appendix~\ref{app:residuecalculation}].

For each boundary condition, we construct five linearly independent
solutions $\bm f_s^{(\kappa)}(r,\omega)$ of the radial equation
\eqref{eq:normalform}, where $\kappa=1,\ldots,5$.
Here, $s={\rm in}$ denotes the ingoing condition at the horizon,
and $s={\rm out}$ the outgoing condition at infinity. We collect the
solutions and their half-momenta in the $5\times5$ matrices
\begin{align}
 U_s&=\bigl(\bm f_s^{(1)},\ldots,\bm f_s^{(5)}\bigr),
 \label{eq:fieldbasis}\\
 \Pi_s&=\bigl(\bm\pi_s^{(1)},\ldots,\bm\pi_s^{(5)}\bigr)
 =\widehat G\,\partial_r U_s+\widehat C^{\rm T}U_s,
 \label{eq:momentumbasis}
\end{align}
where the last equality in Eq.~\eqref{eq:momentumbasis} follows
by applying Eq.~\eqref{eq:halfmomentum}
to each column of $U_s$. The index $\kappa$ labels the five basis
solutions for fixed $\omega$ and $s$. We reserve $\lambda$ for
the QNM family. For $\operatorname{Im}\omega>0$, the
radial factors $e^{-i\omega r_*}$ at the horizon and $e^{i\omega r_*}$
at infinity decay toward their respective boundaries. We define the
boundary solutions at damped QNM frequencies ($\operatorname{Im}\omega<0$)
by analytic continuation in $\omega$ \cite{Kokkotas:1999bd,Zhao:2026dyonic}.

At fixed $\omega$, we denote a radial solution satisfying $s$ by
$\bm\psi_s$ and its half-momentum by $\bm\pi_s$. By linearity,
$\bm\psi_s=\sum_\kappa c_{s,\kappa}\bm f_s^{(\kappa)}=U_s\bm c_s$, where
$\bm c_s$ is an $r$-independent vector of five coefficients.
Applying Eq.~\eqref{eq:halfmomentum} term by term gives
$\bm\pi_s=\Pi_s\bm c_s$ with the same coefficients. At radii where $U_s$
is invertible, we define the half-momentum and matching matrices by
\begin{equation}
 \Gamma_s=\Pi_s U_s^{-1},\qquad J=\Gamma_{\rm out}-\Gamma_{\rm in}.
 \label{eq:matchingJ}
\end{equation}
Eliminating $\bm c_s$ then gives $\bm\pi_s=\Gamma_s\bm\psi_s$.
This extends the logarithmic-derivative matching of a single field
\cite{Chandrasekhar:1975zza} to coupled fields.

For the derivation we choose an exterior matching radius $r_m$
where $\widehat G$, $U_{\rm in}$, and $U_{\rm out}$ are invertible.
This choice is independent of the source and observer positions.
In the absence of a localized source, Eq.~\eqref{eq:halfmomentum}
makes continuity of $\bm\psi_\omega$ and $\partial_r\bm\psi_\omega$
equivalent to continuity of $\bm\psi_\omega$ and $\bm\pi_\omega$.
For mode $j=(\lambda,n)$ with frequency $\omega_j$, we denote
the common radial profile by $\bm\psi_j=\bm\psi_{\omega_j}$
and its value at $r_m$ by $\bm z_j$. The two continuity conditions are
\begin{align}
 U_{\rm in}\bm c_{\rm in}&=U_{\rm out}\bm c_{\rm out}=\bm z_j,
 \label{eq:qnmfieldcontinuity}\\
 \Pi_{\rm in}\bm c_{\rm in}&=\Pi_{\rm out}\bm c_{\rm out},
 \label{eq:qnmhalfcontinuity}
\end{align}
where the matrices are evaluated at $(r_m,\omega_j)$.
On either side $\bm c_s=U_s^{-1}\bm z_j$, so the one-sided
half-momenta are $\bm\pi_s(r_m)=\Gamma_s\bm z_j$.
The difference between the outer and inner half-momenta is therefore
$\bm\pi_{\rm out}(r_m)-\bm\pi_{\rm in}(r_m)=J(\omega_j)\bm z_j$.
Equation~\eqref{eq:qnmhalfcontinuity} then gives
\begin{equation}
 J(\omega_j)\bm z_j=0,\qquad \bm z_j=\bm\psi_j(r_m)\ne0.
 \label{eq:matchingnull}
\end{equation}
Since $\bm z_j\ne0$, Eq.~\eqref{eq:matchingnull} requires
$\det J(\omega_j)=0$. We evaluate $J(\omega)$ at fixed $r_m$
and restrict the residue calculation to isolated simple zeros of
$\det J(\omega)$. At each
such zero, $J(\omega_j)$ has rank four and its null space is
spanned by $\bm z_j$. Indeed, a lower rank would make every
cofactor vanish and hence give $\partial_\omega\det J=0$.

\textit{Green matrix and the point-source jump.}---
Solving the homogeneous perturbation equations in the absence of
source terms gives the QNM frequencies and eigenfunctions, but not
their excitation amplitudes for prescribed initial data. We define the
wave operator in Eq.~\eqref{eq:normalform} as
\begin{equation}
 \mathcal L_\omega\equiv \mathbf{1}_5\partial_*^2+\mathcal A\partial_*
 +\omega^2 \mathbf{1}_5+\mathcal B.
 \label{eq:waveoperator}
\end{equation}
The frequency-domain form of Eq.~\eqref{eq:lineareom} is
$\mathcal E_\omega\bm\psi_\omega=0$, where
\begin{align}
 \mathcal E_\omega&\equiv\widehat K\mathcal L_\omega\nonumber\\
 &=-\partial_r(\widehat G\partial_r+\widehat C^{\rm T})
 +\widehat C\partial_r+\widehat M+\omega^2\widehat K.
 \label{eq:actionoperator}
\end{align}
To compute the excitation amplitudes, we introduce the retarded Green
matrix $G_E(r,r';\omega)$ defined by
\begin{equation}
 \mathcal E_\omega G_E(r,r';\omega)=\mathbf{1}_5\delta(r-r'),
 \label{eq:actiongreen}
\end{equation}
with the ingoing and outgoing boundary conditions defined above.
We label the response and source components by $I$ and $I'$,
respectively, with $I,I'=1,\ldots,5$. Thus $(G_E)_{II'}$ is the
response of $\psi_I$ at $r$ to a unit point source at $r'$ in
equation $I'$ of the action-normalized system. The prime on
$I'$ distinguishes the source index.
The operator acts on $r$ at fixed $r'$. Both radii can be chosen
independently of $r_m$.

At a regular source radius $r'$, $G_E$ is continuous because a jump
would produce a $\delta'(r-r')$ term when $\widehat G$ is invertible.
Applying Eq.~\eqref{eq:actionoperator} to the columns of $G_E$ gives
\begin{align}
 \mathcal E_\omega G_E&=-\partial_r\bm\pi(G_E)\nonumber\\
 &\quad+\widehat C\partial_r G_E
 +(\widehat M+\omega^2\widehat K)G_E,
 \label{eq:greenoperatormomentum}
\end{align}
where $\bm\pi(G_E)=\widehat G\partial_rG_E+\widehat C^{\rm T}G_E$
is the matrix of column half-momenta. We integrate
Eq.~\eqref{eq:actiongreen} over $(r'-\Delta r,r'+\Delta r)$ and
take $\Delta r\to0^+$. The integrals of the terms containing $G_E$ and $\partial_rG_E$
vanish because both have finite one-sided limits. The remaining
total derivative balances the unit source, giving
\begin{equation}
 -[\bm\pi(G_E)]_{r'^-}^{r'^+}=\mathbf{1}_5.
 \label{jump}
\end{equation}
If $r_m\ne r'$, the source vanishes near $r_m$ and both $G_E$ and
its half-momentum are continuous there, just as for a homogeneous
solution.

To relate the Green-matrix residues to $J$, we set $r'=r_m$ in an
auxiliary point-source problem and define
$G_m(\omega)=G_E(r_m,r_m;\omega)$. The source radius in the initial-data
problem of Sec.~\ref{sec:initialsources} remains arbitrary.
Eliminating the constant vector $\bm c_s$ from $\bm\psi_s=U_s\bm c_s$
at $r$ and $r_m$, we obtain
\begin{equation}
 \bm\psi_s(r)=U_s(r)U_s^{-1}(r_m)\bm\psi_s(r_m).
 \label{eq:boundarypropagation}
\end{equation}
Applying Eq.~\eqref{eq:boundarypropagation} to the columns of $G_E$
with the appropriate boundary condition on each side and using
continuity at $r_m$, we obtain
\begin{equation}
 G_E(r,r_m;\omega)=
 \begin{cases}
 U_{\rm in}(r)U_{\rm in}^{-1}(r_m)G_m,&r<r_m,\\
 U_{\rm out}(r)U_{\rm out}^{-1}(r_m)G_m,&r>r_m.
 \end{cases}
 \label{eq:greenpropagation}
\end{equation}
Here and below we suppress the frequency argument of $U_s$.
Since $U_s^{-1}(r_m)G_m$ is independent of $r$,
Eq.~\eqref{eq:momentumbasis} gives the half-momentum
\begin{align}
 \bm\pi(G_E)&=(\widehat G\partial_r U_s+\widehat C^{\rm T}U_s)
 U_s^{-1}(r_m)G_m\nonumber\\
 &=\Pi_s(r)U_s^{-1}(r_m)G_m.
 \label{eq:greenmomentumpropagation}
\end{align}
By Eq.~\eqref{eq:matchingJ}, the one-sided limits at $r_m$ are
\begin{equation}
 \bm\pi(G_E)\big|_{r_m^-}=\Gamma_{\rm in}G_m,\qquad
 \bm\pi(G_E)\big|_{r_m^+}=\Gamma_{\rm out}G_m,
 \label{eq:greenmomentumlimits}
\end{equation}
where $\Gamma_s$ is evaluated at $(r_m,\omega)$. The jump
condition~\eqref{jump} then gives $-JG_m=\mathbf{1}_5$, and for
$\det J(\omega)\ne0$ we obtain
\begin{equation}
 G_m(\omega)=-J^{-1}(\omega).
 \label{eq:localgreen}
\end{equation}
Thus the local Green matrix is obtained entirely from the homogeneous
boundary solutions, without numerically evolving a delta-function source.

\textit{Pole residue and the impulsive response.}---
At a simple zero $\omega_j$ of $\det J$, the inverse in
Eq.~\eqref{eq:localgreen} has a simple pole. Near this frequency
we write the full Green matrix as
\begin{equation}
 G_E(r,r';\omega)=\frac{\mathcal R_j(r,r')}{\omega-\omega_j}
 +G_{\rm reg}(r,r';\omega),
 \label{eq:greenlaurent}
\end{equation}
where $\mathcal R_j=\mathop{\rm Res}_{\omega_j}G_E$ and $G_{\rm reg}$
is regular at $\omega_j$. The physical meaning of $\mathcal R_j$ can be
seen from the response to a unit impulsive source $\delta(t)\delta(r-r')$
in action-normalized equation $I'$. The resulting field is
\begin{equation}
 \psi_I(t,r)=\frac{1}{2\pi}\int_{\mathscr C_{\rm ret}}{\rm d}\omega\,
 e^{-i\omega t}(G_E)_{II'}(r,r';\omega).
 \label{eq:impulseinverse}
\end{equation}
The contour $\mathscr C_{\rm ret}$ runs horizontally from $-\infty+i\omega_{\rm B}$
to $+\infty+i\omega_{\rm B}$, above the singularities. We choose
$\omega_{\rm B}>0$ in the convergence half-plane of the forward
Fourier--Laplace transform, whose factor $e^{i\omega t}$ then contains
$e^{-\omega_{\rm B}t}$.

For $t>0$, $|e^{-i\omega t}|=e^{t\operatorname{Im}\omega}$
decreases as $\operatorname{Im}\omega$ decreases. The damped QNM
poles lie in the lower half-plane ($\operatorname{Im}\omega_j<0$).
To extract their contributions, we deform $\mathscr C_{\rm ret}$ downward
across a pole $\omega_j$ without crossing other singularities. The original contour and the reversed deformed
contour, joined at their ends, enclose the pole clockwise. Hence the
residue theorem and Eq.~\eqref{eq:greenlaurent} give the pole contribution
\begin{align}
 \psi_I^{(j)}(t,r)
 &=\frac{-2\pi i}{2\pi}\mathop{\rm Res}_{\omega=\omega_j}
 \left[e^{-i\omega t}(G_E)_{II'}\right]\nonumber\\
 &=-i e^{-i\omega_j t}(\mathcal R_j)_{II'}(r,r').
 \label{eq:impulseresponse}
\end{align}
The residue determines the complex amplitude of this response,
while $\operatorname{Re}\omega_j$ and $-\operatorname{Im}\omega_j$
set the oscillation frequency and damping rate, respectively.
The integral along the deformed contour accounts for the rest of
the response.

\textit{Reciprocity of the Green matrix.}---
We use reciprocity to identify the left null vector of $J$ at $r_m$
and to relate the residue at $(r,r')$ to that at $(r',r)$. We derive
this reciprocity directly from the action-normalized operator
\eqref{eq:actionoperator}.
At the same frequency $\omega$, we take two radial profiles
$\bm a(r)$ and $\bm b(r)$. Substituting $\bm\psi_\omega=\bm a$
and $\bm\psi_\omega=\bm b$ into Eq.~\eqref{eq:halfmomentum}
gives $\bm\pi_a=\bm\pi(\bm a)$ and $\bm\pi_b=\bm\pi(\bm b)$,
respectively. We define the bilinear boundary term
$\mathscr B[\bm a,\bm b]=\bm a^{\rm T}\bm\pi_b-\bm\pi_a^{\rm T}\bm b$.
With primes denoting $\partial_r$, the product rule gives
\begin{equation}
 \mathscr B'=(\bm a')^{\rm T}\bm\pi_b-\bm\pi_a^{\rm T}\bm b'
 +\bm a^{\rm T}\bm\pi_b'-(\bm\pi_a')^{\rm T}\bm b .
 \label{eq:boundaryproductrule}
\end{equation}
By Eq.~\eqref{eq:halfmomentum}, the first two terms sum to
$(\bm a')^{\rm T}\widehat C^{\rm T}\bm b-\bm a^{\rm T}\widehat C\bm b'$
because $\widehat G$ is symmetric. Substituting
$\bm\pi_\omega'=\widehat C\bm\psi_\omega'
+(\widehat M+\omega^2\widehat K)\bm\psi_\omega-\mathcal E_\omega\bm\psi_\omega$ from Eq.~\eqref{eq:actionoperator}
into the last two terms gives
$+\bm a^{\rm T}\widehat C\bm b'-(\bm a')^{\rm T}\widehat C^{\rm T}\bm b$,
which cancels the preceding pair for any $\widehat C$.
The term $\bm a^{\rm T}\bm\pi_b'$ also contributes
$+\bm a^{\rm T}(\widehat M+\omega^2\widehat K)\bm b$, and
$-(\bm\pi_a')^{\rm T}\bm b$ contributes
$-\bm a^{\rm T}(\widehat M+\omega^2\widehat K)^{\rm T}\bm b$.
These cancel because $\widehat M$ and $\widehat K$ are symmetric.
Equation~\eqref{eq:boundaryproductrule} thus reduces to
\begin{equation}
 \partial_r\mathscr B[\bm a,\bm b]
 =(\mathcal E_\omega\bm a)^{\rm T}\bm b-\bm a^{\rm T}\mathcal E_\omega\bm b .
 \label{eq:greenidentity}
\end{equation}

We take $\bm a=G_E(r,r_1;\omega)\bm e_I$ and
$\bm b=G_E(r,r_2;\omega)\bm e_{I'}$, where $\bm e_I$ and $\bm e_{I'}$ are
unit vectors in field space. At this stage $\omega$ is a free complex
frequency. We first establish reciprocity in an open set with
$\operatorname{Im}\omega>0$ where the retarded Green matrix is regular.
We then continue the result at finite radii to the QNM frequencies.

Near each boundary, the two columns solve the homogeneous equations
because both point sources lie at finite exterior radii. They take
the forms $q\bm a_{\rm reg}$ and $q\bm b_{\rm reg}$,
where $\bm a_{\rm reg}$ and $\bm b_{\rm reg}$ are regular
profiles. They share the wave factor $q=e^{-i\omega r_*}$
at the horizon or $q=e^{i\omega r_*}$ at infinity. By
Eq.~\eqref{eq:halfmomentum},
$\bm\pi(q\bm a_{\rm reg})=q\bm\pi(\bm a_{\rm reg})+q'\widehat G\bm a_{\rm reg}$,
and likewise for $\bm b_{\rm reg}$. The terms proportional to $qq'$ in
$\mathscr B$ cancel because their coefficient
is $\bm a_{\rm reg}^{\rm T}\widehat G\bm b_{\rm reg}-(\widehat G\bm a_{\rm reg})^{\rm T}\bm b_{\rm reg}=0$.
The remaining boundary term is $q^2\mathscr B[\bm a_{\rm reg},\bm b_{\rm reg}]$.
The regular boundary expansions keep $\mathscr B[\bm a_{\rm reg},\bm b_{\rm reg}]$
finite. For $\omega_{\rm I}=\operatorname{Im}\omega>0$,
$|q|^2=e^{2\omega_{\rm I} r_*}\to0$ at the horizon ($r_*\to-\infty$)
and $|q|^2=e^{-2\omega_{\rm I} r_*}\to0$ at infinity ($r_*\to+\infty$).
Thus $\mathscr B[\bm a,\bm b]$ vanishes at both boundaries.

By Eq.~\eqref{eq:actiongreen}, $\mathcal E_\omega\bm a=\bm e_I\delta(r-r_1)$
and $\mathcal E_\omega\bm b=\bm e_{I'}\delta(r-r_2)$.
Integrating Eq.~\eqref{eq:greenidentity} between the two boundaries
therefore gives
$0=\bm e_I^{\rm T}\bm b(r_1)-\bm a(r_2)^{\rm T}\bm e_{I'}$.
This equates the $II'$ and $I'I$ elements at the exchanged radii, so
\begin{equation}
 G_E(r,r';\omega)=G_E(r',r;\omega)^{\rm T}.
 \label{eq:greenreciprocity}
\end{equation}
At $r=r'=r_m$, Eq.~\eqref{eq:greenreciprocity} gives
$G_m^{\rm T}=G_m$. Since $G_m=-J^{-1}$ by Eq.~\eqref{eq:localgreen},
inverting this identity gives $J^{\rm T}=J$ wherever $J$ is invertible.

The same boundary argument explains the symmetry of each
$\Gamma_s$. We take $\bm a=\bm f_s^{(\kappa)}$ and
$\bm b=\bm f_s^{(\kappa')}$, two columns of $U_s$ at the same frequency
with the same boundary condition $s$. Their half-momenta are columns
$\kappa$ and $\kappa'$ of $\Pi_s$ [Eqs.~\eqref{eq:fieldbasis} and~\eqref{eq:momentumbasis}].
By the definition of $\mathscr B$ before
Eq.~\eqref{eq:boundaryproductrule}, the two scalar products are
the $\kappa\kappa'$ entries of $U_s^{\rm T}\Pi_s$ and $\Pi_s^{\rm T}U_s$, so
\begin{equation}\label{eq:boundarymatrixelement}
 \mathscr B[\bm f_s^{(\kappa)},\bm f_s^{(\kappa')}]
 =(U_s^{\rm T}\Pi_s-\Pi_s^{\rm T}U_s)_{\kappa\kappa'} .
\end{equation}
For these homogeneous solutions, Eq.~\eqref{eq:greenidentity}
gives $\partial_r\mathscr B=0$. Thus $\mathscr B[\bm f_s^{(\kappa)},\bm f_s^{(\kappa')}]$
is independent of $r$. The factor $q^2$ makes this boundary term
vanish at the common boundary, so it vanishes at $r_m$ as well. As this holds for every $\kappa,\kappa'$, we obtain
$U_s^{\rm T}\Pi_s=\Pi_s^{\rm T}U_s$ at $r_m$.
To cancel the outer factors we multiply on the left by
$(U_s^{\rm T})^{-1}$ and on the right by $U_s^{-1}$. This gives
$\Gamma_s=\Pi_s U_s^{-1}=(U_s^{-1})^{\rm T}\Pi_s^{\rm T}
=(\Pi_s U_s^{-1})^{\rm T}$.

At fixed finite radii, each entry of $G_E(r,r')-G_E(r',r)^{\rm T}$,
$\Gamma_s^{\rm T}-\Gamma_s$, and $J^{\rm T}-J$ vanishes on an open
set in the upper half-plane. By the identity theorem, each entry
remains zero wherever it is regular on the same analytic branch.
Thus no decay at the boundaries is required at the damped QNM
frequencies. At $\omega_j$ the two bases $U_s(r_m,\omega_j)$
are regular and invertible by our choice of $r_m$. Hence
$\Gamma_s$ and $J$ are finite and symmetric there, although
$\det J(\omega_j)=0$. The Green matrix itself has a pole.
Equating the Laurent coefficients in Eq.~\eqref{eq:greenreciprocity}
gives $\mathcal R_j(r,r')=\mathcal R_j(r',r)^{\rm T}$.

\textit{Determining the residue from the matching matrix.}---
We first evaluate $\mathcal R_j(r_m,r_m)$ and then propagate the mode
to the source and observation radii. At fixed $r_m$ and background
parameters, we expand $J$ near the pole,
\begin{equation}
 J(\omega)=J(\omega_j)+(\omega-\omega_j)J_{,\omega}(\omega_j)
 +O\bigl((\omega-\omega_j)^2\bigr).
 \label{eq:matchingexpansion}
\end{equation}
The derivative is with respect to the physical frequency,
so $J_{,\omega}=M J_{,\Omega}$ at fixed background.
We evaluate the Laurent expansion~\eqref{eq:greenlaurent} at
$r=r'=r_m$. Substituting it and Eq.~\eqref{eq:matchingexpansion}
into $JG_m=G_mJ=-\mathbf{1}_5$, we obtain at order $(\omega-\omega_j)^{-1}$
\begin{align}
 J(\omega_j)\mathcal R_j(r_m,r_m)&=0,
 \label{eq:residuenull1}\\
 \mathcal R_j(r_m,r_m)J(\omega_j)&=0.
 \label{eq:residuenull2}
\end{align}
The one-dimensional null space of $J(\omega_j)$ is spanned by
$\bm z_j$ in Eq.~\eqref{eq:matchingnull}. Equation~\eqref{eq:residuenull1}
therefore implies that every column of $\mathcal R_j(r_m,r_m)$ is
proportional to $\bm z_j$. By $J^{\rm T}=J$,
Eq.~\eqref{eq:residuenull2} likewise implies that every row is
proportional to $\bm z_j^{\rm T}$.
The residue matrix therefore has the form
\begin{equation}
 \mathcal R_j(r_m,r_m)=\xi_j\bm z_j\bm z_j^{\rm T},
\end{equation}
where $\xi_j$ is a complex scalar coefficient. The terms of order
$(\omega-\omega_j)^0$ in $JG_m=-\mathbf{1}_5$ then give
\begin{equation}
 J(\omega_j)G_{\rm reg}(r_m,r_m;\omega_j)
 +\xi_j J_{,\omega}(\omega_j)\bm z_j\bm z_j^{\rm T}=-\mathbf{1}_5.
 \label{eq:residuefinite}
\end{equation}
Since $J^{\rm T}=J$, Eq.~\eqref{eq:matchingnull} implies
$\bm z_j^{\rm T}J(\omega_j)=0$. Multiplying Eq.~\eqref{eq:residuefinite}
from the left by $\bm z_j^{\rm T}$ therefore gives
$\xi_j\mathcal D_j\bm z_j^{\rm T}=-\bm z_j^{\rm T}$, where
$\mathcal D_j\equiv\bm z_j^{\rm T}J_{,\omega}(\omega_j)\bm z_j$.
Since $\bm z_j\ne0$, we obtain $\xi_j=-1/\mathcal D_j$ and hence
\begin{equation}
 \mathcal R_j(r_m,r_m)=-\frac{\bm z_j\bm z_j^{\rm T}}{\mathcal D_j}.
 \label{eq:localresidue}
\end{equation}
For a simple pole, $\mathcal D_j\ne0$. Thus the frequency derivative
of $J$ determines the residue normalization.

To extend the local residue~\eqref{eq:localresidue} to arbitrary
$r,r'$, we multiply Eq.~\eqref{eq:actiongreen} by $\omega-\omega_j$
and take $\omega\to\omega_j$ at fixed $r'$. The operator is regular
at the pole, while the frequency-independent point source multiplied
by $\omega-\omega_j$ vanishes. Using Eq.~\eqref{eq:greenlaurent},
we obtain
\begin{equation}
 \mathcal E_{\omega_j}\mathcal R_j(r,r')=0,
 \label{eq:residuehomogeneous}
\end{equation}
even across $r=r'$ in the sense of distributions. The residue inherits
the continuity of $G_E$, and the half-momentum jump $-\mathbf{1}_5$ in
Eq.~\eqref{jump} has zero residue. Each column of $\mathcal R_j$ is
therefore a homogeneous solution throughout the exterior. It also
inherits the ingoing condition at the horizon and the outgoing condition
at infinity. Since the QNM is nondegenerate, each column is a constant
multiple of the same eigenfunction $\bm\psi_j(r)$ for fixed $r'$.

For a source at $r_m$, Eq.~\eqref{eq:localresidue} fixes these
multiples at the matching point, where $\bm\psi_j(r_m)=\bm z_j$.
Moving the observation point to $r$ therefore gives
$\mathcal R_j(r,r_m)=-\bm\psi_j(r)\bm z_j^{\rm T}/\mathcal D_j$.
For a source at $r'$ and observation at $r_m$, taking the residue
of Eq.~\eqref{eq:greenreciprocity} gives
$\mathcal R_j(r_m,r')=\mathcal R_j(r',r_m)^{\rm T}
=-\bm z_j\bm\psi_j(r')^{\rm T}/\mathcal D_j$.
Propagating these columns from $r_m$ to $r$
replaces the remaining $\bm z_j$ by $\bm\psi_j(r)$, giving
\begin{equation}
 \begin{aligned}
 \mathcal R_j(r,r')&=-\frac{\bm\psi_j(r)\bm\psi_j(r')^{\rm T}}{\mathcal D_j},\\
 \mathcal D_j&=\bm z_j^{\rm T}J_{,\omega}(\omega_j)\bm z_j\ne0.
 \end{aligned}
 \label{eq:residue}
\end{equation}
A rescaling $\bm\psi_j\to \varsigma\bm\psi_j$ multiplies both the
numerator and $\mathcal D_j$ by $\varsigma^2$ for any nonzero complex constant $\varsigma$.
Thus the residue is independent of normalization. For a fixed
normalization, the mode profile and the residue at given $r,r'$
are independent of $r_m$, so $\mathcal D_j$ is also independent of $r_m$.

For one field, we denote the two boundary solutions by
$f_{\rm in}$ and $f_{\rm out}$. Their Wronskian
$W_f=f_{\rm in}f'_{\rm out}-f'_{\rm in}f_{\rm out}$ gives
$J=\widehat G W_f/(f_{\rm in}f_{\rm out})$ at $r_m$.
Since $W_f(\omega_j)=0$, only the derivative of $W_f$ contributes
to $\mathcal D_j=z_j^2 J_{,\omega}(\omega_j)$. This recovers the
usual Wronskian normalization of an open system
\cite{Leaver:1986gd,Andersson:1995excitation,Leung:1997dirty,Ching:1998open}.

For the impulse in Eq.~\eqref{eq:impulseinverse}, substituting
Eq.~\eqref{eq:residue} into Eq.~\eqref{eq:impulseresponse} gives
\begin{equation}
 \psi_I^{(j)}(t,r)=
 \frac{i\,\psi_{j,I'}(r')}{\mathcal D_j}\,
 \psi_{j,I}(r)e^{-i\omega_j t}.
 \label{eq:impulsemode}
\end{equation}
For a fixed eigenfunction normalization, the source component $I'$
and radius $r'$ determine the excitation coefficient
$i\psi_{j,I'}(r')/\mathcal D_j$ in Eq.~\eqref{eq:impulsemode}.
The factor $i$ results from the two minus signs in
Eqs.~\eqref{eq:impulseresponse} and~\eqref{eq:residue}. For spatially extended initial data,
Sec.~\ref{sec:initialsources} integrates these point-source responses
against the effective source.

\textit{QNM frequencies and radial mode profiles.}---
For the six backgrounds of the five-field calculation in
Sec.~\ref{sec:dyonic-spectra}, we compute $\omega_j$ and
$\bm\psi_j(r)$ by spectral collocation, including at $\eta=0$. For the three-field electric benchmark of
Sec.~\ref{sec:electric}, we obtain $\omega_j$ from a matrix
continued fraction and $\bm\psi_j(r)$ by radial integration.
In both cases, $\bm\psi_j(r_m)$ and the frequency derivative of
$J$ determine $\mathcal D_j$. Appendix~\ref{app:residuecalculation}
details the evaluation of the numerator and denominator of
Eq.~\eqref{eq:residue}.

For the spectral calculation, with the time dependence $e^{-i\omega t}$
adopted in Sec.~\ref{sec:ematheory}, the ingoing and outgoing waves behave as
$e^{-i\omega(t+r_*)}$ at the horizon and
$e^{-i\omega(t-r_*)}$ at infinity, respectively.
For damped QNMs, the radial factors $e^{-i\omega r_*}$ and
$e^{i\omega r_*}$ diverge toward their respective boundaries.
We factor out this behavior to facilitate the numerical calculation.
For this purpose, we introduce the phase function
\begin{equation}
 \zeta(r)=r+2M\log r-a_H\log(1-r_h/r),
 \label{eq:phasefunction}
\end{equation}
where $a_H=1/(h'_h\sqrt{N_h})$ and $r$ in $\log r$ is measured
in a fixed length unit. 

Near the nonextremal horizon,
$h=h'_h(r-r_h)+O((r-r_h)^2)$ and $N=N_h+O(r-r_h)$.
Hence, ${\rm d}r_*/{\rm d}r=1/(h\sqrt N)$ reduces to
$a_H/(r-r_h)+O(1)$, so integration gives
$r_*=a_H\log(r-r_h)+{\rm const.}+O(r-r_h)$.
Since $\log(1-r_h/r)=\log(r-r_h)-\log r$,
$r_*-a_H\log(1-r_h/r)$ tends to a finite constant as
$r\to r_h$. At infinity,
${\rm d}r_*/{\rm d}r=1+2M/r+O(r^{-2})$, so $r_*-r-2M\log r$
also tends to a constant. Since $r+2M\log r$ is finite at the horizon
and $\log(1-r_h/r)\to0$ at infinity, the phase function satisfies
\begin{equation}
 \zeta(r)=
 \begin{cases}
  -r_*+{\rm const.}+o(1), & r\to r_h^+,\\
  +r_*+{\rm const.}+o(1), & r\to\infty,
 \end{cases}
 \label{eq:phaseasymptotics}
\end{equation}
where the two additive constants need not be equal.
Thus, $e^{i\omega\zeta(r)}$ reproduces the ingoing factor
$e^{-i\omega r_*}$ at the horizon and the outgoing factor
$e^{i\omega r_*}$ at infinity, up to constant multipliers.
We therefore write the radial function in
Eq.~\eqref{eq:timedecomposition} as
\begin{equation}
 \bm\psi_\omega(r)=e^{i\omega\zeta(r)}\bm u_{\rm reg}(x),\qquad
 x=\frac{r_h}{r}.
 \label{eq:boundaryphase}
\end{equation}

For the mode at $\omega_j$, we denote the regular profile by
$\bm u_{{\rm reg},j}(x)=e^{-i\omega_j\zeta(r)}\bm\psi_j(r)$.
We solve for this profile on $0\leq x\leq1$, with $x=0$ at
infinity and $x=1$ at the horizon. Spectral collocation gives
a quadratic eigenvalue problem for the candidate frequencies
and profiles~\cite{Jansen:2017oag}
[Eq.~\eqref{eq:spectralqep} of Appendix~\ref{app:residuecalculation}].
Related work on RN resonances uses compactified hyperboloidal
slices \cite{Macedo:2018RN}.

For $\operatorname{Im}\omega<0$, the unwanted outgoing wave at the
horizon and ingoing wave at infinity give terms proportional to
$e^{2i\omega r_*}$ and $e^{-2i\omega r_*}$, respectively, in
$\bm u_{\rm reg}$. Both vanish at the corresponding boundaries, so
finiteness alone does not ensure the QNM boundary conditions.
We therefore test each spectral candidate against the ingoing
and outgoing solutions at $r_m$. For the field value
$\bm z_j=\bm\psi_j(r_m)$, their half-momenta must agree, i.e.,
$J(\omega_j)\bm z_j=0$ [Eq.~\eqref{eq:matchingnull}].
For each accepted spectral mode we recover $\bm\psi_j(r)$ at finite radii
from Eq.~\eqref{eq:boundaryphase}. The endpoint value $\bm u_{{\rm reg},j}(0)$ fixes
the outgoing amplitude at infinity in
Sec.~\ref{sec:asymptoticinterference}.

In Appendix~\ref{app:frequencyaccuracy} we independently check
the spectral frequencies and excitation coefficients by matching
the fields and half-momenta at $r_m$.

\subsection{Sources, energy normalization, and time convention}
\label{sec:initialsources}

\textit{Initial data.}---
We use the pole residues derived in Sec.~\ref{sec:momentummatching}
to predict waveforms for prescribed initial velocities. The coordinate
and equal-energy pulse conventions below apply to the dyonic sequence,
including its electric limit. The separate electric benchmark in
Sec.~\ref{sec:electric} uses the initial data and tortoise-coordinate
origin of the reference calculation.
We measure time and tortoise radius in units of the background mass $M$,
\begin{equation}
 T=\frac{t}{M},\qquad X=\frac{r_*}{M},\qquad X(r=3M)=0.
 \label{eq:coordinates}
\end{equation}
The condition $X(r=3M)=0$ fixes the integration constant in $r_*$,
so $r_*(r)=\int_{3M}^{r}{\rm d}\bar r/[h(\bar r)\sqrt{N(\bar r)}]$.
We denote the areal radii of the pulse center and observer by
$r_s$ and $r_o$, respectively. Their tortoise positions
$X_s=r_*(r_s)/M$ and $X_o=r_*(r_o)/M$ are measured from this
origin on each background.

We solve five separate initial-value problems, one for each field
$b=1,\ldots,5$ in Eq.~\eqref{eq:fixedfields}. For each $b$,
$\bm\psi_b(T,X)$ denotes the full five-component solution.
At $T=0$ all five field amplitudes vanish. Only field $b$
has a nonzero initial velocity, which we prescribe as a
Gaussian pulse,
\begin{align}
 \bm\psi_b(0,X)&=\bm 0, \label{eq:initialdisplacement}\\
 \partial_T\bm\psi_b(0,X)&=\bm p_b(X)
 =a_b\bm e_b\exp\left[-\frac{(X-X_s)^2}{2\sigma^2}\right].
 \label{eq:pulse}
\end{align}
The unit vector $\bm e_b$ has components $(\bm e_b)_I=\delta_{Ib}$,
where the Kronecker delta is one for $I=b$ and zero otherwise.
In $\psi_{I,b}(T,X)$, $I$ labels the responding field and $b$
the field given the initial pulse. The source index $I'$ of
$G_E$ can differ from $b$ if the kinetic matrix mixes fields. For example, $\psi_{2,3}$ is the
even gravitational response to an axion pulse. The parameters
$X_s$, $\sigma$, and $a_b$ specify the center, width, and amplitude
of the pulse. The constraint equations fix the remaining variables.

\textit{Energy normalization.}---
To compare different inputs and backgrounds, we fix the
dimensionless initial energy $\widehat E=M E^{(2)}$, where $E^{(2)}$
is the canonical energy of Eq.~\eqref{eq:quadraticaction} at $t=0$.
In the tortoise coordinate, $\mathrm{d}r=v\,\mathrm{d}r_*$ and
Eq.~\eqref{eq:kineticidentity} gives the kinetic matrix
\begin{equation}
 K_*=v\widehat K=-\frac{\widehat G}{v}.
 \label{eq:tortoisekinetic}
\end{equation}
Since $\bm\psi_b(0,X)=0$ for every $X$, its spatial derivative
also vanishes. Only the kinetic term contributes initially
(Appendix~\ref{app:localenergy}). Each velocity gives a factor of
$1/M$ through $\dot{\bm\psi}_b(0,r)=\bm p_b(X)/M$, while the
measure is $\mathrm{d}r_*=M\,\mathrm{d}X$. Hence
\begin{equation}
 \begin{aligned}
 E^{(2)}&=\int_{-\infty}^{\infty}{\rm d}r_*\,
     \bigl[\dot{\bm\psi}_b^{\rm T}K_*\dot{\bm\psi}_b\bigr]_{t=0},\\
 \widehat E\equiv M E^{(2)}
 &=\int_{-\infty}^{\infty}{\rm d}X\,\bm p_b^{\rm T}K_*\bm p_b .
 \end{aligned}
 \label{eq:initialenergy}
\end{equation}
For a pulse in field $b$, only the diagonal element
$(K_*)_{bb}(X)=\bm e_b^{\rm T}K_*(X)\bm e_b$ enters
Eq.~\eqref{eq:initialenergy}. Choosing
$\widehat E=1/2$ fixes the positive amplitude to be
\begin{equation}
 a_b=\left[2\int {\rm d}X\,e^{-(X-X_s)^2/\sigma^2}
 (K_*)_{bb}(X)\right]^{-1/2},
 \label{eq:amplitudes}
\end{equation}
with no sum over $b$. The physical initial energy is $1/(2M)$
and varies with $M$ at fixed $r_h$. Multiplying the pulse by a
real constant multiplies the waveform by that constant and the
energy by its square. The pulses can thus be scaled down within
linear theory without changing relative errors or conversion
efficiencies.

\textit{From initial velocity to a QNM amplitude.}---
To use the pole residues of Sec.~\ref{sec:momentummatching} for the
initial data~\eqref{eq:initialdisplacement} and \eqref{eq:pulse},
we express these data as an effective source for the Green matrix.
We apply the retarded Fourier--Laplace transform to the source-free
time-domain equations~\eqref{eq:lineareom}.
In physical coordinates, we define
$\widetilde{\bm\psi}_b(\omega,r)=
\int_0^\infty {\rm d}t\,e^{i\omega t}\bm\psi_b(t,r)$.
The only time derivatives in Eq.~\eqref{eq:lineareom} occur in
$-\widehat K\ddot{\bm\psi}_b$, so the initial data enter the
transformed equations through this term.
For bounded perturbations and their time derivatives, the factor
$|e^{i\omega t}|=e^{-({\rm Im}\,\omega)t}$ with
${\rm Im}\,\omega>0$ ensures that the boundary terms at $t=\infty$
vanish. Integrating the acceleration by parts twice gives
\begin{equation}
 \begin{aligned}
 \int_0^\infty {\rm d}t\,e^{i\omega t}\ddot{\bm\psi}_b
 &=-\omega^2\widetilde{\bm\psi}_b+i\omega\bm\psi_b(0,r)
   -\dot{\bm\psi}_b(0,r)\\
 &=-\omega^2\widetilde{\bm\psi}_b-\bm p_b(X)/M .
 \end{aligned}
\end{equation}
The second equality follows from the initial data~\eqref{eq:initialdisplacement}
and \eqref{eq:pulse}. When we substitute this result into the transform of
Eq.~\eqref{eq:lineareom}, the term $-\omega^2\widetilde{\bm\psi}_b$
yields the frequency-dependent part of $\mathcal E_\omega$ in
Eq.~\eqref{eq:actionoperator}, whereas the initial velocity gives
$+\widehat K\bm p_b/M$ on the left-hand side. Moving this term to the
right-hand side, we obtain
\begin{align}
 \mathcal E_\omega\widetilde{\bm\psi}_b&=\bm S_b,\qquad &
 \bm S_b(r')&=-\widehat K(r')\bm p_b(X')/M .
 \label{eq:initialdatasource}
\end{align}
Here $X'=r_*(r')/M$ labels a point in the initial pulse.
Superposing the point-source responses of Eq.~\eqref{eq:actiongreen}
and inverting the transform on the retarded contour $\mathscr C_{\rm ret}$
of Eq.~\eqref{eq:impulseinverse} gives
\begin{align}
 \widetilde{\bm\psi}_b(\omega,r)
 &=\int_{r_h}^{\infty} {\rm d}r'\,G_E(r,r';\omega)\bm S_b(r'),
 \label{eq:greenconvolution}\\
 \bm\psi_b(t,r)
 &=\frac{1}{2\pi}\int_{\mathscr C_{\rm ret}}{\rm d}\omega\,
 e^{-i\omega t}\widetilde{\bm\psi}_b(\omega,r).
 \label{eq:retardedinverse}
\end{align}
Indeed, applying $\mathcal E_\omega$ to Eq.~\eqref{eq:greenconvolution}
replaces $G_E$ by $\mathbf{1}_5\delta(r-r')$, yielding $\bm S_b(r)$
as required by Eq.~\eqref{eq:initialdatasource}.

The Gaussian in Eq.~\eqref{eq:pulse} suppresses the exponential
growth of each damped QNM at both ends of the real $X'$ axis.
Thus the overlap with an individual pole is finite. Since $\bm S_b$
is independent of $\omega$, Eqs.~\eqref{eq:greenlaurent}
and~\eqref{eq:impulseresponse} give
\begin{equation}
\begin{aligned}
 \bm\psi_b^{(j)}(t,r)
 &=-i e^{-i\omega_j t}\int_{r_h}^\infty {\rm d}r'\,
          \mathcal R_j(r,r')\bm S_b(r')\\
 &=-i e^{-i\omega_j t}\frac{\bm\psi_j(r)}{\mathcal D_j}\\[-2pt]
 &\quad{}\times\int_{-\infty}^{\infty}\!{\rm d}X'\,
 \bm\psi_j^{\rm T}(X')K_*(X')\bm p_b(X').
\end{aligned}
 \label{eq:singlepoleresponse}
\end{equation}
In the second equality, we substitute the residue~\eqref{eq:residue}
and the effective source~\eqref{eq:initialdatasource}, whose minus signs
cancel, leaving the factor $-i$ from the inverse transform. Changing
variables using ${\rm d}r'=Mv(r')\,{\rm d}X'$ and
Eq.~\eqref{eq:tortoisekinetic} gives
$\widehat K(r')\,{\rm d}r'/M=K_*(X')\,{\rm d}X'$. The integral
fixes the excitation of each QNM for a given pulse. It multiplies
all field components by the same factor, so their relative amplitudes
and phases at fixed $r$ are determined by $\bm\psi_j(r)$ alone.

\textit{Time convention and the real waveform.}---
At the observation position $X_o$, Eq.~\eqref{eq:singlepoleresponse}
has time dependence $e^{-i\Omega_j T}$, with $\Omega_j=M\omega_j$.
We report the complex amplitude at the common reference time
$T_0=X_s+X_o$.
Radial light rays obey $|{\rm d}X/{\rm d}T|=1$. For $X_o>X_s>0$,
the nominal travel time of the direct signal is $X_o-X_s$, whereas
$T_0$ corresponds to propagation from $X_s$ to $X=0$ ($r=3M$)
and then to $X_o$. We use $T_0$ as a time reference for the
scattered signal. The onset of ringdown can differ from $T_0$,
and the direct signal can persist beyond it. The standard
choice $(X_s,\sigma,X_o)=(10,2,40)$ gives $T_0=50$.

We absorb the factor $e^{-i\Omega_j T_0}$ into the complex
coefficient $C_{Ib}^j$. Its modulus and argument then give the
amplitude and phase of the mode contribution at $T_0$.

Since the background matrices in Eq.~\eqref{eq:normalform} are real,
QNM frequencies occur in pairs $\omega_j$ and $-\omega_j^*$ with
the same damping rate. The asterisk denotes complex conjugation. For $\operatorname{Re}\omega_j\ne0$ these
are distinct poles. For real initial data their contributions
are complex conjugates. Their sum is twice the
real part of the contribution with $\operatorname{Re}\omega_j>0$.
Summing over these positive-real-frequency modes in the five families
$\lambda$ and over $n=0,\ldots,N_o$, where $n=0$ denotes the
fundamental and $N_o$ is the highest overtone retained, we obtain the real reconstructed component $I$ for input $b$,
\begin{equation}
 \psi_{I,b}^{[N_o]}(T)=2\operatorname{Re}
 \sum_{\lambda}\sum_{n=0}^{N_o}
 C_{Ib}^{\lambda n}e^{-i\Omega_{\lambda n}(T-T_0)}.
 \label{eq:reconstruction}
\end{equation}
Equation~\eqref{eq:reconstruction} includes only oscillatory
modes. A purely imaginary pole would be its own partner and would
enter separately, without the factor of two. The finite sum
also omits higher overtones and the nonresonant response. For massless Schwarzschild perturbations, the
large-frequency arc and the branch cut near zero frequency give
rise to prompt propagation and late-time tails, respectively
\cite{Leaver:1986gd,Andersson:1997evolution,CasalsOttewill:2012branchcut,Ansorg:2016ztf}.
We examine the tail in the electric benchmark in
Sec.~\ref{sec:electric-tail}.

Evaluating Eq.~\eqref{eq:singlepoleresponse} at $X_o$ and using
$e^{-i\Omega_j T}=e^{-i\Omega_j T_0}e^{-i\Omega_j(T-T_0)}$, we
obtain the excitation coefficient and source overlap for
$j=(\lambda,n)$,
\begin{align}
 C_{Ib}^{j}&=-i\,e^{-i\Omega_jT_0}\,
 \frac{\psi_{j,I}(X_o)}{\mathcal D_j}\,\mathcal I_{jb},
 \label{eq:excitationcoefficient}\\
 \mathcal I_{jb}&=\int_{-\infty}^{\infty}\!{\rm d}X'\,
          \bm\psi_j^{\rm T}(X')K_*(X')\bm p_b(X').
 \label{eq:sourceoverlap}
\end{align}
The source overlap $\mathcal I_{jb}$ weights mode $j$ for input
$b$, and $\psi_{j,I}(X_o)$ projects the mode onto field $I$ at the
observer. Thus the $5\times5$ matrix $C^j$ is an outer product
with rows labeled by $I$ and columns by $b$.
Shifting the reference time $T_0$ by $\Delta T_0$ multiplies
$C_{Ib}^j$ by $e^{-i\Omega_j\Delta T_0}$ and the time factor in
Eq.~\eqref{eq:reconstruction} by its inverse. Their product gives
the same waveform.

\subsection{Direct evolution and error measures}
\label{sec:waveformerrors}

To assess the accuracy of Eq.~\eqref{eq:reconstruction}, we
independently evolve the same initial data and record the fields
at the same $X_o$. Multiplying Eq.~\eqref{eq:lineareom} by
$\widehat K^{-1}$ and using Eq.~\eqref{eq:kineticidentity} with
$\partial_t=M^{-1}\partial_T$ and $\partial_*=v\partial_r
=M^{-1}\partial_X$ gives
\begin{equation}
 \partial_T^2\bm\psi_b=\partial_X^2\bm\psi_b
       +M\mathcal A\,\partial_X\bm\psi_b+M^2\mathcal B\bm\psi_b,
 \label{eq:timeevolution}
\end{equation}
where the matrices $\mathcal A$ and $\mathcal B$ in
Eqs.~\eqref{eq:firstderivativeA} and~\eqref{eq:AB} are evaluated at
the background radius $r(X)$. Here the input $b$ enters through the
initial displacement and velocity, Eqs.~\eqref{eq:initialdisplacement}
and~\eqref{eq:pulse}. For the coordinates in Eq.~\eqref{eq:coordinates},
$\Delta X$ denotes the grid spacing in $X$ and $\Delta T$ the
time step in $T$. We evolve the five fields using
fourth-order centered differences in $X$ and a fourth-order
Runge--Kutta method in $T$. We set $\Delta T=0.4\Delta X$ except
when varying the two steps separately in Appendix~\ref{app:tdaccuracy}.
For the standard pulse at $X_o=40$ in Sec.~\ref{sec:ringdownwindow},
we use $-70\leq X\leq180$. A ray from $X_s=10$ reflected at
the inner edge first reaches $X_o=40$ at $T=190$, well after
the last sample at $T=120$. We extend the domain for extraction
at larger radii. For the electric benchmark in
Sec.~\ref{sec:electric}, $\Delta X_e$ denotes the grid spacing
in $X_e$ [Eq.~\eqref{eq:electric-tortoise}]. We use fourth-order
centered spatial differences and a fourth-order Taylor time
update with $\Delta T=\Delta X_e/2$.
Appendix~\ref{app:tdaccuracy}
reports the grid convergence tests for both systems.

We denote component $I$ of the direct time-domain (TD) solution
for the initial pulse $b$ at the observation position $X_o$
and output time $T_\iota$ (sample index $\iota$) by $\psi_{I,b}^{\rm TD}(T_\iota)$.
We compare this solution with the QNM waveform
$\psi_{I,b}^{[N_o]}(T_\iota)$ obtained from
Eq.~\eqref{eq:reconstruction} at the same sampling times.
The coefficients in Eq.~\eqref{eq:excitationcoefficient} are fixed
before this comparison, without fitting the direct waveform.

We measure the accuracy of the QNM reconstruction over
$T_{\min}\leq T\leq T_{\max}$ by the relative error
\begin{equation}
 \mathrm{err}_{Ib}^{[N_o]}=
 \left[\frac{\sum_{\iota\in\mathcal S_T}|\psi_{I,b}^{[N_o]}(T_\iota)-
                     \psi_{I,b}^{\rm TD}(T_\iota)|^2}
 {\sum_{\iota\in\mathcal S_T}|\psi_{I,b}^{\rm TD}(T_\iota)|^2}\right]^{1/2},
 \label{eq:error}
\end{equation}
where $\mathcal S_T=\{\iota:T_{\min}\leq T_\iota\leq T_{\max}\}$. For a waveform
$f$, we define the Euclidean norm of its samples in this interval by
$\|f\|=(\sum_{\iota\in\mathcal S_T}|f(T_\iota)|^2)^{1/2}$.
For a reference waveform $f_{\rm ref}$ with $\|f_{\rm ref}\|\ne0$,
the relative difference is $\|f-f_{\rm ref}\|/\|f_{\rm ref}\|$.
For example, $\mathrm{err}_{Ib}^{[N_o]}=0.01$ means that the
root-mean-square difference is $1\%$ of the root-mean-square
TD amplitude. We use the same norm for samples equally spaced
in the shifted retarded time $\tau=T-X_o-X_s$
[Eq.~\eqref{eq:retarded-window-time}].
We denote the spacing between consecutive output times by
$\Delta T_{\rm out}$, distinct from the evolution step $\Delta T$.
The common quadrature factor $\Delta T_{\rm out}$ cancels in
Eq.~\eqref{eq:error}, but the discrete estimate still depends on the
output spacing. All samples in the interval, including its endpoints
if present, are given equal weight.
For each input $b$ we also measure the relative error of the
gravitational master-field pair $(\psi_{2,b},\psi_{4,b})$,
\begin{equation}
 \mathrm{err}_b^{[N_o]}=
 \left[\frac{\displaystyle\sum_{I=2,4}
 \|\psi_{I,b}^{[N_o]}-\psi_{I,b}^{\rm TD}\|^2}
 {\displaystyle\sum_{I=2,4}\|\psi_{I,b}^{\rm TD}\|^2}
 \right]^{1/2}.
 \label{eq:pairerror}
\end{equation}
We form the residuals separately in each of the five evolutions.
Summing the squared norms over $b$ gives the aggregate relative error
\begin{equation}
 \mathrm{err}_{\rm agg}^{[N_o]}=
 \left[\frac{\displaystyle\sum_{b=1}^5\sum_{I=2,4}
 \|\psi_{I,b}^{[N_o]}-\psi_{I,b}^{\rm TD}\|^2}
 {\displaystyle\sum_{b=1}^5\sum_{I=2,4}
 \|\psi_{I,b}^{\rm TD}\|^2}\right]^{1/2}.
 \label{eq:aggregateerror}
\end{equation}
We use the aggregate error to compare reconstruction accuracy for different
values of $N_o$ and different pulse profiles. It combines errors from five separate
evolutions without superposing their waveforms. We evaluate all norms in
Eqs.~\eqref{eq:pairerror} and~\eqref{eq:aggregateerror} over the same interval.
The squared aggregate error is the weighted mean of $(\mathrm{err}_b^{[N_o]})^2$
with weights $\sum_{I=2,4}\|\psi_{I,b}^{\rm TD}\|^2$, so stronger TD responses
carry more weight.
Both errors depend on the relative normalization of $\psi_2$ and $\psi_4$.
We therefore also evaluate them for the metric pair $(H_e,H_o)$ defined below, whose relative normalization
follows from the radiative metric. The energy flux depends on their time derivatives.
For the simultaneous excitation of three fields in Sec.~\ref{sec:electric},
we add the signed waveforms before computing the error.

\subsection{Metric perturbations and gravitational energy flux}
\label{sec:metricflux}

We convert the master fields to the gauge-invariant even and odd
metric amplitudes $H_e$ and $H_o$ used in Sec.~\ref{sec:waveforms}.
Appendix~\ref{app:metricflux} derives our finite-radius extensions
of the Zerilli--Moncrief and Cunningham--Price--Moncrief functions
and their asymptotic normalization \cite{Martel:2005irr}.

For even parity, Eq.~\eqref{eq:evengaugemetric} gives
$H_e=4h\Psi/(L\Lambda_g)$ with $\Lambda_g=L+rh'-2h$.
Substituting $\Psi=r\psi_2/(r-r_h)$ from
Eq.~\eqref{eq:fixedfields} yields
\begin{equation}
 H_e=\frac{4hr}{L\Lambda_g(r-r_h)}\psi_2.
 \label{eq:metricdetectors}
\end{equation}

For odd parity, Eq.~\eqref{eq:oddgaugemetric} gives
$H_o=2(r\dot{\mathcal W}-r\mathcal Q'+2\mathcal Q)/[(L-2)\sqrt N]$.
By Eqs.~\eqref{eq:auxodd} and~\eqref{eq:fixedfields}, the combination
in parentheses is $\psi_4+2r\sqrt N E\,\psi_5/\Mp^2$. Thus
\begin{equation}
 H_o=\frac{2}{(L-2)\sqrt N}\psi_4
          +\frac{4rE}{(L-2)\Mp^2}\psi_5.
 \label{eq:metricdetectorsodd}
\end{equation}
We apply this linear map to both the direct solution and the QNM sum.
On a dyonic background, a single QNM can contribute to
both metric amplitudes $H_e$ and $H_o$.

To obtain the outgoing radiation at future null infinity, we take
$r\to\infty$ at fixed retarded time
\begin{equation}\label{eq:retardedtime}
 u=t-r_*.
\end{equation}
We denote the resulting waveforms by a superscript $\infty$. Since $h,N\to1$ and $rh'\to0$, $\Lambda_g\to L-2$.
In addition, Eq.~\eqref{eq:backgroundelectric} gives $rE=O(r^{-1})$, so the explicit $\psi_5$ term vanishes
for finite outgoing field amplitudes at fixed $u$. Equations~\eqref{eq:metricdetectors} and
\eqref{eq:metricdetectorsodd} then give $H_e^\infty=4\psi_2^\infty/[L(L-2)]$ and $H_o^\infty=2\psi_4^\infty/(L-2)$.

To relate $H_e$ and $H_o$ to the measured gravitational strain,
we express the perturbation in an asymptotic radiation gauge, in which
the leading transverse deformation appears in the angular metric.
In our computational gauge $\delta g_{AB}=0$
[Eq.~\eqref{eq:metricperturbations}], but $H_e$ and $H_o$
retain the radiative information. Here $A,B$ are angular indices, as in
Sec.~\ref{sec:dynamicalfields}.
Dividing the angular perturbation in the radiation gauge by $r^2$
gives the dimensionless transverse perturbation,
\begin{equation}
 \frac{\delta g_{AB}^{\rm rad}}{r^2}
 =\frac{H_e^\infty Y_{AB}+H_o^\infty X_{AB}}{r}
 +O(r^{-2}),
 \label{eq:asymptoticstrain}
\end{equation}
where the tensor harmonics are defined in
Sec.~\ref{sec:dynamicalfields}. The components in an orthonormal
angular basis give the two strain polarizations, both of which fall as $1/r$.

We define the gravitational energy flux at future null infinity as
$\mathcal F_G\equiv {\rm d}E_{\rm GW}/{\rm d}u$, where $E_{\rm GW}$
is the cumulative gravitational-wave energy integrated over angles.
For a normalized spherical harmonic, the even and odd tensor harmonics
have equal squared norms $L(L-2)/2$ and are mutually orthogonal.
Integrating the squared retarded-time derivative of the strain
over a sphere with area element $r^2{\rm d}\Sigma$ gives a finite
flux as $r\to\infty$ at fixed $u$
\cite{Martel:2005irr,BishopRezzolla:2016extraction},
\begin{align}
 \mathcal F_G&=\mathcal N_\ell
       \left(|\partial_u H_e^\infty|^2+|\partial_u H_o^\infty|^2\right)\nonumber\\
 &=\Mp^2\left[\frac{2|\partial_u\psi_2^\infty|^2}{L(L-2)}
       +\frac{L|\partial_u\psi_4^\infty|^2}{2(L-2)}\right],
 \label{eq:GWflux}\\*
 \mathcal N_\ell&=\Mp^2L(L-2)/8. \label{eq:GWfluxprefactor}
\end{align}
The squared derivative includes
interference between QNMs contributing to the same parity, but the
angular integral removes interference between the two parities.
The gravitational energy radiated between retarded times $u_1$ and $u_2$
is $E_{\rm GW}(u_2)-E_{\rm GW}(u_1)=\int_{u_1}^{u_2}\mathcal F_G\,{\rm d}u$.

\section{Electric benchmark and overtone excitation}
\label{sec:electric}

\subsection{Comparison with the electric three-field system}

We first test the reconstruction on the purely electric RN
background, using $M=\Mp=1$. The axion $\psi_3$ and the odd
gravitational and electromagnetic fields $\psi_4$ and $\psi_5$
form a closed system [Eq.~\eqref{eq:fixedfields}]. The two even
fields have zero initial data and remain zero.

The QNM frequencies up to the second overtone and the avoided
crossings between the gravity-led and electromagnetic-led modes
were studied in Ref.~\cite{Takahashi:2025resonance}.
Reference~\cite{Takahashi:2026ringdown} compared a reconstruction
using the three fundamental modes with direct time evolution.
With the same initial data, we quantify how adding the first and
second overtones of each family changes the error relative to our
direct evolution.

The benchmark parameters are
\begin{equation}
 \ell=2,\qquad \frac{Q}{M}=0.1,\qquad \eta=0,\qquad
 \bar g=\frac{28.2}{\sqrt2}.
 \label{eq:electric-parameters}
\end{equation}
The coupling convention of Refs.~\cite{Takahashi:2025resonance,Takahashi:2026ringdown}
is $g_{a\gamma\gamma}=\sqrt2\,\bar g$, so that the last value corresponds
to $g_{a\gamma\gamma}=28.2$.
On the RN background, the potential matrix of the three coupled
odd-sector equations is a rational function of $r$, allowing a
Frobenius series with a finite-term recurrence. We use the matrix
continued fraction of Ref.~\cite{Takahashi:2025resonance} to find
the frequencies (see also Ref.~\cite{Pani:2013pma}).

For radial matching we use the symmetric potential of
Eqs.~(4.2) and (4.4) of Ref.~\cite{Zhao:2026dyonic}. In our units
and for $\ell=2$, its field vector is
$\bm\psi_{\rm sym}=(\sqrt{3}\,\psi_4/2,\sqrt{6}\,\psi_5,\psi_3)^{\rm T}$.
The constant matrix $\mathsf F_{\rm RN}$ converts this vector
back to the fields in Eq.~\eqref{eq:fixedfields} via
$\bm\psi_o=(\psi_3,\psi_4,\psi_5)^{\rm T}=\mathsf F_{\rm RN}\bm\psi_{\rm sym}$.
We match the ingoing and outgoing solutions on $r=r_++i\rho$
($\rho>0$), where $r_+$ is the outer horizon radius and $\rho$ is the distance
along the imaginary direction. We continue the mode to the real
source and observation radii and report the excitation coefficients
in the basis of Eq.~\eqref{eq:fixedfields} (Appendix~\ref{app:residuecalculation}).

Equation~\eqref{eq:coordinates} fixes $X(3M)=0$ for the dyonic sequence,
including its purely electric limit. For the separate electric benchmark,
we match the pulse and observer positions in Ref.~\cite{Takahashi:2026ringdown}
by using its tortoise coordinate,
\begin{align}
 r_{*e}={}&r+\frac{r_+^2}{r_+-r_-}\log\frac{r-r_+}{M}
 -\frac{r_-^2}{r_+-r_-}\log\frac{r-r_-}{M},\nonumber\\*
 X_e={}&r_{*e}/M,
 \label{eq:electric-tortoise}
\end{align}
where $r_\pm=M\pm\sqrt{M^2-Q^2}$ and the subscript $e$ labels
this benchmark. On the same RN background, the two coordinates
differ only by a constant, $X(r)=X_e(r)-X_e(3M)$.
For $Q/M=0.1$, Eq.~\eqref{eq:electric-tortoise} gives $X_e(3M)\simeq3.010$.
We place the center of the initial Gaussian pulse and the observer
at $X_e=60$, corresponding to the areal radius $r_o/M=52.1690058295$.
We set the reference time to $T_0=120$,
which fixes the phases of the excitation coefficients
(Sec.~\ref{sec:initialsources}).
We evaluate the QNM eigenfunctions at this finite
observation radius using their outgoing asymptotic
expansions.

To compare amplitudes, we must also relate the field normalizations.
We denote the fields of Ref.~\cite{Takahashi:2026ringdown} by
$(\psi_{\rm lit},u_{\rm lit},h_{\rm lit})$. Their exact relation to
the fields in Eq.~\eqref{eq:fixedfields} is
\begin{align}
 \psi_3&=\sqrt2\Mp\,\psi_{\rm lit},\nonumber\\
 \psi_4&=\frac{L-2}{2}h_{\rm lit},\qquad
 \psi_5=-\sqrt2\Mp\,u_{\rm lit}.
 \label{eq:electric-fieldmap}
\end{align}
The minus sign in the relation between $\psi_5$ and $u_{\rm lit}$
arises from the different conventions for the odd vector harmonics.

Following Ref.~\cite{Takahashi:2026ringdown}, we set all initial
field displacements to zero and give each of
$(\psi_{\rm lit},u_{\rm lit},h_{\rm lit})$ the same unit-area
Gaussian velocity profile. Thus the coefficient vector
$(1,1,1)^{\rm T}$ refers to the three fields in that convention.
For $\ell=2$, Eq.~\eqref{eq:electric-fieldmap} converts these
coefficients to our basis. With zero velocities in the even
sector, the five-component initial velocity is
\begin{equation}
\begin{aligned}
 \partial_T\bm\psi(0,X_e)&=\bm a_e
 \frac{e^{-(X_e-60)^2/(2\sigma_e^2)}}{\sqrt{2\pi}\sigma_e},\\
 \bm a_e&=(0,0,\sqrt2,2,-\sqrt2)^{\rm T},\qquad \sigma_e=0.25.
\end{aligned}
 \label{eq:electric-source}
\end{equation}
The reference initial data thus fix all three amplitudes together.
We do not apply the single-field normalization~\eqref{eq:amplitudes}
to this benchmark.

\subsection{Complex coefficients and early ringdown}

\begin{table}[!b]
\caption{Dimensionless QNM frequencies $\Omega_{\lambda n}$ and complex
excitation coefficients $\mathcal C_4^{\lambda n}$ of the odd-parity
gravitational field $\psi_4$ for the purely electric BH with parameters
in Eq.~\eqref{eq:electric-parameters} and initial data in
Eq.~\eqref{eq:electric-source}. The coefficients are evaluated at the
observation position $X_e=60$ with the reference time $T_0=120$ in
Eq.~\eqref{eq:electric-sum}. The real and imaginary parts are rounded
to six decimal places.}
\label{tab:electric-coefficients-main}
\centering\small
\begin{tabular}{ccc}
\hline\hline
$(\lambda,n)$ & $\Omega_{\lambda n}$ & $\mathcal C_4^{\lambda n}$ \\\hline
$(g_{\rm o},0)$ & $0.369932-0.088746i$ & $0.244097-0.157647i$ \\
$(e_{\rm o},0)$ & $0.378807-0.089309i$ & $-0.082508+0.055731i$ \\
$(a,0)$ & $0.557234-0.100887i$ & $-0.000334+0.002035i$ \\
$(g_{\rm o},1)$ & $0.342495-0.273327i$ & $-0.140339-0.240852i$ \\
$(e_{\rm o},1)$ & $0.352392-0.274869i$ & $0.051437+0.083715i$ \\
$(a,1)$ & $0.540653-0.307040i$ & $0.002581+0.000494i$ \\
$(g_{\rm o},2)$ & $0.295897-0.477550i$ & $-0.091104+0.091429i$ \\
$(e_{\rm o},2)$ & $0.307768-0.479536i$ & $0.032311-0.034191i$ \\
$(a,2)$ & $0.512573-0.524680i$ & $-0.000103-0.001664i$ \\\hline\hline
\end{tabular}
\end{table}

Within the odd sector, the background electric field couples
$\psi_4$ to $\psi_5$ and the axion--photon interaction couples
$\psi_3$ to $\psi_5$. An initial velocity in any of the three fields
can therefore generate an odd-parity gravitational perturbation $\psi_4$.
To compute the excitation coefficients for each input separately, we
decompose Eq.~\eqref{eq:electric-source} as
$\partial_T\bm\psi(0,X_e)=\sum_{b=3}^{5}\bm p_b(X_e)$, where
\begin{equation}
 \bm p_b(X_e)=(\bm a_e)_b\,\bm e_b
 \frac{e^{-(X_e-60)^2/(2\sigma_e^2)}}{\sqrt{2\pi}\sigma_e},
 \qquad b=3,4,5,
 \label{eq:electric-input-vectors}
\end{equation}
with no sum over $b$. Here $(\bm a_e)_b$ is the $b$th component of
$\bm a_e$ in Eq.~\eqref{eq:electric-source}, and $\bm e_b$ is the
five-component unit vector defined below Eq.~\eqref{eq:pulse}.
We use $X_e$ in Eq.~\eqref{eq:sourceoverlap}. The constant shift
from $X$ to $X_e$ leaves the integration measure unchanged.
With the observer at $X_e=60$ and $T_0=120$,
Eq.~\eqref{eq:excitationcoefficient} yields
\begin{equation}
 C_{Ib}^{\lambda n}=-i e^{-120i\Omega_{\lambda n}}
 \frac{\psi_{\lambda n,I}(60)}{\mathcal D_{\lambda n}}
 \mathcal I_{\lambda n,b},
 \qquad b=3,4,5.
 \label{eq:electric-excitationcoefficient}
\end{equation}
By linearity of the perturbation equations, the coefficient for the
simultaneous excitation of the three fields is
\begin{equation}
 \mathcal C_I^{\lambda n}=\sum_{b=3}^{5}C_{Ib}^{\lambda n}.
 \label{eq:electric-totalcoefficient}
\end{equation}

Summing over the QNM families and overtones as in
Eq.~\eqref{eq:reconstruction}, we obtain the waveform
\begin{equation}
 \psi_I^{[N_o]}(T)=2\operatorname{Re}
 \sum_{\lambda=g_{\rm o},e_{\rm o},a}\sum_{n=0}^{N_o}
 \mathcal C_I^{\lambda n}e^{-i\Omega_{\lambda n}(T-120)},
 \label{eq:electric-sum}
\end{equation}
where $I=3,4,5$.
The labels $g_{\rm o}$, $e_{\rm o}$, and $a$ denote the QNM families
that reduce to the odd gravitational, odd electromagnetic, and scalar
modes of RN BHs in the absence of the axion--photon coupling.
\begin{figure*}[!tbp]
\centering
\begin{overpic}[width=\textwidth]{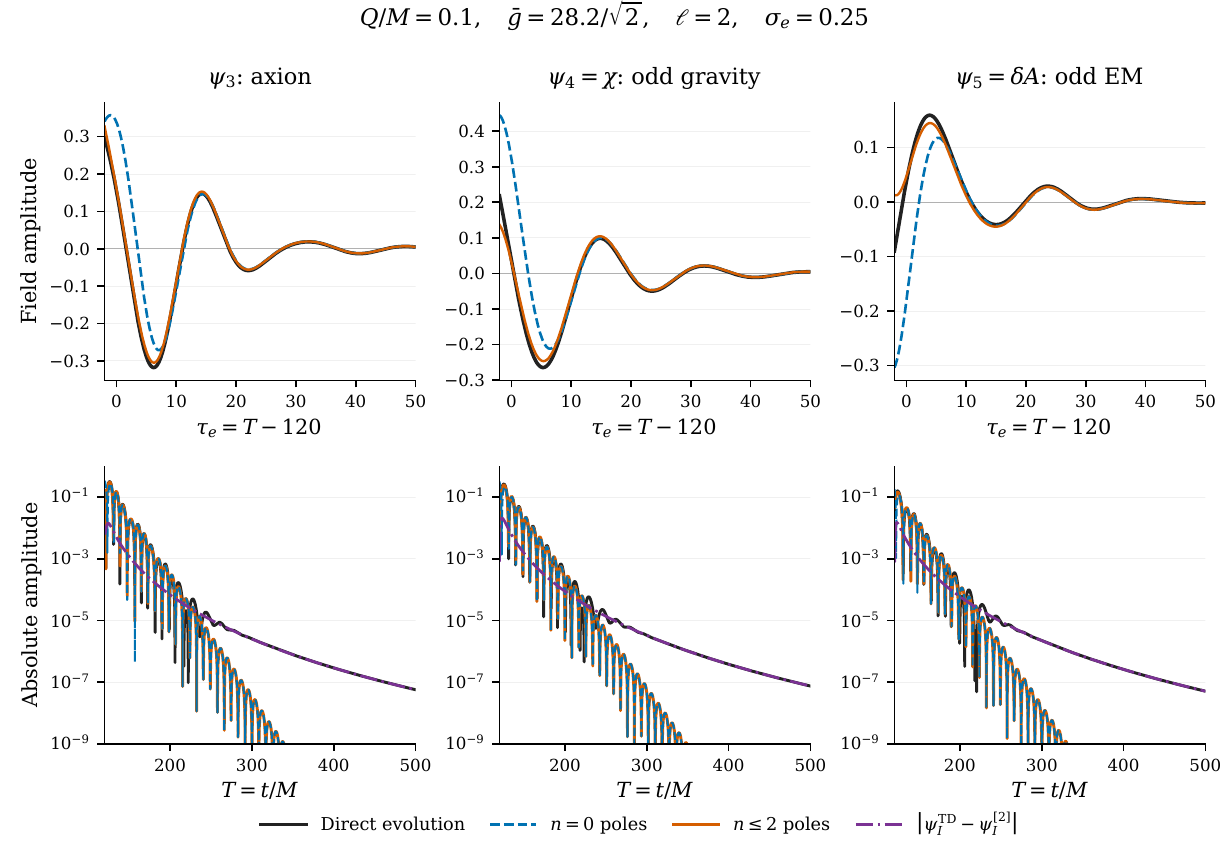}
  \put(31.33,59.18){\makebox(0,0){\small (a)}}
  \put(63.43,59.18){\makebox(0,0){\small (b)}}
  \put(95.53,59.18){\makebox(0,0){\small (c)}}
  \put(31.33,29.54){\makebox(0,0){\small (d)}}
  \put(63.43,29.54){\makebox(0,0){\small (e)}}
  \put(95.53,29.54){\makebox(0,0){\small (f)}}
 \end{overpic}
\caption{Electric RN benchmark at $X_e=60$ with $M=\Mp=1$.
We excite all three fields simultaneously
[Eq.~\eqref{eq:electric-source}]. Panels (a)--(c) show the axion $\psi_3$, odd gravitational
field $\psi_4$, and odd electromagnetic field $\psi_5$, respectively,
in the normalization of Eq.~\eqref{eq:fixedfields}.
We compare the direct evolution $\psi_I^{\rm TD}$ (black solid)
with the three fundamentals $\psi_I^{[0]}$ (blue dashed) and the sum
through the second overtone $\psi_I^{[2]}$ (orange solid)
[Eqs.~\eqref{eq:electric-direct-sum} and~\eqref{eq:electric-sum}].
The upper panels use $\tau_e=T-120$. Panels (d)--(f) show the absolute
values for the same fields and the residual
$|\psi_I^{\rm TD}-\psi_I^{[2]}|$ (purple dot-dashed) versus $T=t/M$
on a logarithmic vertical scale. As the overtones decay, the orange
curves approach the blue dashed curves, which are drawn on top
in (d)--(f). At late times the purple residuals follow the black
TD tails. No mode amplitudes or phases are fitted.}
 \label{fig:electric-ringdown}
\end{figure*}

We evaluate the source integral~\eqref{eq:sourceoverlap} for the
Gaussian in Eq.~\eqref{eq:electric-input-vectors} using 24-point
Gauss--Hermite quadrature.
Replacing the unit-area Gaussian by a delta function at $X_e=60$
changes the fundamental excitation matrices of $g_{\rm o}$, $e_{\rm o}$,
and $a$ by about $0.45\%$, $0.47\%$, and $0.99\%$, respectively. A local outgoing wave gives a
simple estimate of this effect. Averaging $e^{i\Omega_j X_e}$
over the Gaussian multiplies the point-source overlap by
$e^{-\Omega_j^2\sigma_e^2/2}$.
We reconstruct the waveform~\eqref{eq:electric-sum} without fitting
its amplitudes, phases, or reference time to the direct time-domain
solution.

Table~\ref{tab:electric-coefficients-main} lists the nine dimensionless
QNM frequencies $\Omega_{\lambda n}=M\omega_{\lambda n}$ obtained by
the matrix continued-fraction method and the corresponding complex
excitation coefficients $\mathcal C_4^{\lambda n}$ of the field $\psi_4$.
For the same $\ell=2$ and $Q/M=0.1$, both the real and imaginary
parts of the three fundamental frequencies agree with those in Fig.~1
of Ref.~\cite{Takahashi:2025resonance} at $g_{a\gamma\gamma}=28.2$
within the graphical resolution. The six overtone frequencies are
consistent with the trajectories in the left panel of Fig.~3 of
that reference. The figure does not mark $g_{a\gamma\gamma}=28.2$,
so it allows only a qualitative check. Appendix~\ref{app:frequencyaccuracy}
tests numerical convergence for all nine modes.

All nine modes have $\operatorname{Im}\Omega_{\lambda n}<0$.
Within each family the real frequency decreases and the damping rate
increases with overtone number. The dimensionless amplitude damping
time $1/|\operatorname{Im}\Omega_{\lambda n}|$, over which a mode's
amplitude decreases by a factor of $e$, is approximately
$9.9$--$11.3$ for the fundamentals, $3.3$--$3.7$ for the first
overtones, and $1.9$--$2.1$ for the second overtones. The physical damping
time is obtained by multiplying these values by $M$.
The gravity-led and electromagnetic-led frequencies are close at each
$n$, reflecting the proximity to the avoided crossings discussed in
Ref.~\cite{Takahashi:2025resonance}. The axion-led modes oscillate faster
and damp more rapidly at the same $n$.

At $T_0=120$, the first gravity-led overtone has an excitation
coefficient comparable in magnitude to that of its fundamental.
Its shorter damping time limits its importance mainly to early
ringdown. Since Eq.~\eqref{eq:electric-sum} is a coherent sum,
relative phases determine whether the modes reinforce or cancel
one another. For instance, the $g_{\rm o}$ and $e_{\rm o}$
fundamental contributions to $\psi_4$ at $T_0$ have a combined
complex amplitude of modulus $0.191$, compared with $0.390$ for the
sum of their moduli. This partial cancellation is consistent with
the interference discussed in Ref.~\cite{Takahashi:2026ringdown}.
The odd metric amplitude $H_o$ also depends on $\psi_5$
through Eq.~\eqref{eq:metricdetectorsodd}.

For comparison, we also evolve the coupled equations for
Eq.~\eqref{eq:electric-source} directly in time. At $X_e=60$,
linearity gives
\begin{equation}
 \psi_I^{\rm TD}(T)=\sum_{b=3}^{5}\psi_{I,b}^{\rm TD}(T),
 \qquad I=3,4,5,
 \label{eq:electric-direct-sum}
\end{equation}
where $\psi_{I,b}^{\rm TD}$ is the response to the individual
velocity~\eqref{eq:electric-input-vectors}. In Fig.~\ref{fig:electric-ringdown}(a)--(c)
we compare the TD signal with Eq.~\eqref{eq:electric-sum} for the
three fundamentals and for all nine modes, including their
negative-frequency partners in both cases.

For the simultaneous excitation, we compute the relative errors
in the QNM reconstruction over $120\leq T\leq160$ using
Eq.~\eqref{eq:error}.
For $(\psi_3,\psi_4,\psi_5)$, the errors are $(60.6,73.3,79.9)\%$
when only the fundamental modes are included. Adding the first
overtones ($n=1$) reduces the errors to $(21.5,17.3,12.3)\%$, and
further adding the second overtones ($n=2$) reduces them to
$(5.35,8.54,10.0)\%$. These results show that the first two overtones
are important for reconstructing the early ringdown waveforms.

The errors of the finite sum exceed both the change in excitation
matrices under radial refinement ($2.6\times10^{-12}$ or less in
relative Frobenius norm) and the TD grid error by many orders of
magnitude (Appendices~\ref{app:frequencyaccuracy} and~\ref{app:tdaccuracy}).

\subsection{Late-time residual and nonpole contributions}
\label{sec:electric-tail}

The improvement found in the preceding subsection is restricted
to the early comparison window. As the overtones decay, the waveform
reconstruction becomes less sensitive to their inclusion. Over
$150\leq T\leq190$, the relative reconstruction errors for
$(\psi_3,\psi_4,\psi_5)$ are $(6.48,8.10,9.58)\%$ for the three
fundamental modes and $(6.62,8.25,9.70)\%$ for the nine modes with
$n\leq2$. Thus, including more QNMs does not necessarily improve
the reconstruction at later starting times.

Figure~\ref{fig:electric-ringdown}(d)--(f) shows the transition
from exponentially damped ringdown to a slowly decaying late-time
signal. The difference $\psi_I^{[2]}-\psi_I^{[0]}$ consists solely of
the first and second overtones and hence decays more rapidly than the
fundamental-mode sum. For example, the gravity-led first-overtone damping factor relative
to that of the fundamental, evaluated over $T-T_0=130$ from $T_0=120$
to $T=250$, is approximately $3.8\times10^{-11}$. This explains the overlap of the fundamental-only
and overtone-inclusive curves at late times in Fig.~\ref{fig:electric-ringdown}.

In Fig.~\ref{fig:electric-ringdown}(d)--(f), the black TD curves
eventually decay more slowly than either QNM sum. The purple
residuals then trace the TD signal. Backscattering by the long-range potential at
large radii delays part of the initial disturbance. This process
produces a tail associated with the branch point of the retarded
Green function at $\omega=0$
\cite{Price:1972tails,Leaver:1986gd,Ching:1995tail}.

To isolate the part that controls the late-time power law, we
deform the inverse transform~\eqref{eq:retardedinverse} near the
branch point. Along the cut $\omega=-i\nu$ ($\nu>0$), we
approach the imaginary axis from real parts $\pm\Delta\omega_R$
and define the right-minus-left discontinuity
$\Delta G_E=\lim_{\Delta\omega_R\to0^+}[G_E(\Delta\omega_R-i\nu)
-G_E(-\Delta\omega_R-i\nu)]$, suppressing the radial arguments.
The tail is generated by the same initial velocities as the QNMs.
We form the source $\bm S=\sum_{b=3}^5\bm S_b$ by inserting
Eq.~\eqref{eq:electric-input-vectors} into Eq.~\eqref{eq:initialdatasource}
with $X_e$ in place of $X$. At the observation radius $r_o$, the
contribution from $0<\nu<\nu_c$ with $M\nu_c\ll1$ is
\begin{equation}
 \begin{aligned}
 \psi_I^{\rm Tail}(T)&=\int_0^{\nu_c} {\rm d}\nu\,
 \varrho_I(\nu)e^{-\nu MT},\\
 \varrho_I(\nu)&=\frac{1}{2\pi i}\int_{r_h}^{\infty}{\rm d}r'\,
 [\Delta G_E(r_o,r';-i\nu)\bm S(r')]_I.
 \end{aligned}
 \label{eq:electric-tail-integral}
\end{equation}
Here $\varrho_I$ is the spectral weight at the observer.
For the Gaussian initial data studied by Casals and Ottewill in
Schwarzschild spacetime \cite{CasalsOttewill:2012large}, the full response remains finite.
When evaluated separately from the other contributions to the
retarded response, the branch-cut integral diverges at its
high-frequency end for any finite time. This divergence arises because the Gaussian factor
grows exponentially in $\nu^2$, faster than $e^{-\nu MT}$ decays.
Our late-time argument uses only the neighborhood of $\nu=0$ in Eq.~\eqref{eq:electric-tail-integral}.

At earlier times the residual also contains omitted overtones
($n\geq3$) and the prompt response from direct propagation and
nonresonant scattering. Once these contributions and the retained QNMs have
decayed sufficiently, we expect
\begin{equation}
 \psi_I^{\rm TD}(T)-\psi_I^{[2]}(T)
 \simeq \psi_I^{\rm TD}(T)
 \simeq \psi_I^{\rm Tail}(T)\,.
 \label{eq:electric-tail-approx}
\end{equation}
This accounts for the overlap of the residual and time-domain
amplitudes in the lower panels of Fig.~\ref{fig:electric-ringdown}.

To test whether the late-time residual follows a power law, we define
its local decay index at fixed observation radius by
\begin{equation}
 p_{\rm tail}(T)=-\frac{{\rm d}\log
 |\psi_I^{\rm TD}(T)-\psi_I^{[2]}(T)|}{{\rm d}\log T},
 \label{eq:electric-local-decay}
\end{equation}
where the dependence on $I=3,4,5$ is implicit and $T=t/M$ is measured
from the initial slice $T=0$. If the residual is proportional
to $T^{-p}$, then $p_{\rm tail}=p$. We divide the change in the
logarithm of the absolute residual between $T-2$ and $T+2$ by the
corresponding change in $\log T$ and reverse the sign. For
$(\psi_3,\psi_4,\psi_5)$ the indices decrease from
$(7.364,7.355,7.349)$ at $T=400$ to $(7.249,7.242,7.239)$ at
$T=480$. Power-law fits over $400\leq T\leq500$
give exponents $(7.288,7.281,7.277)$. Appendix~\ref{app:tdaccuracy}
reports the grid convergence over this interval.

If $\varrho_I(\nu)\sim \mathcal P_I\nu^{2\ell+2}$ with $\mathcal P_I$ a nonzero constant, the
change of variable $z=\nu MT$ in Eq.~\eqref{eq:electric-tail-integral}
takes the upper limit to $\nu_c MT\to\infty$ at late times. The
integral of $z^{2\ell+2}e^{-z}$ then gives
\begin{equation}
 \psi_I^{\rm Tail}(T)\simeq
 \frac{\mathcal P_I(2\ell+2)!}{(MT)^{2\ell+3}}.
 \label{eq:electric-tail-power}
\end{equation}
For $\ell=2$, Eq.~\eqref{eq:electric-tail-power} gives the
fixed-radius Price law $T^{-7}$ for generic localized data
\cite{Price:1972tails,Leaver:1986gd,Ching:1995tail,Gundlach:1993tp}.
At finite times, the local decay index can depend on
the observer radius and the choice of time origin.
For all three fields, the observed decrease of
$p_{\rm tail}$ toward 7 is consistent with this
asymptotic decay.

\section{Five-family excitation in dyonic backgrounds}
\label{sec:dyonic}

\subsection{Backgrounds, QNM spectra, and excitation coefficients}
\label{sec:dyonic-spectra}

At $\ell=2$ and $Q/M=0.6$, we compute all five families through
$n=2$ on the six backgrounds in Table~\ref{tab:backgrounds}.
At $\eta=0$ the two couplings $\bar g=5$ and $0.9$ give
the same RN geometry. With
both charges present, the axion profile modifies this geometry
through Eqs.~\eqref{eq:backgroundlapse}--\eqref{eq:backgroundsystem}.
We use the five-field spectral modes in both parts of
Eq.~\eqref{eq:residue} (Appendix~\ref{app:residuecalculation}).
For the interference calculation in Sec.~\ref{sec:asymptoticinterference},
we also compute the $g_{\rm o}$ and $e_{\rm o}$ modes at
$(\bar g,\eta)=(5,0.05)$ by direct radial matching alone.
These six modes are additional to the 90 modes checked in
Appendix~\ref{app:frequencyaccuracy}.

The TD calculations at $\bar g=5$ include six further magnetic
fractions. We use $\eta=0.00625,0.0125,0.025,0.05$ for the
waveform tests in Sec.~\ref{sec:first-order-magnetic} and
Appendix~\ref{app:tdaccuracy}, and $\eta=0.005,0.01$ for the
quadratic correction to the odd-parity energy in
Sec.~\ref{sec:energyconversion}. That section also extends
the TD scan to the purely magnetic limit at both couplings.

We also check whether a quadrupolar instability could affect
the waveforms and radiated energies on the 16 backgrounds of
Sec.~\ref{sec:energyconversion}, including the six in
Table~\ref{tab:backgrounds}. With the time dependence
$e^{-i\Omega T}$, a mode grows exponentially if
$\operatorname{Im}\Omega>0$. The unfiltered spectra of
Eq.~\eqref{eq:spectralqep} contain no candidate with
$\operatorname{Im}\Omega>10^{-7}$ and $|\Omega|<2$. The search
for weakly damped poles on the imaginary axis yields no
converged candidate at either coupling.
At $Q/M=0.6$ and $\eta=0.1$, we track the growing mode
reported at $\bar g=10$ in Ref.~\cite{Zhao:2026dyonic} as we
decrease $\bar g$. The mode reaches zero frequency at
$\bar g\simeq8.631$. Both couplings used in the energy scan,
$\bar g=0.9$ and $5$, lie below this threshold at $\eta=0.1$.
Appendix~\ref{app:frequencyaccuracy} gives the search ranges
and resolution tests.

\begin{table}[!htbp]
\centering
\caption{Background sequence at fixed $Q/M=0.6$, with $r_h=\Mp=1$,
$N_\infty=1$, and $\phi_\infty=0$. The two electric backgrounds
coincide geometrically, but their perturbation couplings differ.}
\label{tab:backgrounds}
\begin{tabular}{ccrrr}
\toprule
$\bar g$ & $\eta$ & $M/r_h$ & $\phi_h/\Mp$ & $N_h$\\
\midrule
0.9 & 0 & 0.55555556 & 0.00000000 & 1.00000000 \\
0.9 & 0.4 & 0.55470628 & -0.07555089 & 0.99705645 \\
5 & 0 & 0.55555556 & 0.00000000 & 1.00000000 \\
5 & 0.1 & 0.55367640 & -0.11085424 & 0.99371829 \\
5 & 0.2 & 0.54922695 & -0.18904253 & 0.98248989 \\
5 & 0.4 & 0.54047755 & -0.23625462 & 0.97546260 \\
\bottomrule
\end{tabular}
\end{table}

We excite one field at a time as in Eq.~\eqref{eq:pulse} and use
$(X_s,\sigma,X_o)=(10,2,40)$ and $T_0=50$ unless stated otherwise.
On each background the kinetic weight $(K_*)_{bb}$ fixes the
amplitude $a_b$ for $\widehat E=1/2$ via Eq.~\eqref{eq:amplitudes}.
For the representative background $(\bar g,\eta)=(5,0.4)$, we obtain
\begin{align}
 (a_1,a_2)&=(1.29958,\,2.15496),\nonumber\\
 (a_3,a_4,a_5)&=(0.531349,\,0.612841,\,0.216831).
 \label{eq:sourceamplitudes}
\end{align}
For comparison, the RN normalization~\eqref{eq:pulseamplitudederivation}
gives $a_3=0.531126$ for $\sigma=2$.
In the basis~\eqref{eq:fixedfields}, $b=1,5$ specify electromagnetic, 
$b=2,4$ gravitational, and $b=3$ axion inputs.

Table~\ref{tab:axion_grav_coefficients} gives the five-field
spectral frequencies at $\eta=0$ and $0.4$ for $\bar g=5$ and
the axion-induced coefficients $C_{23}^{\lambda n}$ and
$C_{43}^{\lambda n}$ at $\eta=0.4$. At $\eta=0$ we independently
check both sectors by continued fractions. We use RN
isospectrality and the uncoupled-axion limit of the odd equations
for the even modes and retain all three coupled fields for the odd
modes. The spectral and continued-fraction values of $\Omega$
differ by less than $4.6\times10^{-9}$ for all 30 modes at
$\bar g=5$ and $0.9$.

At $(\bar g,\eta)=(5,0.4)$, our five fundamental frequencies differ by less
than $6\times10^{-8}$ in $M\omega$ from the values without NED
corrections in Table~I of Ref.~\cite{Zhao:2026dyonic}. We also
compute the first two overtones and the excitation matrices of all
15 modes. Appendix~\ref{app:frequencyaccuracy} checks the frequencies
and excitation matrices by direct matching for all 90 modes on the
six backgrounds.

\begin{table*}[!tbp]
\centering
\caption{QNM frequencies $\Omega=M\omega$ for $\eta=0$ and $0.4$,
with $\ell=2$, $Q/M=0.6$, and $\bar g=5$. For an axion pulse
at $\eta=0.4$ with $X_s=10$, $\sigma=2$, and $\widehat E=1/2$,
the last two columns give the coefficients $C_{23}^{\lambda n}$
and $C_{43}^{\lambda n}$ of $\exp[-i\Omega(T-50)]$ in the
reconstructions of $\psi_2$ and $\psi_4$, respectively, at $X_o=40$
[Eqs.~\eqref{eq:fixedfields} and~\eqref{eq:reconstruction}].
We assign the family labels at $\bar g=\eta=0$ as in
Sec.~\ref{sec:background} and retain them as we vary $\bar g$
at $\eta=0$ and then $\eta$ at fixed $\bar g$.
Values are rounded for display.}
\label{tab:axion_grav_coefficients}
\small
\setlength{\tabcolsep}{4pt}
\begin{tabular}{cccccc}
\toprule
Family & $n$ & $\Omega$ ($\eta=0$) & $\Omega$ ($\eta=0.4$) & $C_{23}$ ($\eta=0.4$) & $C_{43}$ ($\eta=0.4$)\\
\midrule
$g_{\rm e}$ & 0 & $0.3862175-0.0898137i$ & $0.3876958-0.0914222i$ & $-0.01064-0.00518i$ & $-0.00872-0.00239i$\\
$e_{\rm e}$ & 0 & $0.5120109-0.0980166i$ & $0.4956033-0.0987633i$ & $0.00609+0.01254i$ & $0.00569+0.01068i$\\
$g_{\rm o}$ & 0 & $0.3244769-0.0905738i$ & $0.3701322-0.0895190i$ & $0.41226+0.06325i$ & $-0.04735+0.00634i$\\
$e_{\rm o}$ & 0 & $0.4100735-0.0912327i$ & $0.4136866-0.0923107i$ & $-0.41480+0.01666i$ & $0.05236-0.00735i$\\
$a$ & 0 & $0.6533436-0.1046478i$ & $0.6109744-0.1057022i$ & $0.04266+0.00530i$ & $-0.00326+0.00087i$\\
$g_{\rm e}$ & 1 & $0.3601703-0.2761500i$ & $0.3603907-0.2812889i$ & $-0.01077+0.05315i$ & $-0.00134+0.03786i$\\
$e_{\rm e}$ & 1 & $0.4937572-0.2989103i$ & $0.4754357-0.3016109i$ & $0.06231-0.04416i$ & $0.05040-0.04244i$\\
$g_{\rm o}$ & 1 & $0.2856078-0.2849468i$ & $0.3419651-0.2757899i$ & $0.02255-1.69536i$ & $0.04683+0.16113i$\\
$e_{\rm o}$ & 1 & $0.3864106-0.2800182i$ & $0.3898532-0.2833571i$ & $0.08838+1.68290i$ & $-0.02489-0.19966i$\\
$a$ & 1 & $0.6401801-0.3172867i$ & $0.5950389-0.3212080i$ & $0.12010-0.22963i$ & $-0.00185+0.01739i$\\
$g_{\rm e}$ & 2 & $0.3158848-0.4808794i$ & $0.3139968-0.4904900i$ & $0.16663-0.10177i$ & $0.09531-0.07860i$\\
$e_{\rm e}$ & 2 & $0.4629347-0.5126144i$ & $0.4414258-0.5185135i$ & $-0.30670-0.15254i$ & $-0.27487-0.09043i$\\
$g_{\rm o}$ & 2 & $0.2324285-0.5247818i$ & $0.2940948-0.4820691i$ & $-4.53589+4.06863i$ & $0.26042-0.43408i$\\
$e_{\rm o}$ & 2 & $0.3466038-0.4858912i$ & $0.3501135-0.4916870i$ & $4.62940-3.31942i$ & $-0.51286+0.37599i$\\
$a$ & 2 & $0.6176172-0.5386761i$ & $0.5678245-0.5474912i$ & $-1.05889-0.46411i$ & $0.06527+0.00396i$\\
\bottomrule
\end{tabular}
\end{table*}

\textit{Changes in the QNM spectrum.}---
As $\eta$ increases from zero to $0.4$ at $\bar g=5$,
$\operatorname{Re}\Omega$ for $g_{\rm o}$ increases by about
$14\%$, $20\%$, and $27\%$ for $n=0,1,2$, respectively.
The corresponding damping rates $-\operatorname{Im}\Omega$
fall by $1.2\%$, $3.2\%$, and $8.1\%$. The real parts decrease
by $6$--$8\%$ for the axion-led modes and by $3$--$5\%$ for
$e_{\rm e}$, but change by about $1\%$ or less for $g_{\rm e}$
and $e_{\rm o}$. The damping rates of these four families increase
by at most about $2\%$. All tabulated modes remain damped.

The larger shift in $g_{\rm o}$ narrows the frequency separation
$\operatorname{Re}(\Omega_{e_{\rm o}n}-\Omega_{g_{\rm o}n})$
from $(0.0856,0.1008,0.1142)$ at $\eta=0$ to
$(0.0436,0.0479,0.0560)$ at $\eta=0.4$ for $n=0,1,2$.
By Eq.~\eqref{eq:reconstruction}, a smaller gap slows the relative
phase evolution. Two initially out-of-phase contributions can then
continue to cancel for longer if their amplitudes remain comparable.

\begin{figure*}[!tbp]
 \centering
 \begin{overpic}[width=\textwidth]{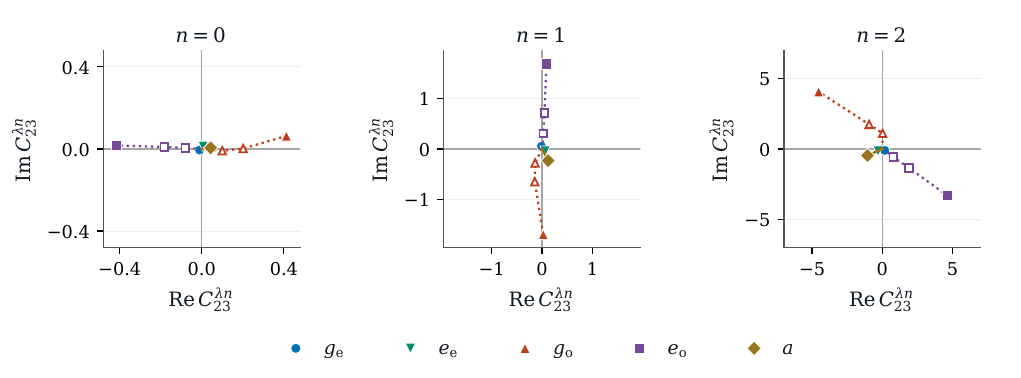}
  \put(12.24,29.8){\makebox(0,0){\small (a)}}
  \put(45.61,29.8){\makebox(0,0){\small (b)}}
  \put(78.94,29.8){\makebox(0,0){\small (c)}}
 \end{overpic}
 \caption{Complex coefficients $C_{23}^{\lambda n}$ of the even
gravitational response to an axion pulse at $X_o=40$ and $T_0=50$.
We use $\ell=2$, $Q/M=0.6$, $\bar g=5$, and the pulse of
Table~\ref{tab:axion_grav_coefficients}. Panels (a), (b), and (c)
show $n=0,1,2$, respectively. Filled symbols give all five families
at $\eta=0.4$. For $g_{\rm o}$ (upward triangles) and $e_{\rm o}$
(squares), dotted lines run from the origin at $\eta=0$ through
the open symbols at $\eta=0.1,0.2$ to the filled symbols.
The real and imaginary axes have the same scale within each panel.
The scale changes between panels.}
 \label{fig:complex}
\end{figure*}

\textit{Parity mixing and destructive interference.}---
For an axion input, all $C_{23}^{\lambda n}$ vanish at $\eta=0$.
Magnetic charge mixes the parity sectors, allowing the
$g_{\rm o}$ and $e_{\rm o}$ families to contribute to $\psi_2$.
At $\eta=0.4$, their fundamental coefficients have magnitudes
$0.417$ and $0.415$, much larger than
$|C_{23}^{g_{\rm e}0}|=0.0118$
(Table~\ref{tab:axion_grav_coefficients}). To see how these two
large contributions interfere \cite{OshitaBertiCardoso:2025destructive},
we examine their complex values,
\begin{align}
 C_{23}^{g_{\rm o}0}&=0.412261+0.063247i,\nonumber\\
 C_{23}^{e_{\rm o}0}&=-0.414803+0.016660i.
 \label{eq:interferingpair}
\end{align}
Their nearly opposite phases reduce the magnitude of the complex sum at $T_0=50$ to $0.080$, compared with the sum of magnitudes $0.832$. For $n=0,1,2$, the cancellation is quantified by
\begin{equation}
 \frac{|C_{23}^{g_{\rm o}n}+C_{23}^{e_{\rm o}n}|}
 {|C_{23}^{g_{\rm o}n}|+|C_{23}^{e_{\rm o}n}|}
 \simeq (0.096,\,0.033,\,0.064),
 \label{eq:cancellation}
\end{equation}
where zero means complete cancellation and unity means that the
phases coincide. In each panel of Fig.~\ref{fig:complex}, the filled upward
triangle and square lie on nearly opposite sides of the origin. Equation~\eqref{eq:cancellation} measures cancellation
for this pair at one position and one reference time. The phases
and amplitudes evolve according to Eq.~\eqref{eq:reconstruction}.
Section~\ref{sec:asymptoticinterference} examines their interference
in the energy radiated over a finite interval.

At $\bar g=5$ and $\eta=0.1,0.2,0.4$, the magnitudes of the two
fundamental coefficients are $(0.101,0.202,0.417)$ for $g_{\rm o}$
and $(0.0806,0.183,0.415)$ for $e_{\rm o}$. Such growth and
cancellation also occur in resonant excitation near avoided
crossings \cite{Motohashi:2025resonant,Yang:2025res,OshitaBertiCardoso:2025destructive,Takahashi:2025resonance,Takahashi:2026ringdown}.
Previous studies have related such resonances to exceptional
points \cite{Macedo:2026EP,Jenks:2026,ZhaoZi:2026} and examined
their detectability in ringdown signals \cite{Imafuku:2026}.

To test a simple inverse-gap dependence, we factor out the leading
$\eta$ dependence of the even response derived below. For the complex
gap $\Delta\Omega_n=\Omega_{e_{\rm o}n}-\Omega_{g_{\rm o}n}$,
the product $|C_{23}^{g_{\rm o}n}|\,|\Delta\Omega_n|/\eta$ takes
the values $(0.0808,0.0674,0.0455)$ for $n=0$, $(0.294,0.250,0.206)$
for $n=1$, and $(1.36,0.904,0.866)$ for $n=2$, in order of increasing
$\eta$. The product varies appreciably at each $n$, whereas a simple
inverse-gap law would give a constant. Both the source overlap and
the projection onto $\psi_2$ can vary with charge. These data alone
therefore establish neither an avoided crossing nor an exceptional point.

At $\eta=0.4$, reducing $\bar g$ from $5$ to $0.9$ lowers
$|C_{23}^{g_{\rm o}0}|$ and $|C_{23}^{e_{\rm o}0}|$ to $0.0767$
and $0.166$, respectively, while $|C_{23}^{a0}|$ rises from
$0.0430$ to $0.0948$. Thus the coupling also changes the relative
weights of the three families.

\subsection{Even gravitational response at small magnetic charge}
\label{sec:first-order-magnetic}

We first examine how the even waveform excited by an axion
pulse grows with $\eta$. We then derive its leading term from a
driven equation on electric RN and test the result against the
full five-field evolution. Here we expand in the background charge
fraction while keeping the perturbation equations linear.

\begin{figure*}[!tbp]
 \centering
 \begin{overpic}[width=\textwidth]{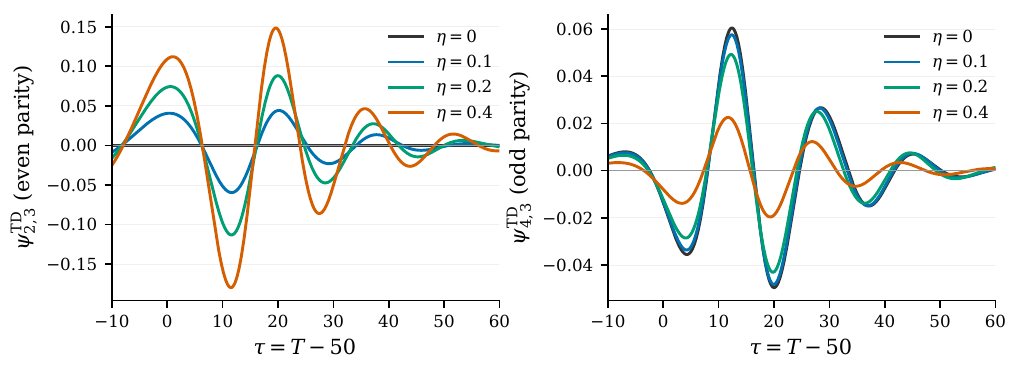}
  \put(13.26,33.04){\makebox(0,0){\small (a)}}
  \put(61.82,33.04){\makebox(0,0){\small (b)}}
 \end{overpic}
 \caption{Gravitational master fields at $X_o=40$ from the full TD
evolution of an axion velocity pulse ($b=3$). Panels (a) and (b)
show the even field $\psi_{2,3}^{\rm TD}$ and the odd field
$\psi_{4,3}^{\rm TD}$, respectively, versus $\tau=T-50$.
We fix $\ell=2$, $Q/M=0.6$, $\bar g=5$, $(X_s,\sigma)=(10,2)$,
and $\widehat E=1/2$. Black, blue, green, and orange correspond to
$\eta=0,0.1,0.2,0.4$, respectively. The black curve in (a) lies
on the zero line. The two master fields have different normalizations
[Eq.~\eqref{eq:fixedfields}]. Equations~\eqref{eq:metricdetectors}
and~\eqref{eq:metricdetectorsodd} give the metric amplitudes.}
 \label{fig:paritywave}
\end{figure*}

Panels (a) and (b) of Fig.~\ref{fig:paritywave} show the even and
odd gravitational master fields, respectively, at $X_o=40$ for an
axion pulse centered at $X_s=10$.
We evolve the full five-field system on the four $\bar g=5$
backgrounds in Table~\ref{tab:backgrounds}, keeping $\sigma=2$
and $\widehat E=1/2$ fixed.

At $\eta=0$, the axion excites the odd gravitational field through
the electromagnetic perturbation. The even response vanishes. As
$\eta$ increases to $0.1$, $0.2$, and $0.4$, the first deep minimum
of $\psi_{2,3}^{\rm TD}$ reaches approximately $-0.06$, $-0.11$,
and $-0.18$, respectively. The main positive peak of
$\psi_{4,3}^{\rm TD}$ falls from about $0.060$ at $\eta=0$ to
$0.023$ at $\eta=0.4$. The two master fields have different
normalizations, so their peak heights do not measure the energy
partition. We first explain the emergence of the even waveform.
Section~\ref{sec:energyconversion} quantifies the energy in each
parity.

\textit{Leading-order prediction around the electric limit.}---
The key constraint on the small-$\eta$ response is the symmetry
under magnetic-charge reversal derived in
Appendix~\ref{app:paritycovariance}. We group the fields by their
parity at $\eta=0$, writing $\bm\psi_e=(\psi_1,\psi_2)^{\rm T}$
and $\bm\psi_o=(\psi_3,\psi_4,\psi_5)^{\rm T}$.
For an axion pulse of fixed sign, $X_s$, $\sigma$, and $\widehat E$,
Eq.~\eqref{eq:magIVP} gives $\bm\psi_e(-\eta)=-\bm\psi_e(\eta)$
and $\bm\psi_o(-\eta)=\bm\psi_o(\eta)$. The metric amplitudes
transform in the same way [Eq.~\eqref{eq:parityresponse}].
For solutions analytic near $\eta=0$, it follows that
\begin{equation}
 \bm\psi_o=\bm\psi_o^{(0)}+O(\eta^2),\qquad
 \bm\psi_e=\eta\bm\psi_e^{(1)}+O(\eta^3).
 \label{eq:magfieldexpansion}
\end{equation}
Here the superscripts denote orders in $\eta$.
Thus the first allowed even response is linear in $\eta$, whereas the
odd response receives corrections starting at $O(\eta^2)$. To predict
the leading even waveform, we need to determine only
$\bm\psi_o^{(0)}$ and $\bm\psi_e^{(1)}$.

We write the $5\times5$ matrices in Eq.~\eqref{eq:timeevolution}
in blocks corresponding to the even and odd sectors,
\begin{equation}
 \mathcal A=\begin{pmatrix}
 \mathcal A_{ee}&\mathcal A_{eo}\\
 \mathcal A_{oe}&\mathcal A_{oo}
 \end{pmatrix},\quad
 \mathcal B=\begin{pmatrix}
 \mathcal B_{ee}&\mathcal B_{eo}\\
 \mathcal B_{oe}&\mathcal B_{oo}
 \end{pmatrix}.
 \label{eq:magmatrixblocks}
\end{equation}
The first block index specifies the sector of the equations and the
second specifies the sector of the fields on which the block acts.
The $ee$ and $oo$ blocks have dimensions $2\times2$ and $3\times3$,
while the $eo$ and $oe$ blocks have dimensions $2\times3$ and
$3\times2$, respectively. The off-diagonal blocks vanish at $\eta=0$.

Substituting Eq.~\eqref{eq:magfieldexpansion} into
Eq.~\eqref{eq:timeevolution} and collecting the terms at zeroth order
in $\eta$ in the odd sector and at first order in the even sector, we obtain
\begin{equation}
 \begin{aligned}
  \mathscr L_o\bm\psi_o^{(0)}&=0,\\
  \mathscr L_e\bm\psi_e^{(1)}&=-\mathcal V_{eo}\bm\psi_o^{(0)}.
 \end{aligned}
 \label{eq:forcedeven}
\end{equation}
Here the wave operators on the purely electric background are defined by
\begin{equation}
 \mathscr L_\alpha=(\partial_T^2-\partial_X^2)\mathbf{1}_\alpha
 -[M\mathcal A_{\alpha\alpha}]_0\partial_X
 -[M^2\mathcal B_{\alpha\alpha}]_0,
 \label{eq:magsectoroperators}
\end{equation}
where $\alpha=e,o$ denotes the even or odd sector, respectively.
The matrices $\mathcal A_{\alpha\alpha}$ and $\mathcal B_{\alpha\alpha}$
are the diagonal blocks in Eq.~\eqref{eq:magmatrixblocks}, acting within
sector $\alpha$. We use $\mathbf{1}_e=\mathbf{1}_2$ and $\mathbf{1}_o=\mathbf{1}_3$, and $[\cdots]_0$
denotes evaluation at $\eta=0$.
The first-order coupling operator mapping the odd fields to the even
sector is
\begin{equation}
 \mathcal V_{eo}=-[\partial_\eta(M\mathcal A_{eo})]_0\partial_X
 -[\partial_\eta(M^2\mathcal B_{eo})]_0.
 \label{eq:magmix}
\end{equation}
In the source $-\mathcal V_{eo}\bm\psi_o^{(0)}$, the two
matrix derivatives in Eq.~\eqref{eq:magmix} multiply
$\partial_X\bm\psi_o^{(0)}$ and $\bm\psi_o^{(0)}$, respectively.
We take the derivatives with respect to $\eta$ at fixed $(T,X)$,
$Q/M$, $\bar g$, and $r_h$ along the branch connected to electric RN.

Only the magnetic field and axion profile vary at first order in
$\eta$. Appendix~\ref{app:rnvariation} derives their variations
$[\partial_\eta B]_0=q_0/r^2$ and $[\partial_\eta\phi]_0=\phi_1(r)$
[Eq.~\eqref{eq:rnscalarprofile}], where $q_0$ is the electric charge
at $\eta=0$. They determine the two matrix derivatives and thus
the driving term in Eq.~\eqref{eq:forcedeven}. Numerically we differentiate
the full matrix blocks in Eq.~\eqref{eq:magmix} by centered
differences at fixed $X$ (Appendix~\ref{app:tdaccuracy}).
For a step $\Delta\eta$ in the magnetic fraction, the off-diagonal
blocks at $-\Delta\eta$ are the negatives of those at $+\Delta\eta$
(Appendix~\ref{app:chargereversal}).

We first solve the odd equation in Eq.~\eqref{eq:forcedeven} on RN
for the normalized axion pulse. We then use
$-\mathcal V_{eo}\bm\psi_o^{(0)}$ as the source in the even equation.
Both $\bm\psi_e^{(1)}$ and $\partial_T\bm\psi_e^{(1)}$ vanish
initially because the pulse excites only the axion at $T=0$.
We thus obtain the leading even response $\eta\bm\psi_e^{(1)}$
entirely on RN without a QNM expansion.

\begin{figure}[!htbp]
 \centering
 \includegraphics[width=\columnwidth]{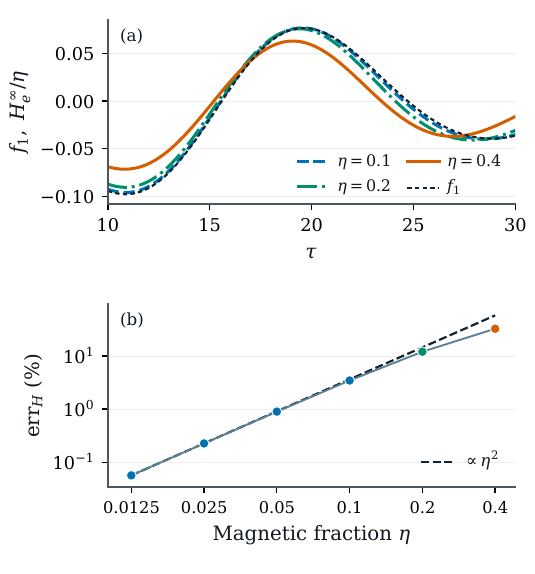}
 \caption{Even-parity metric waveform at future null infinity
for the axion pulse of Fig.~\ref{fig:paritywave}.
(a) The linear coefficient $f_1(\tau)$ from the driven electric RN
equation [Eqs.~\eqref{eq:forcedeven} and~\eqref{eq:magprojection}]
and the full TD waveform divided by $\eta$ for $\eta=0.1,0.2,0.4$.
(b) Relative error $\mathrm{err}_H$ of $H_e^\infty/\eta$ with
respect to $f_1$ [Eq.~\eqref{eq:forced-wave-error}], in percent
over $10\leq\tau\leq30$. Points are blue for $\eta\leq0.1$,
green for $\eta=0.2$, and orange for $\eta=0.4$. The solid
line connects the six values. The dashed line shows the $\eta^2$
scaling normalized at $\eta=0.0125$.}
 \label{fig:forcedmagnetic}
\end{figure}

\textit{Waveform test at future null infinity.}---
We compare the even metric waveform [Eq.~\eqref{eq:metricdetectors}]
from the driven RN equation with the full five-field evolution
at finite $\eta$. To extract the waveform at future null infinity,
we fit the values at $X_o=120,160,200,240$ to a quadratic in $M/r_o$
and take its constant term. We account for the different propagation
times by performing the fit at fixed dimensionless retarded time
\begin{equation}
 \tau=u/M-X_s=T-X_o-X_s,
 \label{eq:retarded-window-time}
\end{equation}
where $u=t-r_*$ and the last expression applies at
$X_o=r_*(r_o)/M$. By Eq.~\eqref{eq:parityresponse}, only odd
powers of $\eta$ enter $H_e^\infty$. We obtain the linear term
by applying the asymptotic limit of Eq.~\eqref{eq:metricdetectors}
to the gravitational component $\psi_2^{(1)}$ of the driven
solution in Eq.~\eqref{eq:forcedeven}. At fixed $\tau$ we find
\begin{equation}
 \begin{aligned}
 H_e^\infty(\tau;\eta)&=\eta f_1(\tau)+O(\eta^3),\\
 f_1(\tau)&=\frac{4}{L(L-2)}(\psi_2^{(1)})^\infty(\tau).
 \end{aligned}
 \label{eq:magprojection}
\end{equation}
The function $f_1$ is the coefficient of the term linear in $\eta$
and is independent of $\eta$. Figure~\ref{fig:forcedmagnetic}(a)
compares $f_1$ computed on
RN with $H_e^\infty/\eta$ from the full dyonic evolutions over
$10\leq\tau\leq30$. Panel (b) shows their relative difference,
\begin{equation}
 \mathrm{err}_H(\eta)=\frac{\|H_e^\infty/\eta-f_1\|}{\|f_1\|}.
 \label{eq:forced-wave-error}
\end{equation}
We use the discrete norm defined after Eq.~\eqref{eq:error} on
2001 equally spaced samples with $\Delta\tau=0.01$. The next term in
$H_e^\infty/\eta$ is quadratic in $\eta$, so
$\mathrm{err}_H=O(\eta^2)$. The dashed line shows this scaling,
normalized at $\eta=0.0125$. For the three smallest values of $\eta$
in Fig.~\ref{fig:forcedmagnetic}(b), $0.0125$, $0.025$, and $0.05$, the
errors are $0.0566\%$, $0.226\%$, and $0.895\%$, respectively.

To test the quadratic scaling, we evaluate the effective power
\begin{equation}
 p_{\rm eff}(\eta)=
 \frac{\log[\mathrm{err}_H(2\eta)/\mathrm{err}_H(\eta)]}{\log 2}.
 \label{eq:magnetic-effective-power}
\end{equation}
For an exact power law $\mathrm{err}_H\propto\eta^p$, this ratio
gives $p$. Using the unrounded errors, we obtain
$p_{\rm eff}=1.997$ at $\eta=0.0125$ and $1.987$ at $\eta=0.025$,
close to the predicted value of $2$. At $\eta=0.1,0.2,0.4$,
the errors rise to $3.45\%$, $12.0\%$, and $32.5\%$, respectively,
as higher orders in $\eta$ become important.
Appendix~\ref{app:tdaccuracy} tests the sensitivity of
$\mathrm{err}_H$ and $p_{\rm eff}$ to the grid and the extrapolation
to infinity and compares $f_1$ with an independent estimate from
full dyonic evolutions.

\textit{Energy test over the same interval.}---
We next test whether the first-order waveform in Eq.~\eqref{eq:magprojection}
also predicts the even-parity gravitational energy radiated to future null
infinity over $10\leq\tau\leq30$. We denote this retarded-time interval
by $\mathcal T$. From Eqs.~\eqref{eq:GWflux} and~\eqref{eq:GWfluxprefactor},
the even-parity contribution to the gravitational energy flux $\mathcal F_G$ is
$\mathcal N_\ell|\partial_u H_e^\infty|^2$. Since $u=M(\tau+X_s)$ on each background,
we have ${\rm d}u=M{\rm d}\tau$ and $\partial_u=M^{-1}\partial_\tau$.
Integrating the even-parity flux over the corresponding time interval gives
\begin{equation}
 E_{\rm GW}^e(\mathcal T)=\frac{\mathcal N_\ell}{M}
 \int_{10}^{30}|\partial_\tau H_e^\infty|^2\,{\rm d}\tau.
 \label{eq:evenradiatedenergy}
\end{equation}
We define the conversion efficiency from axion energy to even-parity gravitational radiation over $\mathcal T$ as
\begin{equation}
 \epsilon_{e\leftarrow\phi}(\mathcal T;\eta)=\frac{E_{\rm GW}^e(\mathcal T)}{E^{(2)}},
 \label{eq:evenconversionefficiency}
\end{equation}
where $E^{(2)}=\widehat E/M$ is the initial axion pulse energy [Eq.~\eqref{eq:initialenergy}]. The factors of $M$ cancel in this ratio.
The charge-reversal relation~\eqref{eq:parityresponse} holds for every $\tau$, so $\partial_\tau H_e^\infty$ is also odd in $\eta$.
For a smooth response, differentiating Eq.~\eqref{eq:magprojection} gives
$\partial_\tau H_e^\infty=\eta\partial_\tau f_1+O(\eta^3)$.
Substituting this expansion into Eq.~\eqref{eq:evenradiatedenergy} and using Eq.~\eqref{eq:evenconversionefficiency}, we obtain
\begin{align}
 \epsilon_{e\leftarrow\phi}(\mathcal T;\eta)&=c_2(\mathcal T)\eta^2+O(\eta^4),
 \label{eq:quadraticactivation}\\
 c_2(\mathcal T)&=\frac{\mathcal N_\ell}{\widehat E}
           \int_{10}^{30}(\partial_\tau f_1)^2\,{\rm d}\tau\geq0.
 \label{eq:magc2}
\end{align}
For the standard axion pulse at $\bar g=5$, the driven RN
equation~\eqref{eq:forcedeven} and Eq.~\eqref{eq:magc2} give
$c_2(\mathcal T)\simeq0.037318$. Appendix~\ref{app:tdaccuracy} tests the
sensitivity of this coefficient to the grid and extrapolation.

At $\eta=0.05$, the predicted efficiency $c_2(\mathcal T)\eta^2=0.00933\%$
agrees with the full five-field result $0.00935\%$ to a relative
difference of $0.22\%$. At $\eta=0.2$, the full result is
$0.96\%$ below the prediction even though the waveform error
is $12\%$ [Fig.~\ref{fig:forcedmagnetic}(b)].

\section{Waveform prediction and radiated gravitational energy}
\label{sec:waveforms}

We now solve the full five-field equations at $\ell=2$ and
$Q/M=0.6$ without expanding in $\eta$. We test how accurately
the QNM sum reproduces the gravitational waveforms at $X_o=40$
and the energy radiated to future null infinity during early
ringdown. We then use the full TD signal, including the prompt
response, to determine how much of the initial axion energy
emerges in each gravitational parity.

\subsection{Waveform reconstruction with overtones}
\label{sec:ringdownwindow}

We test when adding overtones improves the QNM reconstruction
of gravitational waveforms at $X_o=40$. Since mode excitation
depends on the initial data
\cite{Chavda:2025,DeAmicis:2026,Svyatkovskyy:2026filter,Svyatkovskyy:2026interference,VelezTartajo:2026play},
we vary the input field and the pulse profile. In each evolution
all fields initially vanish and only field $b$ has the Gaussian
initial velocity~\eqref{eq:pulse}, normalized to $\widehat E=1/2$.
Unless stated otherwise, we use $(\bar g,\eta)=(5,0.4)$
and $(X_s,\sigma)=(10,2)$.

Equation~\eqref{eq:reconstruction} includes $0\leq n\leq N_o$
in each of the five families. For $N_o=0,1,2$ we sum 5, 10, and 15
modes with $\operatorname{Re}\Omega_j>0$, respectively, and their
reality partners. The initial data and the residues in
Appendix~\ref{app:residuecalculation} fix the coefficients in
Eq.~\eqref{eq:excitationcoefficient}. We do not fit the TD waveforms
or readjust the coefficients as we add overtones.

\begin{figure*}[!tbp]
 \centering
 \begin{overpic}[width=0.92\textwidth]{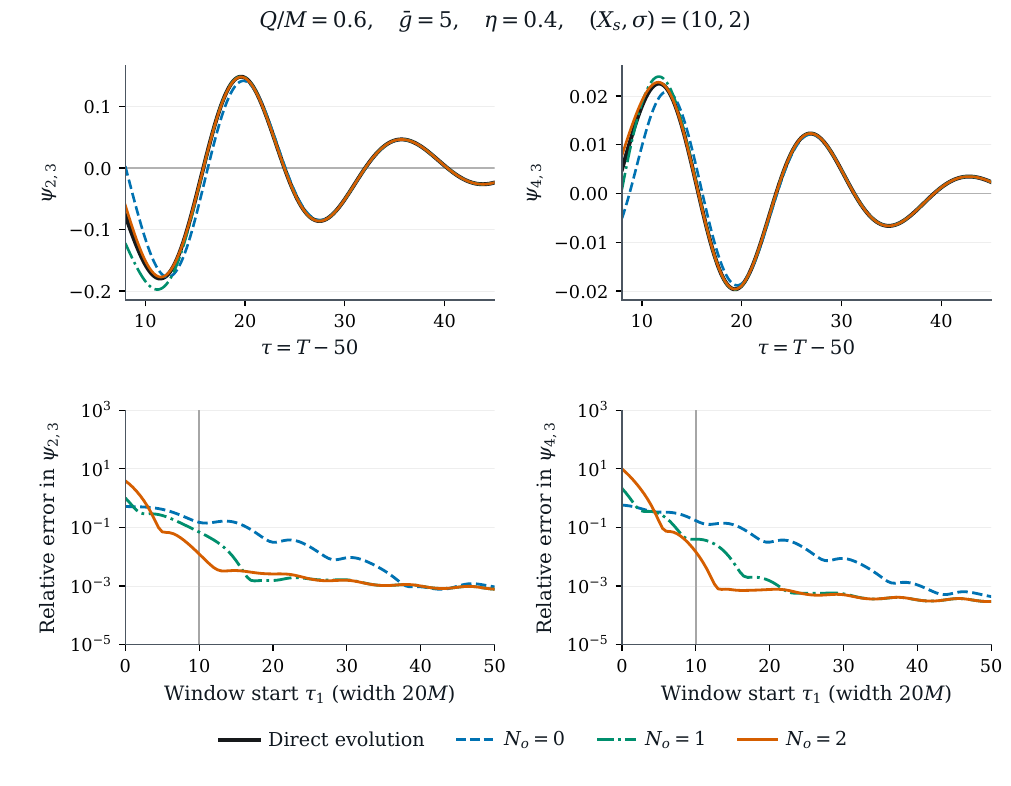}
  \put(46.39,68.83){\makebox(0,0){\small (a)}}
  \put(95.46,68.83){\makebox(0,0){\small (b)}}
  \put(46.39,34.6){\makebox(0,0){\small (c)}}
  \put(95.46,34.6){\makebox(0,0){\small (d)}}
 \end{overpic}
 \caption{Gravitational master fields excited by an axion pulse
($b=3$) at $\ell=2$, $(Q/M,\bar g,\eta)=(0.6,5,0.4)$,
$(X_s,\sigma,X_o)=(10,2,40)$, and $\widehat E=1/2$.
Panels (a) and (b) show $\psi_{2,3}$ and $\psi_{4,3}$, respectively,
as functions of $\tau=T-50$ over $8\leq\tau\leq45$. Black curves show the TD evolutions.
The QNM sums~\eqref{eq:reconstruction} include all modes with
$0\leq n\leq N_o$ in each family for $N_o=0$ (blue dashed),
$1$ (green dot-dashed), and $2$ (orange solid).
Panels (c) and (d) show the individual relative errors
$\mathrm{err}_{23}^{[N_o]}$ and $\mathrm{err}_{43}^{[N_o]}$
[Eq.~\eqref{eq:error}] as functions of the start time $\tau_1$.
Each error uses the interval $[\tau_1,\tau_1+20]$. The gray
lines mark $\tau_1=10$, corresponding to $10\leq\tau\leq30$.}
 \label{fig:dyonicwave}
\end{figure*}

\textit{Choice of the ringdown interval.}---
For an axion pulse ($b=3$), panels (a) and (b) of
Fig.~\ref{fig:dyonicwave} compare the QNM sums with the TD waveforms
for $\psi_{2,3}$ and $\psi_{4,3}$ over $8\leq\tau\leq45$,
where $\tau=T-50$. The sum through $n=2$ follows the first
trough of $\psi_{2,3}$ and the first peak of $\psi_{4,3}$ more
closely than the fundamentals alone. The overtones decay faster
than the fundamentals
(Table~\ref{tab:axion_grav_coefficients}), so the $N_o=2$ sum (orange)
approaches the fundamental-mode sum (blue), which tracks the
TD signal (black) at later times.

Panels (c) and (d) show the error in each waveform [Eq.~\eqref{eq:error}]
as we vary the start $\tau_1$ of the interval $[\tau_1,\tau_1+20]$
of duration $20M$. At $\tau_1=0$, both errors are largest for
$N_o=2$. This interval includes the signal at $\tau<8$,
which the upper panels do not show.
At $\tau=0$ the second overtones alone contribute
$2\operatorname{Re}\sum_\lambda C_{I3}^{\lambda 2}\simeq-2.21$
for $I=2$ and $-0.73$ for $I=4$
[Eq.~\eqref{eq:reconstruction} and Table~\ref{tab:axion_grav_coefficients}].
Adding these terms to the $N_o=1$ sum increases the two errors
over $0\leq\tau\leq20$ by factors of $3.8$ and $4.6$, respectively.
The prompt response and omitted overtones ($n\geq3$) may
still contribute (Sec.~\ref{sec:electric-tail})
\cite{Leaver:1986gd,NollertPrice:1999,Besson:2025Keldysh}.
The errors alone cannot separate their contributions.

The envelope of each $n=2$ term in Eq.~\eqref{eq:reconstruction}
decays as $\exp[(\operatorname{Im}\Omega_{\lambda 2})\tau]$.
By $\tau=10$ it falls below $1\%$ of its value at $\tau=0$
in all five families (Table~\ref{tab:axion_grav_coefficients}).
To study early ringdown after the strongest prompt transient,
we choose $\tau_1=10$ (gray lines), giving \mbox{$\mathcal T=[10,30]$}.
Adding $n=1$ and then $n=2$ reduces both errors at each step.
Over $25\leq\tau\leq45$ the $N_o=2$ errors in $\psi_{2,3}$
and $\psi_{4,3}$ are $1.74\times10^{-3}$ and $5.17\times10^{-4}$,
respectively. These fixed-radius results require no extrapolation.
Under TD grid refinement, both waveforms change by less than
$2.7\times10^{-7}$ in relative norm over $0\leq\tau\leq50$
(Appendix~\ref{app:tdaccuracy}).

\textit{Dependence on the input field.}---
Table~\ref{tab:input_errors} compares five separate evolutions over
$10\leq\tau\leq30$. In each run only field $b$ has nonzero
initial velocity. We measure the joint relative error
$\mathrm{err}_b^{[N_o]}$ in $(\psi_{2,b},\psi_{4,b})$
[Eq.~\eqref{eq:pairerror}]. For $b=3$, we sum the squared
residual norms for the two axion-induced waveforms before
dividing by the sum of their squared TD norms and taking the square
root. This uses the interval marked by $\tau_1=10$ in
Fig.~\ref{fig:dyonicwave}(c) and (d). The joint errors are $14.88\%$, $6.91\%$, and $1.24\%$ for $N_o=0,1,2$, respectively.

For the last row of Table~\ref{tab:input_errors}, we extend
both sums to all ten waveforms [Eq.~\eqref{eq:aggregateerror}].
This gives stronger signals more weight without superposing
the five responses. Each successive overtone improves the
reconstruction for every input. The aggregate error
$\mathrm{err}_{\rm agg}^{[N_o]}$ falls from $44.39\%$ to
$8.65\%$ and then to $3.26\%$. We use the grid and output
spacings of Table~\ref{tab:input_errors} for Fig.~\ref{fig:dyonicwave}
and all comparisons between time intervals.

\textit{Metric waveforms.}---
To test the reconstruction of the metric amplitudes,
we convert both the TD and QNM solutions to $(H_e,H_o)$
[Eqs.~\eqref{eq:metricdetectors} and~\eqref{eq:metricdetectorsodd}].
At $X_o=40$ we retain the electromagnetic term proportional
to $\psi_5$ in $H_o$ (Appendix~\ref{app:metricflux}). We use
$(H_e,H_o)$ in place of $(\psi_2,\psi_4)$ in
Eqs.~\eqref{eq:pairerror} and~\eqref{eq:aggregateerror}.

At $(\bar g,\eta)=(5,0.4)$ over $10\leq\tau\leq30$, the joint
metric errors for the axion input ($b=3$) are $(15.38,6.57,1.31)\%$
for $N_o=0,1,2$, respectively. The aggregate errors for the
ten metric waveforms from the five separate evolutions are $(41.44,6.89,2.67)\%$.
For the same axion pulse, raising $N_o$ from 0 to 2 reduces
the joint metric error from $22.47\%$ to $2.19\%$ at
$(\bar g,\eta)=(5,0.1)$ and from $15.49\%$ to $1.24\%$ at $(0.9,0.4)$.

\begin{table}[!htbp]
\centering
\caption{Relative QNM reconstruction error (\%) in the gravitational master fields
$(\psi_2,\psi_4)$. All rows use $\ell=2$, $(Q/M,\bar g,\eta)=(0.6,5,0.4)$,
$(X_s,\sigma,X_o)=(10,2,40)$, and $\widehat E=1/2$, as in Fig.~\ref{fig:dyonicwave}.
In rows 1--5, only the listed field has nonzero initial velocity.
For example, row 1 gives the joint error in $(\psi_{2,1},\psi_{4,1})$ for a pulse in $\psi_1$
[Eq.~\eqref{eq:pairerror}]. The last row gives the aggregate error over the five evolutions
[Eq.~\eqref{eq:aggregateerror}]. Columns specify the modes retained per family.
We use $\tau_1=10$ ($10\leq\tau\leq30$, $60\leq T\leq80$) and grid and output spacings
$(\Delta X,\Delta T,\Delta T_{\rm out})=(0.05,0.02,0.1)$.}
 \label{tab:input_errors}
\setlength{\tabcolsep}{5pt}
\begin{tabular}{@{}lrrr@{}}
\toprule
Field given the pulse & $n=0$ & $n\leq1$ & $n\leq2$\\
\midrule
$\psi_1$ (even electromagnetic) & 23.13 & 10.16 & 1.89\\
$\psi_2$ (even gravitational) & 50.15 & 8.79 & 3.74\\
$\psi_3$ (axion) & 14.88 & 6.91 & 1.24\\
$\psi_4$ (odd gravitational) & 38.77 & 3.07 & 1.69\\
$\psi_5$ (odd electromagnetic) & 17.87 & 11.66 & 1.66\\
\midrule
Aggregate error & 44.39 & 8.65 & 3.26\\
\bottomrule
\end{tabular}
\end{table}

\textit{Aggregate error over different time intervals.}---
We use the five evolutions of Table~\ref{tab:input_errors}
at $(\bar g,\eta)=(5,0.4)$ and $(X_s,\sigma)=(10,2)$.
At fixed $N_o=2$, we vary only the time interval in
Eq.~\eqref{eq:aggregateerror}. Over $0\leq\tau\leq10$, the QNM
sum agrees poorly with the TD waveforms. The aggregate error in
$(\psi_2,\psi_4)$ across all ten waveforms is about $704\%$.
Over $10\leq\tau\leq30$, the agreement is good, with an aggregate
error of $3.26\%$ (last row of Table~\ref{tab:input_errors}).

Adding the second overtones reduces the aggregate error from
$8.65\%$ to $3.26\%$ over $10\leq\tau\leq30$.
Over $15\leq\tau\leq35$, the first overtones reduce the error
from $10.03\%$ to $0.83\%$, but the second overtones raise it
to $1.40\%$. In this later interval, the second overtones improve
both axion-induced waveforms [Fig.~\ref{fig:dyonicwave}(c) and (d)
at $\tau_1=15$].
In the numerator of Eq.~\eqref{eq:aggregateerror},
the increase in the sum of squared residual norms for the
other eight waveforms outweighs the decrease for these two.
The denominator is independent of $N_o$.

For each input $b$, the same pulse fixes all mode coefficients
[Eq.~\eqref{eq:excitationcoefficient}]. Adding the $n=2$ modes
leaves the lower modes unchanged, so the residual for each waveform
is $\psi^{[2]}-\psi^{\rm TD}=(\psi^{[1]}-\psi^{\rm TD})
+(\psi^{[2]}-\psi^{[1]})$, where we omit the indices $I,b$.
The first term is the $N_o=1$ residual and the second is the
$n=2$ contribution. Over $15\leq\tau\leq35$, we square the
residuals and sum over all ten waveforms. The negative cross
term cancels only $39\%$ of the squared norm of the $n=2$
contribution, so the aggregate error increases.
Over $30\leq\tau\leq60$, the error is $1.47\%$ for $N_o=0$
and rounds to $0.80\%$ for both $N_o=1$ and $2$.

\begin{table}[!htbp]
\centering
\caption{Aggregate relative error (\%) in $(\psi_2,\psi_4)$ for four
Gaussian pulse profiles over $10\leq\tau\leq30$.
For each $(X_s,\sigma)$ we excite one field at a time as in
Table~\ref{tab:input_errors}, with $\widehat E=1/2$ per evolution.
We use Eq.~\eqref{eq:aggregateerror} for the resulting ten waveforms.
All rows use $\ell=2$, $(Q/M,\bar g,\eta)=(0.6,5,0.4)$,
$X_o=40$, and $(\Delta X,\Delta T,\Delta T_{\rm out})=(0.1,0.04,0.08)$.}
 \label{tab:raw_wave_errors}
\setlength{\tabcolsep}{7pt}
\begin{tabular}{ccrrr}
\toprule
$X_s$ & $\sigma$ & $n=0$ & $n\leq1$ & $n\leq2$\\
\midrule
10 & 2 & 44.32 & 8.60 & 3.24\\
10 & 1 & 39.73 & 3.87 & 1.52\\
10 & 3 & 48.99 & 23.64 & 8.31\\
20 & 2 & 49.44 & 8.88 & 3.41\\
\bottomrule
\end{tabular}
\end{table}

\textit{Dependence on the pulse profile.}---
Table~\ref{tab:raw_wave_errors} shows how the aggregate error
depends on the pulse center $X_s$ and width $\sigma$ at
$\widehat E=1/2$. We compare all four profiles over $10\leq\tau\leq30$.
Since $\tau=T-X_s-X_o$ [Eq.~\eqref{eq:retarded-window-time}]
and $X_o=40$, this gives $60\leq T\leq80$ for $X_s=10$
and $70\leq T\leq90$ for $X_s=20$.

For the standard pulse $(X_s,\sigma)=(10,2)$, the $N_o=2$
error differs slightly between Table~\ref{tab:input_errors}
($3.26\%$) and Table~\ref{tab:raw_wave_errors} ($3.24\%$)
because the latter uses a coarser grid in $X$ and $T$ but
samples the waveforms more frequently. Each successive overtone
reduces the aggregate error for all four profiles.
At $N_o=2$ and $X_s=10$, increasing $\sigma$ from 1 to 3 raises
the error from $1.52\%$ to $8.31\%$. At fixed $\sigma=2$,
moving $X_s$ from 10 to 20 changes it only slightly,
from $3.24\%$ to $3.41\%$.

We keep the BH background, $\bar g$, and $\ell$ fixed for all
four pulse profiles in Table~\ref{tab:raw_wave_errors}. Neither
$X_s$ nor $\sigma$ enters the homogeneous QNM condition~\eqref{eq:matchingnull},
so the complex frequencies $\Omega_j=M\omega_j$ are unchanged.
Varying $X_s$ or $\sigma$ changes the source overlap
$\mathcal I_{jb}$ and can thus alter the relative amplitudes
and phases of the modes [Eqs.~\eqref{eq:excitationcoefficient}
and~\eqref{eq:sourceoverlap}].

To estimate how the pulse profile affects QNM excitation,
we approximate $\bm\psi_j(X')$
by an outgoing plane wave proportional to $e^{i\Omega_j X'}$
and take $K_*(X')$ to be constant across the pulse.
Integrating the Gaussian~\eqref{eq:pulse} in
Eq.~\eqref{eq:sourceoverlap} over $X'$ gives
$\mathcal I_{jb}\propto a_b\sigma e^{i\Omega_j X_s}
e^{-\Omega_j^2\sigma^2/2}$.
Since $T_0=X_s+X_o$, the factor $e^{i\Omega_j X_s}$
cancels the explicit $X_s$ dependence of $e^{-i\Omega_j T_0}$
in Eq.~\eqref{eq:excitationcoefficient}, leaving
$e^{-i\Omega_j X_o}$.
The exact excitation coefficients can still depend on $X_s$
through the radial variation of $\bm\psi_j$ and $K_*$.

The factor $a_b\sigma$ is common to all modes for a given
pulse and cancels in ratios of their amplitudes. In the plane-wave approximation, these ratios
depend on $\sigma$ through the magnitude of the Gaussian factor,
$|e^{-\Omega_j^2\sigma^2/2}|=
\exp\{[(\operatorname{Im}\Omega_j)^2
-(\operatorname{Re}\Omega_j)^2]\sigma^2/2\}$.
This magnitude increases with $\sigma$ when
$|\operatorname{Im}\Omega_j|>\operatorname{Re}\Omega_j$
and decreases when the inequality is reversed.
Using the complex QNM frequencies $\Omega_{g_{\rm o}0}$ and
$\Omega_{g_{\rm o}2}$ at $(\bar g,\eta)=(5,0.4)$ from
Table~\ref{tab:axion_grav_coefficients}, we evaluate
$|e^{-\Omega_j^2\sigma^2/2}|$ for $\sigma=1,2,3$.
For these three widths, we obtain
$(0.94,0.77,0.56)$ for the $g_{\rm o}$ fundamental and
$(1.08,1.34,1.93)$ for its second overtone.
In this approximation, a broader pulse therefore enhances the
second overtone relative to the fundamental at $T_0$.
The Gaussian factor alone cannot predict the errors in
Table~\ref{tab:raw_wave_errors}.
On the negative imaginary axis ($\Omega=-iM\nu$, $\nu>0$),
the Gaussian factor $e^{-\Omega^2\sigma^2/2}$ becomes
$e^{(M\nu\sigma)^2/2}$, illustrating the exponential
growth in $\nu^2$ discussed in Sec.~\ref{sec:electric-tail}.

\subsection{Early ringdown energy and QNM interference}
\label{sec:asymptoticinterference}

We compare the gravitational energy radiated to future null
infinity over $\mathcal T=[10,30]$ in the QNM reconstruction
($E_{\rm QNM}^\infty$) and the TD evolution ($E_{\rm TD}^\infty$).
For the standard axion pulse ($b=3$) at $\bar g=5$, we first
test how overtones affect the energy error at $\eta=0.4$.
We then examine how interference between mode families varies
with $\eta$ in each parity.

\begin{figure*}[!tbp]
 \centering
 \begin{overpic}[width=\textwidth]{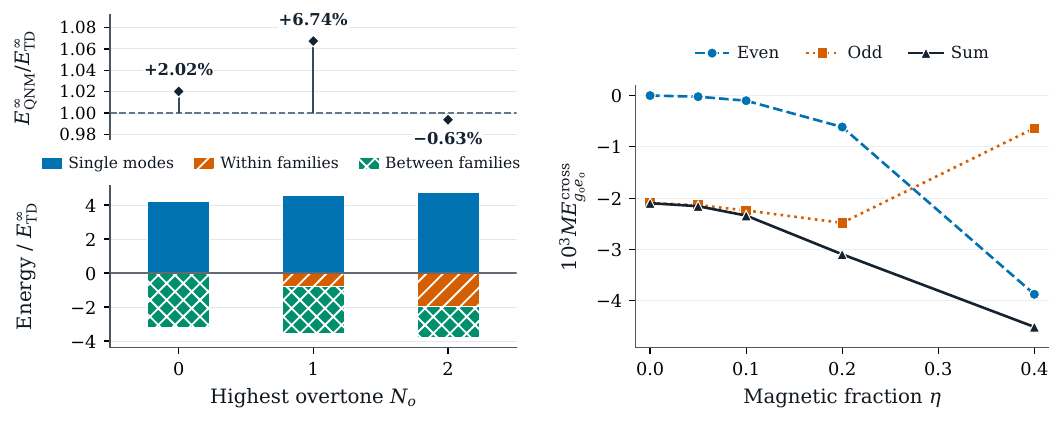}
  \put(12.16,38.44){\makebox(0,0){\small (a)}}
  \put(12.16,22.56){\makebox(0,0){\small (b)}}
  \put(94.9,31.38){\makebox(0,0){\small (c)}}
 \end{overpic}
 \caption{Gravitational energy at future null infinity during
$10\leq\tau\leq30$ for an axion pulse with $\ell=2$, $Q/M=0.6$,
$\bar g=5$, $(X_s,\sigma)=(10,2)$, and $\widehat E=1/2$.
Panels (a) and (b) use $\eta=0.4$ and the same reference TD energy.
(a) Diamonds show $E_{\rm QNM}^\infty/E_{\rm TD}^\infty$ as we raise
the highest overtone $N_o$ from 0 to 2. The percentages are signed deviations from
unity (dashed line). (b) The blue bars give the sum of individual
mode energies. Orange and green segments give the cross terms
within and between families, respectively. All three contributions
are divided by $E_{\rm TD}^\infty$ and their signed sum gives the
diamond in (a). (c) Interference between $g_{\rm o}$ and $e_{\rm o}$
at $N_o=2$ as a function of $\eta$. Circles and squares give
$10^3ME_{g_{\rm o}e_{\rm o}}^{\rm cross,\alpha}$
[Eq.~\eqref{eq:familypairenergy}] for $\alpha=e,o$, respectively,
and triangles give their sum. Lines connect the sampled points.
Negative values indicate destructive interference. At $\eta=0.05$
we compute only these two families.}
 \label{fig:asymptoticinterference}
\end{figure*}

\textit{From mode amplitudes to radiated energy.}---
At fixed $\tau=T-X_o-X_s$ [Eq.~\eqref{eq:retarded-window-time}],
we take $X_o\to\infty$. The outgoing phase in
$\bm\psi_j(X_o)\sim\bm A_j^\infty e^{i\Omega_j X_o}$ cancels
the $X_o$ dependence of $e^{-i\Omega_j T_0}$ since $T_0=X_s+X_o$.
With $\bm A_j^\infty=\lim_{r\to\infty}e^{-i\omega_j r_*}\bm\psi_j(r)$,
Eq.~\eqref{eq:excitationcoefficient} gives
\begin{equation}
 C_{I3}^{j,\infty}=-i e^{-i\Omega_j X_s} A_{j,I}^\infty
                  \frac{\mathcal I_{j3}}{\mathcal D_j},
 \label{eq:asymptotic-excitation}
\end{equation}
where $\mathcal I_{j3}$ is the source overlap
[Eq.~\eqref{eq:sourceoverlap}] and $\mathcal D_j$ is the
residue denominator [Eq.~\eqref{eq:residue}].
For the spectral modes, Eqs.~\eqref{eq:phaseasymptotics}
and~\eqref{eq:boundaryphase} give
$\bm A_j^\infty=e^{i\omega_j\zeta_0}\bm u_{{\rm reg},j}(0)$,
where $\zeta_0=\lim_{r\to\infty}[\zeta(r)-r_*]$ with $r_*$
from Eq.~\eqref{eq:coordinates}. We obtain $\bm u_{{\rm reg},j}(0)$ from
Eq.~\eqref{eq:spectralinterpolation} of Appendix~\ref{app:residuecalculation}
at $x=0$. Radial matching gives an independent estimate of
$\bm A_j^\infty$ (Appendix~\ref{app:frequencyaccuracy}).
Each method uses one normalization per mode for $\bm A_j^\infty$,
$\mathcal I_{j3}$, and $\mathcal D_j$.

We denote the complex amplitudes of mode $j$ in the even and
odd metric waveforms by $\mathcal H_{ej}$ and $\mathcal H_{oj}$,
respectively. The QNM sums at infinity are
\begin{equation}
 H_{\alpha,\rm QNM}^\infty(\tau)
 =2\operatorname{Re}\sum_j \mathcal H_{\alpha j}e^{-i\Omega_j\tau},
 \qquad \alpha=e,o,
 \label{eq:asymptotic-metric-waveform}
\end{equation}
where the full sum includes $5(N_o+1)$ modes $j=(\lambda,n)$
with $\operatorname{Re}\Omega_j>0$ and $0\leq n\leq N_o$.
Taking the asymptotic limits of Eqs.~\eqref{eq:metricdetectors}
and~\eqref{eq:metricdetectorsodd} gives
\begin{equation}
 \mathcal H_{ej}=\frac{4C_{23}^{j,\infty}}{L(L-2)},\qquad
 \mathcal H_{oj}=\frac{2C_{43}^{j,\infty}}{L-2}.
 \label{eq:asymptotic-metric-coefficients}
\end{equation}
For $\ell=2$ ($L=6$), the prefactors are $1/6$ and $1/2$, respectively.
Dividing the two amplitudes in Eq.~\eqref{eq:asymptotic-metric-coefficients}
cancels the factor $-i e^{-i\Omega_j X_s}\mathcal I_{j3}/\mathcal D_j$
common to $C_{23}^{j,\infty}$ and $C_{43}^{j,\infty}$
[Eq.~\eqref{eq:asymptotic-excitation}]. Thus
$\mathcal H_{ej}/\mathcal H_{oj}=(2/L)(A_{j,2}^\infty/A_{j,4}^\infty)$
for $\mathcal H_{oj}\ne0$. For the $g_{\rm o}$ fundamental,
$|\mathcal H_{ej}/\mathcal H_{oj}|$ is $0.319$, $0.661$, and
$2.83$ at $\eta=0.1,0.2,0.4$, respectively.

Mode $j$ and its partner at $-\Omega_j^*$ together contribute
\begin{equation}
 H_{\alpha j}^\infty(\tau)
 =2\operatorname{Re}[\mathcal H_{\alpha j}e^{-i\Omega_j\tau}].
 \label{eq:asymptotic-mode}
\end{equation}
Taking the real part term by term in Eq.~\eqref{eq:asymptotic-metric-waveform}
and using Eq.~\eqref{eq:asymptotic-mode} gives
$H_{\alpha,\rm QNM}^\infty=\sum_j H_{\alpha j}^\infty$.
The angular integral in Eq.~\eqref{eq:GWflux} removes cross
terms between parities. Within each parity we sum the mode
derivatives before squaring. For the TD energy we use the
derivative of the direct waveform $H_{\alpha,\rm TD}^\infty$.
Integrating both fluxes over the same interval $\mathcal T$
as in Eq.~\eqref{eq:evenradiatedenergy} gives
\begin{equation}
 \begin{aligned}
 M E_{\rm QNM}^\infty(\mathcal T)&=\mathcal N_\ell\sum_{\alpha=e,o}
   \int_{\mathcal T}\!\left(\sum_j H_{\alpha j,\tau}^\infty\right)^2 {\rm d}\tau,\\
 M E_{\rm TD}^\infty(\mathcal T)&=\mathcal N_\ell\sum_{\alpha=e,o}
   \int_{\mathcal T}|\partial_\tau H_{\alpha,\rm TD}^\infty|^2\,{\rm d}\tau,
 \end{aligned}
 \label{eq:coherentenergy}
\end{equation}
where $H_{\alpha j,\tau}^\infty=\partial_\tau H_{\alpha j}^\infty$
and $\mathcal N_\ell$ is defined in Eq.~\eqref{eq:GWfluxprefactor}.

\textit{Comparison with the TD energy.}---
We extract the TD waveforms and their time derivatives at six
radii, $X_o=40,80,120,160,200,240$. At fixed $\tau$, we fit
the values of each quantity at the four largest radii to
$\beta_0+\beta_1(M/r_o)+\beta_2(M/r_o)^2$. Of the three fit
coefficients, the constant term $\beta_0$ gives our estimate
at infinity. Inserting
the extrapolated derivatives into the second line of
Eq.~\eqref{eq:coherentenergy} gives our reference energy
$ME_{\rm TD}^\infty\simeq0.002562$ at $\eta=0.4$.

Dividing the QNM energies by this reference value gives
$E_{\rm QNM}^\infty/E_{\rm TD}^\infty=1.02020$,
$1.06736$, and $0.99373$ for $N_o=0,1,2$, respectively
[Fig.~\ref{fig:asymptoticinterference}(a)]. Direct matching reproduces these ratios to the digits shown
(Appendix~\ref{app:frequencyaccuracy}). The $N_o=2$ QNM energy is
$0.63\%$ below the reference TD value. To test the sensitivity of this difference to the TD extrapolation,
we keep the QNM energy fixed and vary the extraction radii and
polynomial degree. The QNM energy lies $0.62\%$ to $1.00\%$ below
the ten resulting TD estimates (Appendix~\ref{app:tdaccuracy}).

\textit{Waveform and energy errors.}---
Over $10\leq\tau\leq30$, adding the first overtones reduces
both master-field errors at $X_o=40$ [Fig.~\ref{fig:dyonicwave}(c)
and (d) at $\tau_1=10$], yet increases the energy error at infinity
[Fig.~\ref{fig:asymptoticinterference}(a)]. To explain the energy
error, we compare the QNM and TD predictions for the derivatives
of the metric waveforms $\bm H=(H_e^\infty,H_o^\infty)^{\rm T}$.
With $\bm H_{,\tau}=\partial_\tau\bm H$, the TD derivative is
$\bm f=\bm H_{{\rm TD},\tau}$ and the residual is
$\bm g=\delta\bm H_{,\tau}=\bm H_{{\rm QNM},\tau}-\bm H_{{\rm TD},\tau}$.
To integrate the square of the QNM derivative $\bm f+\bm g$
in Eq.~\eqref{eq:coherentenergy}, we use the inner product and norm
\begin{equation}
 \langle\bm f,\bm g\rangle_{\mathcal T}=\int_{\mathcal T}\bm f^{\rm T}\bm g\,{\rm d}\tau,
 \quad \|\bm f\|_{\mathcal T}^2=\langle\bm f,\bm f\rangle_{\mathcal T}.
 \label{eq:energy-inner-product}
\end{equation}
By Eq.~\eqref{eq:energy-inner-product},
$E_{\rm QNM}^\infty/E_{\rm TD}^\infty
=\|\bm f+\bm g\|_{\mathcal T}^2/\|\bm f\|_{\mathcal T}^2$.
Expanding the numerator gives
$\|\bm f\|_{\mathcal T}^2+2\langle\bm f,\bm g\rangle_{\mathcal T}+\|\bm g\|_{\mathcal T}^2$.
Subtracting unity from the ratio and defining the relative
derivative error $\mathrm{err}_{\rm der}=\|\bm g\|_{\mathcal T}/\|\bm f\|_{\mathcal T}$,
we obtain
\begin{equation}
 \frac{E_{\rm QNM}^{\infty}-E_{\rm TD}^{\infty}}{E_{\rm TD}^{\infty}}
 =\frac{2\langle\bm H_{{\rm TD},\tau},\delta\bm H_{,\tau}\rangle_{\mathcal T}}
        {\|\bm H_{{\rm TD},\tau}\|_{\mathcal T}^2}
  +\mathrm{err}_{\rm der}^2 .
 \label{eq:energyresidual}
\end{equation}
The first term can have either sign because it integrates
the product of the TD derivative and the residual in each
parity. The second term is a squared error and is nonnegative.
At $N_o=0$, the first term in Eq.~\eqref{eq:energyresidual} ($-3.66\%$) partly cancels
the second ($5.68\%$), so the QNM sum overestimates the
TD energy by $2.02\%$.
At $N_o=1$, the smaller derivative error reduces the second term,
but the first becomes positive. The overestimate thus grows to
$6.10\%+0.64\%=6.74\%$.
At $N_o=2$, both terms are small, and the QNM sum
slightly underestimates the TD energy
($-0.698\%+0.071\%=-0.627\%$).

\textit{Interference within and between families.}---
To understand the QNM energy itself, we separate the contributions
of individual modes from their interference.
Equation~\eqref{eq:cancellation} compares two coefficients at
$X_o=40$ and $T_0$. To include phase evolution and damping at
infinity over $\mathcal T$, we expand the square in the first
line of Eq.~\eqref{eq:coherentenergy},
\begin{equation}
 E_{\rm QNM}^\infty=\sum_j E_j+\sum_{j<j'}E_{jj'}^{\rm cross},
 \label{eq:modal-energy-decomposition}
\end{equation}
where $j<j'$ counts each distinct pair once. The individual
mode energies and the cross terms are
\begin{align}
 ME_j&=\mathcal N_\ell\sum_{\alpha=e,o}\int_{\mathcal T}
                  (H_{\alpha j,\tau}^\infty)^2{\rm d}\tau,
 \label{eq:single-mode-energy}\\*
 ME_{jj'}^{\rm cross}&=2\mathcal N_\ell\sum_{\alpha=e,o}\int_{\mathcal T}
       H_{\alpha j,\tau}^\infty H_{\alpha j',\tau}^\infty{\rm d}\tau.
 \label{eq:mode-cross-energy}
\end{align}
Each $E_j$ is nonnegative. A positive cross term increases the
energy through constructive interference, and a negative one
reduces it through destructive interference.

Figure~\ref{fig:asymptoticinterference}(b) shows the terms in Eq.~\eqref{eq:modal-energy-decomposition}
at $\eta=0.4$.
At $N_o=0$ each family contains one mode, so only different
families interfere. At $N_o=2$ the blue bar gives
$\sum_j E_j/E_{\rm TD}^\infty=4.76161$ for the 15 modes.
In units of $E_{\rm TD}^\infty$, the cross terms sum to
$-1.97616$ for the 15 pairs within families (orange) and
$-1.79173$ for the 90 pairs between families (green).
Adding the three contributions before rounding gives
$E_{\rm QNM}^\infty/E_{\rm TD}^\infty=0.99373$, the diamond
at $N_o=2$ in panel (a).
Destructive interference thus reduces the radiated energy
to $20.9\%$ of the sum of the 15 individual mode energies.

To identify the dominant family pair, we sum the modes
in each family $\lambda$ as
$H_{\alpha,\lambda}^\infty=\sum_{n=0}^{N_o}H_{\alpha,(\lambda,n)}^\infty$.
Applying Eq.~\eqref{eq:mode-cross-energy} to two such sums
with $\lambda\ne\lambda'$ gives
\begin{align}
 ME_{\lambda\lambda'}^{\rm cross,\alpha}&=2\mathcal N_\ell\int_{\mathcal T}
    H_{\alpha,\lambda,\tau}^\infty H_{\alpha,\lambda',\tau}^\infty{\rm d}\tau,
 \nonumber\\*
 E_{\lambda\lambda'}^{\rm cross}&=\sum_{\alpha=e,o}
                              E_{\lambda\lambda'}^{\rm cross,\alpha},
 \label{eq:familypairenergy}
\end{align}
where $H_{\alpha,\lambda,\tau}^\infty=\partial_\tau H_{\alpha,\lambda}^\infty$.
The product includes all pairs of overtone numbers.
For each $N_o=0,1,2$ at $\eta=0,0.1,0.2,0.4$, the
$g_{\rm o}$ and $e_{\rm o}$ families give the most negative
cross term. At $\eta=0.4$ and $N_o=2$,
$E_{g_{\rm o}e_{\rm o}}^{\rm cross}=-1.76093\,E_{\rm TD}^\infty$,
close to the net $-1.79173\,E_{\rm TD}^\infty$ from all
distinct family pairs.

Figure~\ref{fig:asymptoticinterference}(c) separates
$E_{g_{\rm o}e_{\rm o}}^{\rm cross}$ into even and odd contributions
($\alpha=e,o$) at $N_o=2$. The subscript $\mathrm{o}$ in
$g_{\rm o}$ and $e_{\rm o}$ denotes odd parity in the electric
RN limit (Sec.~\ref{sec:dynamicalfields}). On dyonic backgrounds
each family can radiate in both parities.
Near RN, the parity relation~\eqref{eq:parityresponse} holds
for each isolated, nondegenerate mode analytic in $\eta$
[Eq.~\eqref{eq:radialgreencov} in Appendix~\ref{app:chargereversal}].
The two even-parity waveform derivatives in Eq.~\eqref{eq:familypairenergy}
are each $O(\eta)$, so the even cross term is $O(\eta^2)$.
The odd cross term changes by $O(\eta^2)$ from its nonzero RN value.

Both cross terms are nonpositive at the sampled points.
Their absolute values give the energy reductions in the two
parities, so a point closer to zero indicates a smaller
reduction. For this pair alone, the fraction of the energy reduction
in the even channel over $10\leq\tau\leq30$ is
\begin{equation}
 \frac{|E_{g_{\rm o}e_{\rm o}}^{\rm cross,e}|}
 {|E_{g_{\rm o}e_{\rm o}}^{\rm cross,e}|+|E_{g_{\rm o}e_{\rm o}}^{\rm cross,o}|}.
 \label{eq:cross-parity-share}
\end{equation}
The even share rises from zero at $\eta=0$ to $1.01\%$ at
$\eta=0.05$. At $\eta=0.1$ the even point lies above the odd
point ($-0.1001$ and $-2.2400$, respectively, on the plotted
scale). The even share is therefore only
$0.1001/(0.1001+2.2400)\simeq4.28\%$.
At $\eta=0.2$ this share reaches $19.82\%$ and the odd cross
term peaks in magnitude among the sampled points.
At $\eta=0.4$ the even contribution dominates, with
$ME_{g_{\rm o}e_{\rm o}}^{\rm cross,e}=-0.00387474$ and
$ME_{g_{\rm o}e_{\rm o}}^{\rm cross,o}=-0.00063650$.
Thus $85.89\%$ of the reduction from this pair occurs in
the even channel.

\subsection{Conversion of axion energy into even- and odd-parity gravitational radiation}
\label{sec:energyconversion}

\begin{figure*}[!tbp]
 \centering
 \begin{overpic}[width=\textwidth]{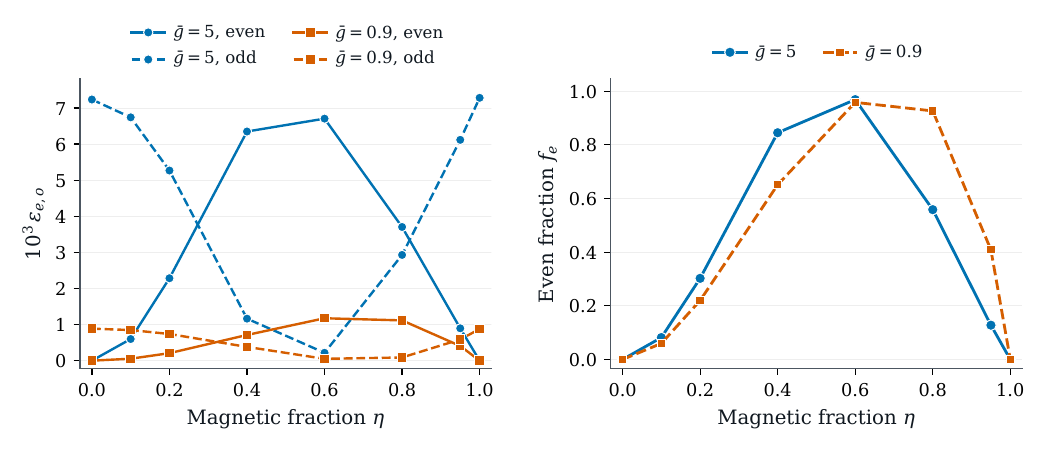}
  \put(15.66,35.54){\makebox(0,0){\small (a)}}
  \put(63.45,34.94){\makebox(0,0){\small (b)}}
 \end{overpic}
 \caption{Conversion of initial axion energy into gravitational
radiation for $\ell=2$, $Q/M=0.6$, $(X_s,\sigma)=(10,2)$, and
$\widehat E=1/2$. We integrate the TD flux from $T=0$ through
$\tau=80$ at each radius and extrapolate the efficiencies to
future null infinity. (a) The even and odd energies divided by
the initial axion energy are plotted as $10^3\epsilon_e$ (solid)
and $10^3\epsilon_o$ (dashed). (b) The even share $f_e$ of the
total gravitational-wave energy [Eq.~\eqref{eq:even-energy-share}].
Blue circles and orange squares give the eight values in
Table~\ref{tab:energyfractions} for $\bar g=5$ and $0.9$, respectively.
Lines connect the sampled points.}
 \label{fig:radiation}
\end{figure*}

We use the full TD signal to determine how much of the initial axion
energy reaches future null infinity as gravitational radiation and
how the two parities share this energy. We evolve the standard axion
pulse ($X_s=10$, $\sigma=2$, $\widehat E=1/2$) at $\ell=2$ and
$Q/M=0.6$. For each coupling, $\bar g=5$ and $0.9$, we sample eight
values of $\eta$ from electric RN ($\eta=0$) to magnetic RN ($\eta=1$).
Figure~\ref{fig:radiation} and Table~\ref{tab:energyfractions}
give the efficiencies and the even share of the total gravitational
energy radiated through $\tau=80$.

\textit{Conversion efficiencies.}---
In Sec.~\ref{sec:asymptoticinterference}, we extrapolated the TD
waveform derivatives at each $\tau$ to evaluate the energy error
in Eq.~\eqref{eq:energyresidual}. Here we need only the integrated
energies, so we compute the efficiencies at $X_o=40,80,120$
and extrapolate them to infinity. At each radius we integrate
the flux from $T=0$ through $\tau=80$ to include both the prompt
response and ringdown.

For each parity $\alpha=e,o$, we use $H_\alpha$ from
Eqs.~\eqref{eq:metricdetectors} and~\eqref{eq:metricdetectorsodd}
to estimate the flux~\eqref{eq:GWflux} at finite radius.
As in Eq.~\eqref{eq:evenconversionefficiency}, we divide the
radiated energy by $E^{(2)}=\widehat E/M$
[Eq.~\eqref{eq:initialenergy}]. Setting $\tau=80$ in
$\tau=T-X_s-X_o$ [Eq.~\eqref{eq:retarded-window-time}] fixes
the upper limit $T_{\rm cut}$, giving
\begin{equation}
 \begin{aligned}
 \epsilon_\alpha(X_o,\eta)&=\frac{\mathcal N_\ell}{\widehat E}
 \int_0^{T_{\rm cut}} |\partial_T H_\alpha|^2\,{\rm d}T,\\
 T_{\rm cut}&=X_s+X_o+80.
 \end{aligned}
 \label{eq:fractions}
\end{equation}
At fixed $X_o$, $\partial_T=\partial_\tau$ and $\mathrm{d}T=\mathrm{d}\tau$.
For $X_s=10$ and $X_o=40,80,120$, the initial time $T=0$
corresponds to $\tau=-50,-90,-130$, respectively.
The upper limits $T_{\rm cut}=130,170,210$ all correspond to $\tau=80$.

We find the areal radii $r_o$ from $X_o=r_*(r_o)/M$
[Eq.~\eqref{eq:coordinates}]. For each parity, we equate
$A_\alpha+B_\alpha(M/r_o)+C_\alpha(M/r_o)^2$ to
$\epsilon_\alpha(X_o,\eta)$ from Eq.~\eqref{eq:fractions}
at $X_o=40,80,120$. This gives three linear equations for
$A_\alpha$, $B_\alpha$, and $C_\alpha$. Since $M/r_o\to0$
at infinity, the constant term $A_\alpha$ estimates
$\epsilon_\alpha(\eta)=\lim_{X_o\to\infty}\epsilon_\alpha(X_o,\eta)$.
Appendix~\ref{app:tdaccuracy} tests the sensitivity to the cutoff
and extraction radii.

The total efficiency $\epsilon_{\rm GW}$ is the fraction of the
initial axion energy radiated as gravitational waves through
$\tau=80$. We denote the even share of this gravitational-wave
energy by $f_e$. In terms of the extrapolated efficiencies,
\begin{equation}
 \epsilon_{\rm GW}\equiv\epsilon_e+\epsilon_o,\qquad
 f_e\equiv\frac{\epsilon_e}{\epsilon_{\rm GW}}
     =\frac{\epsilon_e}{\epsilon_e+\epsilon_o}.
 \label{eq:even-energy-share}
\end{equation}

\begin{table}[!t]
\centering
\caption{Energy conversion through $\tau=80$ for the pulse in
 Fig.~\ref{fig:radiation}. We give $\epsilon_e$, $\epsilon_o$, and
 $\epsilon_{\rm GW}$ as percentages of the initial axion energy and
 $f_e$ as a percentage of the radiated gravitational energy.
 We compute totals and fractions before rounding.}
 \label{tab:energyfractions}
\setlength{\tabcolsep}{5pt}
\begin{tabular}{ccrrrr}
\toprule
$\bar g$ & $\eta$ & $\epsilon_e$ & $\epsilon_o$ & $\epsilon_{\rm GW}$ & $f_e$\\
\midrule
0.9 & 0 & 0.0000 & 0.0887 & 0.0887 & 0.00\\
0.9 & 0.1 & 0.0054 & 0.0848 & 0.0902 & 5.99\\
0.9 & 0.2 & 0.0208 & 0.0739 & 0.0947 & 21.99\\
0.9 & 0.4 & 0.0712 & 0.0381 & 0.1093 & 65.13\\
0.9 & 0.6 & 0.1175 & 0.0051 & 0.1226 & 95.82\\
0.9 & 0.8 & 0.1116 & 0.0089 & 0.1204 & 92.63\\
0.9 & 0.95 & 0.0407 & 0.0588 & 0.0995 & 40.87\\
0.9 & 1 & 0.0000 & 0.0877 & 0.0877 & 0.00\\
\midrule
5 & 0 & 0.0000 & 0.7234 & 0.7234 & 0.00\\
5 & 0.1 & 0.0600 & 0.6740 & 0.7340 & 8.17\\
5 & 0.2 & 0.2283 & 0.5267 & 0.7550 & 30.24\\
5 & 0.4 & 0.6348 & 0.1164 & 0.7512 & 84.51\\
5 & 0.6 & 0.6704 & 0.0218 & 0.6923 & 96.85\\
5 & 0.8 & 0.3703 & 0.2929 & 0.6633 & 55.84\\
5 & 0.95 & 0.0896 & 0.6117 & 0.7014 & 12.78\\
5 & 1 & 0.0000 & 0.7281 & 0.7281 & 0.00\\
\bottomrule
\end{tabular}
\end{table}

If the exterior perturbations decay completely, the remaining
fraction $1-\epsilon_{\rm GW}$ accounts for energy absorbed by
the BH, electromagnetic and axion radiation at future
null infinity, and any gravitational radiation reaching infinity
after $\tau=80$.

\textit{Dependence on magnetic charge.}---
Figure~\ref{fig:radiation}(a) shows the two contributions
to the total efficiency $\epsilon_{\rm GW}$ (Table~\ref{tab:energyfractions}).
At $\bar g=5$, increasing $\eta$ from $0$ to $0.4$ raises
$\epsilon_e$ from zero to $0.6348\%$ and lowers $\epsilon_o$ from
$0.7234\%$ to $0.1164\%$. The decrease in $\epsilon_o$ offsets
nearly all of the increase in $\epsilon_e$. The total efficiency $\epsilon_{\rm GW}$
rises from $0.7234\%$ to $0.7512\%$, a relative increase of $3.8\%$.

At $\bar g=0.9$, increasing $\eta$ from $0$ to $0.4$ raises
$\epsilon_e$ from zero to $0.0712\%$ and lowers $\epsilon_o$ from
$0.0887\%$ to $0.0381\%$. The decrease in $\epsilon_o$ offsets a
smaller fraction of the increase in $\epsilon_e$. The total efficiency
$\epsilon_{\rm GW}$ rises from $0.0887\%$ to $0.1093\%$.
Compared with $\bar g=5$, the absolute increase is smaller,
but the relative increase is larger ($23\%$) because
$\epsilon_{\rm GW}$ is much lower at $\eta=0$.

Even-parity waves carry most of the gravitational-wave energy
at $\eta=0.4$ for both couplings [Fig.~\ref{fig:radiation}(b)].
Using the unrounded efficiencies in Eq.~\eqref{eq:even-energy-share}
gives $f_e=84.51\%$ for $\bar g=5$ and $65.13\%$ for $\bar g=0.9$.
Of the eight values of $\eta$ in Table~\ref{tab:energyfractions},
$\eta=0.6$ gives the largest even fractions, $96.85\%$ for
$\bar g=5$ and $95.82\%$ for $\bar g=0.9$.
By $\eta=0.8$, they fall to $55.84\%$ and $92.63\%$, respectively.

At the two RN endpoints ($\eta=0$ and $1$), the axion pulse
excites only odd-parity gravitational waves. For a fixed pulse, $H_e$ changes sign when
either charge is reversed [Eqs.~\eqref{eq:parityresponse}
and~\eqref{eq:electricchargereversal} in
Appendix~\ref{app:chargereversal}]. Hence $H_e=0$ for $q_M=0$
or $q_E=0$. Near $\eta=1$, a smooth expansion of $H_e$ in $q_E$
contains only odd powers, so $H_e=O(q_E)$.
Since $q_E=\sqrt{2}\Mp Q\sqrt{1-\eta^2}$ on the $q_E\geq0$
branch [Eq.~\eqref{eq:parameters}], the squared time derivative
in Eq.~\eqref{eq:fractions} gives $\epsilon_e=O(1-\eta^2)$.

\textit{Compensation near the electric limit.}---
To quantify how much the decrease in $\epsilon_o$ offsets the
increase in $\epsilon_e$ at $\bar g=5$, we expand about electric
RN ($\eta=0$). The even and odd tensor harmonics are
orthogonal on the sphere [Eq.~\eqref{eq:tensorharmonicorthogonality}].
The cross term therefore vanishes upon angular integration,
so the two energies add [Eq.~\eqref{eq:GWflux}]. By Eq.~\eqref{eq:parityresponse}, $H_e$ is odd and
$H_o$ is even in $\eta$. For waveforms analytic in $\eta$, squaring their
time derivatives in Eq.~\eqref{eq:fractions} gives
\begin{equation}
 \begin{aligned}
 \epsilon_e&=c_2^{(80)}\eta^2+O(\eta^4),\\
 \epsilon_o&=d_0^{(80)}+d_2^{(80)}\eta^2+O(\eta^4),\\
 \epsilon_{\rm GW}&=d_0^{(80)}+(c_2^{(80)}+d_2^{(80)})\eta^2+O(\eta^4).
 \end{aligned}
 \label{eq:totalconversionexpansion}
\end{equation}
The superscript denotes the cutoff $\tau=80$, and
$d_0^{(80)}=\epsilon_o(0)$. Charge reversal fixes the allowed
powers of $\eta$. We determine $c_2^{(80)}$ and $d_2^{(80)}$
from the response to the standard axion pulse.

To compute $c_2^{(80)}$, we write $H_e=\eta H_e^{(1)}+O(\eta^3)$.
We obtain $H_e^{(1)}$ by evaluating Eq.~\eqref{eq:metricdetectors}
on electric RN with $\psi_2$ replaced by $\psi_2^{(1)}$ from
the driven equation~\eqref{eq:forcedeven}. At fixed $\tau$,
$H_e^{(1)}\to f_1(\tau)$ as $X_o\to\infty$ [Eq.~\eqref{eq:magprojection}].
At each of $X_o=40,80,120$, we extract the coefficient of $\eta^2$
in Eq.~\eqref{eq:fractions} by integrating $|\partial_T H_e^{(1)}|^2$
from $T=0$ to $T_{\rm cut}$ and multiplying by
$\mathcal N_\ell/\widehat E$. We fit the three coefficients to
a quadratic in $M/r_o$.
The constant term gives $c_2^{(80)}\simeq0.06056$ at infinity
(Appendix~\ref{app:tdaccuracy}).

The quadratic prediction $\epsilon_e\simeq c_2^{(80)}\eta^2$
gives $0.06056\%$ at $\eta=0.1$, close to the full TD result
$0.05998\%$. At $\eta=0.2$, the TD result
$\epsilon_e=0.2283\%$ is $5.75\%$ below the prediction $0.2423\%$.

For the odd channel, Eq.~\eqref{eq:totalconversionexpansion} gives
$[\epsilon_o(\eta)-\epsilon_o(0)]/\eta^2=d_2^{(80)}+O(\eta^2)$.
We evaluate this ratio from the full TD solutions at
$\eta=0.005$ and $0.01$. A linear fit in $\eta^2$ gives the
intercept $d_2^{(80)}\simeq-0.04907$.
With the rounded value $\epsilon_o(0)=0.7234\%$ from
Table~\ref{tab:energyfractions}, the quadratic approximation
$\epsilon_o(0)+d_2^{(80)}\eta^2$ gives
$0.6743\%$ and $0.5271\%$ at $\eta=0.1$ and $0.2$,
respectively, in close agreement with the full TD results
$0.6740\%$ and $0.5267\%$ in Table~\ref{tab:energyfractions}.

At order $\eta^2$, the decrease in $\epsilon_o$ offsets
$-d_2^{(80)}/c_2^{(80)}\simeq81\%$ of the increase in $\epsilon_e$.
The net increase in $\epsilon_{\rm GW}$ at this order is only
$(c_2^{(80)}+d_2^{(80)})\eta^2\simeq0.01149\eta^2$.
Thus, for the standard axion pulse at $\bar g=5$, a small
magnetic charge increases the even share of the radiation
while leaving the total conversion efficiency nearly unchanged.

\section{Conclusions}
\label{sec:conclusions}

We calculated the quadrupolar ringdown of static BHs in
Einstein--Maxwell--axion theory with a massless axion. From the
mode profiles and the frequency derivative of the radial matching
matrix, we obtained the pole residues of the retarded Green matrix.
For prescribed initial velocities, these residues fix the QNM
amplitudes and phases without fitting the time-domain (TD) waveforms.

We first tested the reconstruction on the purely electric RN
benchmark of Ref.~\cite{Takahashi:2026ringdown} at $Q/M=0.1$,
exciting the three coupled fields simultaneously. Over
$120\leq T\leq160$, adding the first two overtones of each family
to the three fundamental modes reduced the relative error from
$60.6\%$ to $5.35\%$ for the axion field, from $73.3\%$ to
$8.54\%$ for the odd gravitational field, and from $79.9\%$ to
$10.0\%$ for the odd electromagnetic field. At late times,
the decay of the residuals at fixed radius is consistent with
an approach to the quadrupolar Price law $T^{-7}$.

We next varied the magnetic fraction $\eta$ at fixed $Q/M=0.6$.
With both electric charge $q_E$ and magnetic charge $q_M$ present,
the two parity sectors mix, allowing an axion pulse to excite
both even and odd gravitational waves. We computed the fundamental
mode and first two overtones in all five families by spectral
collocation on the six backgrounds in Table~\ref{tab:backgrounds}.
Direct radial matching confirmed the frequencies and excitation
coefficients of all 90 modes. At $\bar g=5$, increasing $\eta$
from zero to $0.4$ nearly halved the separation in
$\operatorname{Re}\Omega$ between the $g_{\rm o}$ and $e_{\rm o}$
fundamentals. At $\eta=0.4$, the two modes have nearly opposite phases
and comparable amplitudes in the even gravitational field
$\psi_2$ excited by the standard axion pulse at $X_o=40$ and $T_0=50$.

For a fixed axion pulse, reversing either charge reverses the
sign of the even waveform and leaves the odd waveform unchanged.
Near the electric limit, we obtained the first-order even waveform
$H_e^\infty\simeq\eta f_1(\tau)$ at future null infinity by solving
a driven equation on electric RN [Eqs.~\eqref{eq:forcedeven}
and~\eqref{eq:magprojection}]. For the standard pulse at
$\bar g=5$, we compared this approximation with the full five-field
evolution over $\mathcal T$ ($10\leq\tau\leq30$). The relative
waveform error increased from $0.895\%$ at $\eta=0.05$ to $12\%$
at $\eta=0.2$. Yet at $\eta=0.2$, the even-parity conversion
efficiency from the full evolution was only $0.96\%$ below
$c_2(\mathcal T)\eta^2$, computed from the squared time derivative
of the first-order waveform
[Eqs.~\eqref{eq:quadraticactivation} and~\eqref{eq:magc2}].

At $(\bar g,\eta)=(5,0.4)$, we compared the QNM sum with the full
five-field evolution at $X_o=40$. For the standard axion pulse
over $10\leq\tau\leq30$, adding the first two overtones to the
fundamentals reduced the joint relative error from $14.88\%$ to
$1.24\%$ for the gravitational master fields and from $15.38\%$
to $1.31\%$ for the metric amplitudes. The improvement depends on
the pulse profile and the time interval. For the five separate
inputs of Table~\ref{tab:input_errors}, adding the second overtones
reduced the aggregate error in $(\psi_2,\psi_4)$ from $8.65\%$
to $3.26\%$ over $10\leq\tau\leq30$. Over $15\leq\tau\leq35$,
however, the error rose from $0.83\%$ to $1.40\%$. In this later
interval, the second overtones reduced the sum of squared residuals
for the two axion-induced waveforms but increased it by a larger
amount for the other eight combined.

For the standard axion pulse at $(\bar g,\eta)=(5,0.4)$,
the fundamental modes alone overestimated the TD
gravitational-wave energy at future null infinity by
$2.02\%$ over $10\leq\tau\leq30$.
In Eq.~\eqref{eq:energyresidual}, the cross term between
the TD waveform derivatives and their reconstruction errors
partly canceled the squared relative error in these derivatives.
Adding the first overtones reduced the squared error but
made the cross term positive, raising the overestimate to
$6.74\%$. With the second overtones included, the cross term
and the squared error were $-0.698\%$ and $0.071\%$,
respectively, so the 15-mode QNM sum underestimated the TD
energy by $0.63\%$.
To quantify interference among the modes, we compared the same
QNM energy $E_{\rm QNM}^\infty$ with the sum $\sum_j E_j$ of
the individual mode energies [Eq.~\eqref{eq:modal-energy-decomposition}].
Destructive interference reduced $E_{\rm QNM}^\infty$ to
$20.9\%$ of $\sum_j E_j$.
Among all pairs of mode families, $g_{\rm o}$ and
$e_{\rm o}$ produced the largest reduction.

Finally, we included the prompt response by integrating the full
TD flux through $\tau=80$. At $\bar g=5$, increasing $\eta$ from
zero to $0.4$ raised the even share of the radiated gravitational
energy from zero to $84.51\%$. The decrease in odd radiation
offset most of the increase in even radiation, so the fraction of
initial axion energy converted into gravitational waves rose only
from $0.7234\%$ to $0.7512\%$. At $\bar g=0.9$, the same change in
$\eta$ raised the even share from zero to $65.13\%$ and the
conversion efficiency from $0.0887\%$ to $0.1093\%$. For both
couplings, the even share exceeded $95\%$ at $\eta=0.6$ and
vanished in the purely magnetic limit.

Our results apply to linear quadrupolar perturbations of static
BHs. On the 16 backgrounds in Table~\ref{tab:energyfractions},
we found no evidence of exponential growth within the frequency
and time ranges tested (Appendix~\ref{app:numericalchecks}).
These checks do not establish stability of the full spectrum.
Extending the analysis to rotating BHs, massive axions, and
astrophysical sources would test how these effects enter
observable ringdown signals.

\section*{Acknowledgments}

S.T. acknowledges support from JSPS KAKENHI Grant Nos.~26K07090
and 26H00847 and from the Waseda University Special Research
Projects (No.~2026C-486).

\section*{Data availability}

The data and codes supporting this study are available from the
authors upon reasonable request. They include the QNM frequencies,
excitation coefficients, TD waveforms, and the data and codes for
radiation extraction, the first-order magnetic response, and the
independent numerical checks.

\section*{AI use disclosure}

The authors used ChatGPT and Codex (OpenAI) for assistance with symbolic and
numerical calculations, code development, validation, literature
searches, and manuscript editing. 
The authors directed this work, reviewed and revised the material, and checked the results
using the analytical and numerical tests described in this paper.
The authors take full responsibility for the scientific content
and the final manuscript.

\appendix
\renewcommand{\theequation}{\Alph{section}.\arabic{equation}}

\section{Radiative metric amplitudes and flux normalization}
\label{app:metricflux}

We derive the metric amplitudes $H_e$ and $H_o$ in
Eqs.~\eqref{eq:metricdetectors} and~\eqref{eq:metricdetectorsodd} and
their energy flux~\eqref{eq:GWflux} in Sec.~\ref{sec:metricflux},
starting from the metric perturbations and harmonics of
Sec.~\ref{sec:dynamicalfields}. We also check the flux normalization
against the reduced action~\eqref{eq:quadraticaction}.

\textit{Even-parity amplitude.}---Following Ref.~\cite{Martel:2005irr},
we write the even-parity metric perturbations as
$\delta g_{ac}=h_{ac}Y$, $\delta g_{aA}=j_aD_AY$, and
$\delta g_{AB}=r^2(\mathsf K\gamma_{AB}Y+\mathsf GY_{AB})$,
before fixing the gauge. Here $h_{ac}$ is a symmetric tensor on the
$(t,r)$ submanifold, $j_a$ was defined in Sec.~\ref{sec:dynamicalfields},
and $\mathsf K$ and $\mathsf G$ are the trace and trace-free angular
amplitudes. All depend on $(t,r)$. We define $r_a=\partial_a r$,
$r^a=g_{\rm bg}^{ac}r_c$, and $p_a=j_a-(r^2/2)\nabla_a\mathsf G$,
where $g_{\rm bg}^{ac}$ is the inverse background metric on this submanifold.
The gauge-invariant metric combinations are
\begin{align}
 \widetilde h_{ac}&=h_{ac}-\nabla_a p_c-\nabla_c p_a,
 \label{eq:evengaugehab}\\
 \widetilde{\mathsf K}&=\mathsf K+\frac{L}{2}\mathsf G-\frac{2}{r}r^ap_a.
 \label{eq:evengaugeKgeneral}
\end{align}
We extend the Zerilli--Moncrief amplitude to the backgrounds of
Sec.~\ref{sec:ematheory} by defining
\begin{equation}
 H_e=\frac{2r}{L}\left[\widetilde{\mathsf K}+
 \frac{2}{\Lambda_g}\left(r^ar^c\widetilde h_{ac}
 -rr^a\partial_a\widetilde{\mathsf K}\right)\right].
 \label{eq:evengeneralmetric}
\end{equation}
We choose $\Lambda_g=L+rh'-2h$ to express $H_e$ solely in terms
of $\Psi$. Its expansion is $L-2+6M/r+O(r^{-2})$, which agrees
with the Schwarzschild expression through order $1/r$.
Gauge invariance alone permits other smooth, nonzero choices.
However, the term multiplying $2/\Lambda_g$ in
Eq.~\eqref{eq:evengeneralmetric} is generally $O(1)$ at fixed $u$.
The overall factor of $r$ then makes an $O(r^{-1})$ change in
$\Lambda_g$ potentially significant at infinity, whereas an
$O(r^{-2})$ change preserves $H_e^\infty$.

In the gauge~\eqref{eq:metricperturbations}, $\mathsf K=\mathsf G=0$
and $(j_t,j_r)=(0,h_1^{\rm e})$. Hence $p_t=0$, $p_r=h_1^{\rm e}$, and
$h_{rr}=H_2/h$. Since $r^a=(0,h)$ and
$\Gamma^r{}_{rr}=-h'/(2h)$, we have
$\widetilde h_{rr}=H_2/h-2(h_1^{\rm e})'-(h'/h)h_1^{\rm e}$. It follows that
\begin{align}
 \widetilde{\mathsf K}&=-\frac{2h}{r}h_1^{\rm e}, \label{eq:evengaugeK}\\
 r^ar^c\widetilde h_{ac}-rr^a\partial_a\widetilde{\mathsf K}
 &=h\left[H_2+\left(h'-\frac{2h}{r}\right)h_1^{\rm e}\right].
 \label{eq:evengaugeI}
\end{align}
Substituting these expressions in Eq.~\eqref{eq:evengeneralmetric}
and using the chosen $\Lambda_g$ gives
\begin{equation}
 H_e=\frac{4h}{L\Lambda_g}(rH_2-Lh_1^{\rm e})
 =\frac{4h\Psi}{L\Lambda_g}.
 \label{eq:evengaugemetric}
\end{equation}
Since $\psi_2=(r-r_h)\Psi/r$, this is Eq.~\eqref{eq:metricdetectors}.

\textit{Odd-parity amplitude.}---Before fixing the gauge, the odd
metric perturbations are $\delta g_{aA}=h_a^{\rm o}X_A$ and $\delta g_{AB}=h_2^{\rm o}X_{AB}$, where
$h_a^{\rm o}(t,r)$ and $h_2^{\rm o}(t,r)$ are the odd metric amplitudes. We use the
odd harmonics defined in Sec.~\ref{sec:dynamicalfields} and form the invariant
$\widetilde h_a^{\rm o}=h_a^{\rm o}-\nabla_a h_2^{\rm o}/2+r_a h_2^{\rm o}/r$.
The Cunningham--Price--Moncrief amplitude is
\begin{equation}
 H_o=\frac{2r}{L-2}\varepsilon^{ac}
 \left(\nabla_a\widetilde h_c^{\rm o}-\frac{2}{r}r_a\widetilde h_c^{\rm o}\right),
 \label{eq:oddgeneralmetric}
\end{equation}
where $\varepsilon^{ac}$ is the contravariant volume form on the $(t,r)$
submanifold, with $\varepsilon^{tr}=-1/\sqrt N$ for the metric
\eqref{eq:backgroundmetric}. In our gauge, $h_2^{\rm o}=0$,
$\widetilde h_t^{\rm o}=-\mathcal Q$, and $\widetilde h_r^{\rm o}=-\mathcal W$,
so Eq.~\eqref{eq:oddgeneralmetric} becomes
\begin{equation}
 H_o=\frac{2(r\dot{\mathcal W}-r\mathcal Q'+2\mathcal Q)}{(L-2)\sqrt N}.
 \label{eq:oddgaugemetric}
\end{equation}
From Eq.~\eqref{eq:auxodd}, the numerator in parentheses is
$\chi+2r\sqrt N E\delta A/\Mp^2$. With $\chi=\psi_4$ and
$\delta A=\psi_5$ [Eq.~\eqref{eq:fixedfields}], we obtain
Eq.~\eqref{eq:metricdetectorsodd}. The electromagnetic term is
needed at finite radius. Its coefficient is $O(r^{-1})$ at infinity.

\textit{Flux at future null infinity.}---In the asymptotic
radiation gauge of Sec.~\ref{sec:metricflux}, the leading
trace-free perturbation of the angular metric $r^2\gamma_{AB}$
at fixed $u=t-r_*$ is
\cite{Martel:2005irr,BishopRezzolla:2016extraction}
\begin{equation}
 \delta g_{AB}^{\rm rad}
 =r\left(H_e^\infty Y_{AB}+H_o^\infty X_{AB}\right)+O(1).
 \label{eq:radiationmetric}
\end{equation}
This gives the strain relation~\eqref{eq:asymptoticstrain} after
division by $r^2$. These angular components refer to a different
gauge from Eq.~\eqref{eq:metricperturbations}, in which they were
set to zero. The gauge-invariant amplitudes $H_e,H_o$ are unchanged.

As in Sec.~\ref{sec:metricflux}, $E_{\rm GW}(u)$ denotes the cumulative
gravitational-wave energy radiated to future null infinity up to
retarded time $u$. The gravitational energy flux $\mathcal F_G$ is
the radiated energy per unit retarded time, integrated over all angles.
We use $G_N$ for Newton's constant and
${\rm d}\Sigma=\sin\theta\,{\rm d}\theta\,{\rm d}\varphi$ for the
unit-sphere area element. At quadratic order in the gravitational
perturbation, this flux is given by the transverse, trace-free strain
$\delta g_{AB}^{\rm rad}/r^2$ as~\cite{Bondi:1962news}
\begin{equation}
 \begin{aligned}
 \mathcal F_G(u)&\equiv\frac{{\rm d}E_{\rm GW}}{{\rm d}u}\\
 &=\lim_{r\to\infty}\frac{r^2}{32\pi G_N}
   \int {\rm d}\Sigma\,\gamma^{AC}\gamma^{BD}\\
 &\quad\times
 \partial_u\!\left(\frac{\delta g_{AB}^{\rm rad}}{r^2}\right)
 \partial_u\!\left(\frac{\delta g_{CD}^{\rm rad}}{r^2}\right).
 \end{aligned}
 \label{eq:strainenergyflux}
\end{equation}
The derivatives are taken at fixed $r$ and angles, and the limit is
taken at fixed $u$. The contraction with $\gamma^{AC}\gamma^{BD}$
gives the squared strain derivative, while $r^2{\rm d}\Sigma$ is
the area element of the large sphere. Inserting
Eq.~\eqref{eq:radiationmetric}, each strain derivative contributes a
factor $1/r$. Their product cancels the area factor $r^2$, giving
\begin{equation}
 \begin{aligned}
 &\mathcal F_G=\frac{1}{32\pi G_N}\int {\rm d}\Sigma\,
  \bigl(\partial_u H_e^\infty Y_{AB}+\partial_u H_o^\infty X_{AB}\bigr)\\
 &\qquad \qquad \qquad\, \times 
 \bigl(\partial_u H_e^\infty Y^{AB}+\partial_u H_o^\infty X^{AB}\bigr).
 \end{aligned}
 \label{eq:angularenergyflux}
\end{equation}
Here the angular indices on the tensor harmonics are raised with
$\gamma^{AB}$. To evaluate this integral, we need the norms
and the mutual inner product of the two tensor harmonics.
For the even norm, we first calculate the integral of the squared
second angular derivatives $D_AD_BY$. Integration by parts requires
commuting derivatives acting on the gradient $D_BY$, which introduces
the intrinsic curvature of the sphere. We denote the Ricci tensor
constructed from the two-dimensional unit-sphere metric $\gamma_{AB}$
by $R_{AB}[\gamma]$. Since the sphere has unit radius, this tensor
satisfies $R_{AB}[\gamma]=\gamma_{AB}$. Using
$D^A=\gamma^{AB}D_B$ and $D^AD_AY=-LY$, we obtain
\begin{equation}
 \begin{aligned}
 D^AD_AD_BY
 &=D_B(D^AD_AY)+R_B{}^C[\gamma]D_CY\\
 &=-(L-1)D_BY.
 \end{aligned}
 \label{eq:spheregradientidentity}
\end{equation}
Integration by parts on the sphere, which has no boundary, then gives
\begin{equation}
 \int(D_AD_BY)(D^AD^BY)\,{\rm d}\Sigma=L(L-1),
 \label{eq:spherehessiannorm}
\end{equation}
where we used $D^AD_AY=-LY$ and
$\int Y^2\,{\rm d}\Sigma=1$.

To calculate the even-parity normalization integral, we substitute
$Y_{AB}=D_AD_BY+(L/2)\gamma_{AB}Y$. Using
$\gamma_{AB}\gamma^{AB}=2$ and $D^AD_AY=-LY$, the trace terms
contribute $-L^2+L^2/2=-L^2/2$. Combining this contribution with
Eq.~\eqref{eq:spherehessiannorm} gives
\begin{equation}
 \int Y_{AB}Y^{AB}\,{\rm d}\Sigma=\frac{L(L-2)}{2}.
 \label{eq:tensorharmonicnorm}
\end{equation}

For the odd-parity normalization integral, the definitions of
$X_{AB}$ and $Y_{AB}$ in Sec.~\ref{sec:dynamicalfields} give
$X_{AB}=-(\varepsilon_A{}^CY_{BC}+\varepsilon_B{}^CY_{AC})/2$.
Because $Y_{AB}$ is symmetric and trace-free, this relation implies
$X_{AB}X^{AB}=Y_{AB}Y^{AB}$. The odd-parity norm is therefore
\begin{equation}
 \int X_{AB}X^{AB}\,{\rm d}\Sigma
 =\int Y_{AB}Y^{AB}\,{\rm d}\Sigma=\frac{L(L-2)}{2}.
 \label{eq:oddtensorharmonicnorm}
\end{equation}

The mixed integral determines whether the even and odd amplitudes
produce a cross term in the angularly integrated flux.
The integrand $Y_{AB}X^{AB}$ changes sign under parity, whereas
the sphere and its area element are unchanged. The mixed
integral therefore vanishes,
\begin{equation}
 \int Y_{AB}X^{AB}\,{\rm d}\Sigma=0.
 \label{eq:tensorharmonicorthogonality}
\end{equation}
Substituting Eqs.~\eqref{eq:tensorharmonicnorm}--\eqref{eq:tensorharmonicorthogonality}
into Eq.~\eqref{eq:angularenergyflux} removes the even--odd cross term
and gives the first line of Eq.~\eqref{eq:GWflux}, with $\Mp^2=(8\pi G_N)^{-1}$
and $\mathcal N_\ell$ defined in Eq.~\eqref{eq:GWfluxprefactor}. Taking the asymptotic
limits in Eqs.~\eqref{eq:metricdetectors} and~\eqref{eq:metricdetectorsodd}
gives the second line.

We check that this flux and the initial energy in
Appendix~\ref{app:localenergy} have the same normalization.
The outward canonical flux of Eq.~\eqref{eq:quadraticaction} is
$\dot{\bm\psi}^{\rm T}(\partial\mathcal L^{(2)}/\partial\bm\psi_r)
=2\dot{\bm\psi}^{\rm T}\bm\pi(\bm\psi)$ by Eq.~\eqref{eq:halfmomentum}. For outgoing waves,
$\partial_r\bm\psi\simeq-\dot{\bm\psi}/v$ and $\widehat C\to0$,
so $\bm\pi(\bm\psi)\simeq-\widehat G\dot{\bm\psi}/v=K_*\dot{\bm\psi}$
[Eq.~\eqref{eq:tortoisekinetic}]. The flux thus tends to
$2\dot{\bm\psi}^{\rm T}K_*\dot{\bm\psi}$.
In the reduced action, the off-diagonal kinetic entries involving
$\psi_2$ or $\psi_4$ vanish at infinity, and
\begin{equation}\label{eq:asymptotickineticweights}
 (K_*)_{22}\to\frac{\Mp^2}{L(L-2)},\qquad
 (K_*)_{44}\to\frac{\Mp^2 L}{4(L-2)}.
\end{equation}
The factor of two in the canonical flux converts these weights
into the coefficients of $|\partial_u\psi_2^\infty|^2$ and
$|\partial_u\psi_4^\infty|^2$ in Eq.~\eqref{eq:GWflux}.

\section{Initial energy and normalization of the velocity pulses}
\label{app:localenergy}

We derive the pulse normalization~\eqref{eq:amplitudes} from
the reduced action and give its analytic value for an axion pulse
on electric RN.

For the real solution $\bm\psi_b$ of Sec.~\ref{sec:initialsources},
the symmetry of $\widehat K$ in Eq.~\eqref{eq:quadraticaction}
gives $\partial\mathcal L^{(2)}/\partial\dot{\bm\psi}_b
=2\widehat K\dot{\bm\psi}_b$. The Legendre transform with respect
to the physical time $t$ gives the initial canonical energy
\begin{equation}
 \begin{aligned}
 E^{(2)}={}&\int_{r_h}^{\infty}{\rm d}r\,
 \left[
 \dot{\bm\psi}_b^{\rm T}
 \frac{\partial\mathcal L^{(2)}}{\partial\dot{\bm\psi}_b}
 -\mathcal L^{(2)}
 \right]_{t=0}\\
 ={}&\int_{r_h}^{\infty}{\rm d}r\,
 \bigl[
 \dot{\bm\psi}_b^{\rm T}\widehat K\dot{\bm\psi}_b
 -(\partial_r\bm\psi_b)^{\rm T}\widehat G\partial_r\bm\psi_b\\
 &\qquad~~~~
 -2\bm\psi_b^{\rm T}\widehat C\partial_r\bm\psi_b
 -\bm\psi_b^{\rm T}\widehat M\bm\psi_b
 \bigr]_{t=0}.
 \end{aligned}
 \label{eq:initialcanonicalenergy}
\end{equation}
Equation~\eqref{eq:initialdisplacement} sets $\bm\psi_b(0,r)=0$
for all $r$, so its radial derivative also vanishes. Only the
kinetic term survives. Using $\mathrm{d}r=Mv\,{\rm d}X$ and the
initial velocity $\dot{\bm\psi}_b(0,r)=\bm p_b(X)/M$, we obtain
\begin{equation}
 E^{(2)}=\frac{1}{M}\int_{-\infty}^\infty{\rm d}X\,
 \bm p_b^{\rm T}(v\widehat K)\bm p_b,
 \label{eq:initialenergyderivation}
\end{equation}
which gives Eq.~\eqref{eq:initialenergy} with $K_*=v\widehat K$
[Eq.~\eqref{eq:tortoisekinetic}].
For the pulse in Eq.~\eqref{eq:pulse}, only component $b$ of
$\bm p_b$ is nonzero. The dimensionless energy $\widehat E=M E^{(2)}$ is then
\begin{equation}
 \widehat E
 =a_b^2\int_{-\infty}^{\infty}{\rm d}X\,
 e^{-(X-X_s)^2/\sigma^2}(K_*)_{bb}(X).
 \label{eq:gaussianinitialenergy}
\end{equation}
Solving for $a_b>0$ at $\widehat E=1/2$ gives
Eq.~\eqref{eq:amplitudes}. On electric RN the axion kinetic
weight is constant, $(K_*)_{33}=1/2$, and the Gaussian integral gives
\begin{equation}
 \widehat E=\frac12 a_3^2\sigma\sqrt{\pi},\qquad
 a_3=(\sigma\sqrt{\pi})^{-1/2}\quad(\widehat E=1/2).
 \label{eq:pulseamplitudederivation}
\end{equation}
On the dyonic backgrounds the weight varies across the pulse,
so we evaluate Eq.~\eqref{eq:gaussianinitialenergy} numerically.

\section{Evaluation of the QNM pole residue}
\label{app:residuecalculation}

We compute the numerator and denominator of the pole residue
in Eq.~\eqref{eq:residue} with the same mode normalization.
The mode profile at the observation and source radii gives
the numerator $\bm\psi_j(r)\bm\psi_j(r')^{\rm T}$.
Its value $\bm z_j=\bm\psi_j(r_m)$ at the matching radius and
the frequency derivative of $J$ give the denominator $\mathcal D_j$.

\textit{Mode profiles and residue numerator.}---
For the six backgrounds in Table~\ref{tab:backgrounds} used in
Secs.~\ref{sec:dyonic} and~\ref{sec:waveforms}, we retain all five
fields, including at $\eta=0$.
Substituting the phase decomposition
\eqref{eq:boundaryphase} into Eq.~\eqref{eq:normalform} gives a
radial equation for $\bm u_{\rm reg}(x)$ on $0\leq x=r_h/r\leq1$.

We discretize the interval in $x$ using $N_c$ Chebyshev--Gauss
nodes, with $N_c=64$ by default. To control discretization
errors, we increase $N_c$ to 96 for all 15 modes at
$(\bar g,\eta)=(5,0.4)$ and for the $g_{\rm o}$ second overtone
at $(\bar g,\eta)=(5,0)$ and $(5,0.1)$.
The nodes are at $x_k=(1-\cos\theta_k)/2$,
where $\theta_k=(2k-1)\pi/(2N_c)$ and $k=1,\ldots,N_c$. The nodes
cluster near infinity ($x=0$) and the horizon ($x=1$) but exclude
both endpoints. We interpolate the five components as
\begin{equation}
 \bm u_{\rm reg}(x)\simeq
 \sum_{k=1}^{N_c}\ell_k(x)\bm u_{\rm reg}(x_k).
 \label{eq:spectralinterpolation}
\end{equation}
Here $x_p$ denotes any one of the $N_c$ nodes. The Lagrange
polynomial $\ell_k(x)=\prod_{q\ne k} (x-x_q)/(x_k-x_q)$ satisfies
$\ell_k(x_p)=\delta_{kp}$ because every factor is unity for $p=k$
and the factor with $q=p$ vanishes for $p\ne k$.
Equation~\eqref{eq:spectralinterpolation}
therefore reproduces the prescribed nodal values. Since only
$\ell_k(x)$ depends on $x$, differentiating the interpolant gives
linear combinations of the same nodal values, with weights
$\ell_k'(x_p)$ and $\ell_k''(x_p)$ for the first and second
derivatives at $x_p$. Here primes denote derivatives with respect to $x$.

We arrange the five components of $\bm u_{\rm reg}$ at each of
the $N_c$ nodes into a single column vector $\bm u$ of length
$5N_c$. The first five entries are the components of
$\bm u_{\rm reg}(x_1)$, the next five those of
$\bm u_{\rm reg}(x_2)$, and so on. Imposing the radial equation
at each node gives the quadratic eigenvalue problem
\begin{equation}
 (\mathsf L_0+\omega\mathsf L_1+\omega^2\mathsf L_2)\bm u=0.
 \label{eq:spectralqep}
\end{equation}
The $5N_c\times5N_c$ matrices $\mathsf L_0,\mathsf L_1,\mathsf L_2$
multiply the three powers of $\omega$ generated by the radial
equation and the phase in Eq.~\eqref{eq:boundaryphase}.
Solving Eq.~\eqref{eq:spectralqep} gives candidate frequencies
and right eigenvectors. For mode $j=(\lambda,n)$ of family
$\lambda$ and overtone number $n$, the eigenvector at $\omega_j$ is
\begin{equation}
 \bm u_j=
 \begin{pmatrix}
 \bm u_{{\rm reg},j}(x_1)\\
 \vdots\\
 \bm u_{{\rm reg},j}(x_{N_c})
 \end{pmatrix}.
 \label{eq:spectralmodevector}
\end{equation}
We divide $\bm u_j$ by its entry of largest modulus, setting
that entry to one, and substitute the nodal values
$\bm u_{{\rm reg},j}(x_k)$ into Eq.~\eqref{eq:spectralinterpolation}
to obtain the regular profile $\bm u_{{\rm reg},j}(x)$.

At $x_m=r_h/r_m$ we restore the phase in Eq.~\eqref{eq:boundaryphase}
to obtain $\bm z_j=\bm\psi_j(r_m)
=e^{i\omega_j\zeta(r_m)}\bm u_{{\rm reg},j}(x_m)$. We test
Eq.~\eqref{eq:matchingnull} at $r_m=2r_h$. For the 90 modes used
here, the largest normalized mismatch
$\|J(\omega_j)\bm z_j\|_2/(\|J(\omega_j)\|_F\|\bm z_j\|_2)$
is below $2.2\times10^{-8}$. Here $\|\cdot\|_2$ is the Euclidean
vector norm. The Frobenius norm of $J$ is
$\|J\|_F=(\sum_{I,I'}|J_{II'}|^2)^{1/2}$. Evaluating the same profile at
$x=r_h/r$ and $x'=r_h/r'$ gives the numerator of Eq.~\eqref{eq:residue},
\begin{equation}
 \begin{aligned}
 \bm\psi_j(r)\bm\psi_j(r')^{\rm T}
  ={}& e^{i\omega_j[\zeta(r)+\zeta(r')]}\\[-2pt]
  &{}\times\bm u_{{\rm reg},j}(x)\bm u_{{\rm reg},j}(x')^{\rm T}.
 \end{aligned}
 \label{eq:spectralresiduenumerator}
\end{equation}

For the three-field electric benchmark of Sec.~\ref{sec:electric},
we work in the symmetric basis. We integrate the ingoing
and outgoing bases at each continued-fraction
frequency $\omega_j$ to the complex matching point $r_m=r_++3iM$.
We choose a nonzero null vector $\bm z_j$ of $J(\omega_j)$.
Since $U_{\rm in}$ and $U_{\rm out}$ are invertible there,
the common field value $\bm z_j$ fixes
$\bm c_{s,j}=U_s(r_m,\omega_j)^{-1}\bm z_j$ for each basis.
The half-momentum at that point is
$\bm\pi_s(r_m)=\Pi_s(r_m,\omega_j)\bm c_{s,j}
=\Gamma_s(r_m,\omega_j)\bm z_j$. Thus
$\bm\pi_{\rm out}(r_m)-\bm\pi_{\rm in}(r_m)=J(\omega_j)\bm z_j=0$.
The two solutions $U_s(r,\omega_j)\bm c_{s,j}$ agree in both
field and half-momentum, so they represent a single mode
[Eq.~\eqref{eq:boundarypropagation}]. We continue this mode to
the real radii $r$ and $r'$ to form the numerator of Eq.~\eqref{eq:residue}.

\textit{Residue denominator.}---
In each system we use the same $\bm z_j$ as in the mode calculation
to evaluate $\mathcal D_j=\bm z_j^{\rm T}J_{,\omega}(\omega_j)\bm z_j$,
the denominator in Eq.~\eqref{eq:residue}. Differentiating
$J=\Gamma_{\rm out}-\Gamma_{\rm in}$ [Eq.~\eqref{eq:matchingJ}]
with respect to the physical frequency $\omega$ at fixed $r_m$
and background gives $J_{,\omega}=\Upsilon_{\rm out}-\Upsilon_{\rm in}$,
where $\Upsilon_s=\partial_\omega\Gamma_s$.

Equation~\eqref{eq:halfmomentum} and
the homogeneous equation $\mathcal E_\omega\bm\psi_\omega=0$
[Eq.~\eqref{eq:actionoperator}] give
\begin{align}
 \partial_r\bm\psi_\omega&=\widehat G^{-1}
       (\bm\pi_\omega-\widehat C^{\rm T}\bm\psi_\omega),
 \label{eq:fieldfirstorder}\\
 \partial_r\bm\pi_\omega&=\widehat C\partial_r\bm\psi_\omega+
       (\widehat M+\omega^2\widehat K)\bm\psi_\omega .
 \label{eq:momentumfirstorder}
\end{align}
Here $\bm\pi_\omega=\bm\pi(\bm\psi_\omega)$ as in Sec.~\ref{sec:momentummatching}.
The corresponding columns of $U_s$ and $\Pi_s$
[Eqs.~\eqref{eq:fieldbasis} and~\eqref{eq:momentumbasis}] satisfy
these equations. For $\bm\psi_s=U_s\bm c_s$ the half-momentum is
$\bm\pi_s=\Pi_s\bm c_s=\Gamma_s\bm\psi_s$. We can thus evolve
$\Gamma_s=\Pi_s U_s^{-1}$ directly wherever $U_s$ is invertible.

With primes denoting $\partial_r$ and $s$ suppressed, differentiation
of $\Gamma U=\Pi$ gives $\Gamma'=(\Pi'-\Gamma U')U^{-1}$.
We substitute $U'$ and $\Pi'$ from Eqs.~\eqref{eq:fieldfirstorder}
and~\eqref{eq:momentumfirstorder} and differentiate the resulting
equation with respect to $\omega$ at fixed $r$ and background.
This gives
\begin{align}
 \Gamma'&=\widehat M+\omega^2\widehat K+(\widehat C-\Gamma)\widehat G^{-1}(\Gamma-\widehat C^{\rm T}),
 \label{eq:riccatiR}\\
 \Upsilon'&=2\omega\widehat K-\Upsilon\widehat G^{-1}(\Gamma-\widehat C^{\rm T})+(\widehat C-\Gamma)\widehat G^{-1}\Upsilon .
 \label{eq:riccati}
\end{align}
For each of the 90 spectral modes, we integrate
Eqs.~\eqref{eq:riccatiR} and~\eqref{eq:riccati} at $\omega_j$
outward from near the horizon and inward from large radius.
Both integrations end at $r_m=2r_h$. We choose complex paths along which the selected
waves decay toward their respective boundaries.
The leading wave factors give the starting values
$\Gamma_s\simeq\widehat C^{\rm T}\pm i\omega_j\widehat G/v$
and $\Upsilon_s\simeq\pm i\widehat G/v$, with $+$ for the
outgoing wave and $-$ for the ingoing wave.
In units $r_h=1$, the outer ray $r=r_m+y e^{i\vartheta}$ makes an
angle $\vartheta=75^\circ$ with the positive real axis. We integrate
from $y=100$ to zero, with $y$ the distance from $r_m$ along the ray. For the inner path we use the same angle
in the logarithmic coordinate
$w=\log[(r-r_h)/r_h]$. The inner ray
$w=\log 0.1-y_h e^{i\vartheta}$, with $y_h\geq0$ the distance
along this ray in the $w$ plane, traces a spiral around the
horizon in the $r$ plane. We start at $|r-r_h|/r_h=10^{-4}$,
integrate to $y_h=0$, and continue along the
real axis from $1.1r_h$ to $r_m$. On both paths the required
decay holds if $\operatorname{Im}(\omega_j e^{i\vartheta})>0$.
All 90 frequencies with positive real part satisfy
$|\arg\omega_j|<67^\circ$, so $\vartheta=75^\circ$ meets this
condition.

For the three-field benchmark we integrate $U_s$ and $\Pi_s$
together with their frequency derivatives, including the derivatives of
the boundary series. Differentiating $\Gamma_s U_s=\Pi_s$ gives
$\Upsilon_s U_s+\Gamma_s\partial_\omega U_s=\partial_\omega\Pi_s$.
Subtracting $\Gamma_s\partial_\omega U_s$ and multiplying on the
right by $U_s^{-1}$ gives
$\Upsilon_s=(\partial_\omega\Pi_s-\Gamma_s\partial_\omega U_s)U_s^{-1}$
at the matching point.

In both systems, $\Upsilon_{\rm out}-\Upsilon_{\rm in}$
at $r_m$ gives $J_{,\omega}(\omega_j)$. We thus obtain
\begin{equation}
 \mathcal D_j=\bm z_j^{\rm T}
 [\Upsilon_{\rm out}(r_m,\omega_j)-\Upsilon_{\rm in}(r_m,\omega_j)]\bm z_j .
 \label{eq:residueevaluation}
\end{equation}
For the spectral modes, inserting
Eqs.~\eqref{eq:spectralresiduenumerator} and~\eqref{eq:residueevaluation}
into Eq.~\eqref{eq:residue} completes the calculation. To obtain
the five-field excitation coefficients in Eq.~\eqref{eq:excitationcoefficient},
we evaluate the source overlap~\eqref{eq:sourceoverlap} by
240-point Gauss--Legendre quadrature on $|X-X_s|\leq12\sigma$,
omitting nodes with $X\leq-25$.

For the electric benchmark we restrict all quantities to the
three active fields. In the symmetric basis of Sec.~\ref{sec:electric},
the kinetic matrix is $\mathsf F_{\rm RN}^{\rm T}K_*\mathsf F_{\rm RN}$
and the initial velocity is $\mathsf F_{\rm RN}^{-1}\bm p_b$.
Thus the source in Eq.~\eqref{eq:initialdatasource} becomes
$\mathsf F_{\rm RN}^{\rm T}\bm S_b$ and the overlap in
Eq.~\eqref{eq:sourceoverlap} is unchanged. Transforming the output
back to $\bm\psi_o$ gives
$\mathcal R_j=\mathsf F_{\rm RN}\mathcal R_{j,{\rm sym}}\mathsf F_{\rm RN}^{\rm T}$,
where $\mathcal R_{j,{\rm sym}}$ is the residue in the symmetric
basis. We use this $\mathcal R_j$ for the coefficients in
Eq.~\eqref{eq:electric-excitationcoefficient}.

\section{Numerical accuracy checks}
\label{app:numericalchecks}

We check the QNM frequencies and excitation coefficients
by direct radial matching. We then test the TD waveforms and
radiated energies under grid refinement and changes in the
extrapolation to infinity. These checks assess whether numerical
errors can explain the differences between the TD solutions and
the finite QNM sums in Secs.~\ref{sec:electric}--\ref{sec:waveforms}.

\subsection{Checks of QNM frequencies and excitation coefficients}
\label{app:frequencyaccuracy}

In Appendix~\ref{app:residuecalculation} we solve the spectral
eigenvalue problem~\eqref{eq:spectralqep} for the five-field
modes and use $J_{,\omega}$ to compute the residues
[Eqs.~\eqref{eq:residue} and~\eqref{eq:residueevaluation}].
Here we determine both the frequencies and the residues directly
from the continuity and jump conditions at $r_m$. We use this
method to check the 90 spectral modes and to compute the six
additional modes at $(\bar g,\eta)=(5,0.05)$ in
Fig.~\ref{fig:asymptoticinterference}(c). We also examine the
spectrum near the imaginary axis and check the three-field
electric benchmark separately.

We remove the phase in Eq.~\eqref{eq:boundaryphase} and expand
the regular amplitudes through eighth order in $1-x$ at the
horizon and in $x$ at infinity. Starting from these series, we
integrate the transformed radial equations to $r_m$, restore
the phase to obtain $U_s$, and compute $\Pi_s$ from
Eq.~\eqref{eq:momentumbasis}. This is equivalent to evolving
Eqs.~\eqref{eq:fieldfirstorder} and~\eqref{eq:momentumfirstorder}
for each column pair.

For a point source at $r_m$, Eqs.~\eqref{eq:greenpropagation}
and~\eqref{eq:greenmomentumpropagation} give
$G_E(r,r_m;\omega)=U_s(r)\mathsf A_s$ and $\bm\pi(G_E)=\Pi_s(r)\mathsf A_s$.
Here $s={\rm in}$ for $r<r_m$ and $s={\rm out}$ for $r>r_m$.
Continuity gives $\mathsf A_s=U_s^{-1}(r_m)G_m$, with
$G_m=G_E(r_m,r_m;\omega)$. We denote the number of fields by $N_f$. Each $N_f\times N_f$ matrix $\mathsf A_s$
contains one coefficient vector per source column. The matching
equations at $r_m$ are
\begin{equation}
 \underbrace{\begin{pmatrix}
 U_{\rm in}&-U_{\rm out}\\
 \Pi_{\rm in}&-\Pi_{\rm out}
 \end{pmatrix}}_{\mathcal M(\omega)}
 \underbrace{\begin{pmatrix}\mathsf A_{\rm in}\\ \mathsf A_{\rm out}\end{pmatrix}}_{\mathsf A}
 =
 \underbrace{\begin{pmatrix}0_{N_f\times N_f}\\ \mathbf{1}_{N_f}\end{pmatrix}}_{\mathsf B}.
 \label{eq:fullmatching}
\end{equation}
Here $\mathcal M$ is the $2N_f\times2N_f$ matching matrix,
$\mathsf A$ the coefficient matrix, and $\mathsf B$ the source
matrix. We use $N_f=5$ for the full system and $N_f=3$ for the
electric benchmark. The upper block row imposes field continuity,
$U_{\rm in}\mathsf A_{\rm in}=U_{\rm out}\mathsf A_{\rm out}=G_m$. The lower block row gives
the half-momentum jump~\eqref{jump},
$\Pi_{\rm in}\mathsf A_{\rm in}-\Pi_{\rm out}\mathsf A_{\rm out}=\mathbf{1}_{N_f}$,
where the $N_f\times N_f$ identity matrix $\mathbf{1}_{N_f}$ represents one
unit point source per column.
Substituting $\mathsf A_s=U_s^{-1}(r_m)G_m$ into the lower row and using
Eq.~\eqref{eq:matchingJ}, we obtain
\begin{equation}
 \begin{aligned}
 \mathbf{1}_{N_f}&=(\Pi_{\rm in}U_{\rm in}^{-1}-\Pi_{\rm out}U_{\rm out}^{-1})G_m\\
    &=(\Gamma_{\rm in}-\Gamma_{\rm out})G_m=-JG_m.
 \end{aligned}
 \label{eq:fullmatchingreduction}
\end{equation}
Thus $G_m=-J^{-1}$ for $\det J\ne0$, as in Eq.~\eqref{eq:localgreen}.

For a QNM there is no point source. We therefore replace $\mathbf{1}_{N_f}$
in Eq.~\eqref{eq:fullmatching} by the zero matrix, so the
half-momentum is continuous. By Eq.~\eqref{eq:boundarypropagation}
the mode has the form
\begin{equation}
 \bm\psi_j(r)=
 \begin{cases}
 U_{\rm in}(r,\omega_j)\bm c_{{\rm in},j},&r<r_m,\\
 U_{\rm out}(r,\omega_j)\bm c_{{\rm out},j},&r>r_m.
 \end{cases}
 \label{eq:directmodeexpansion}
\end{equation}
We form $\bm v_j$ from the coefficient vectors
$\bm c_{{\rm in},j}$ and $\bm c_{{\rm out},j}$ for the ingoing
and outgoing bases in Eq.~\eqref{eq:directmodeexpansion}.
With $\bm z_j=\bm\psi_j(r_m)$, the continuity conditions
\eqref{eq:qnmfieldcontinuity} and~\eqref{eq:qnmhalfcontinuity} give
\begin{equation}
 \begin{gathered}
 \bm v_j=\begin{pmatrix}\bm c_{{\rm in},j}\\ \bm c_{{\rm out},j}\end{pmatrix},
 \qquad
 \bm z_j=(U_{\rm in},0)\bm v_j=U_{\rm in}\bm c_{{\rm in},j},\\[3pt]
 \mathcal M(\omega_j)\bm v_j=
 \begin{pmatrix}
 U_{\rm in}\bm c_{{\rm in},j}-U_{\rm out}\bm c_{{\rm out},j}\\
 \Pi_{\rm in}\bm c_{{\rm in},j}-\Pi_{\rm out}\bm c_{{\rm out},j}
 \end{pmatrix}=\bm 0 .
 \end{gathered}
 \label{eq:fullmatchingmode}
\end{equation}
We determine $\omega_j$ from $\det\mathcal M(\omega_j)=0$, the
condition for a nonzero $\bm v_j$. Since
$\det\mathcal M^{\rm T}=\det\mathcal M$, the transpose is also
singular at $\omega_j$. We solve $\mathcal M(\omega_j)^{\rm T}\bm w_j=0$
for a nonzero $\bm w_j$, so $\bm w_j^{\rm T}$ is a left null
vector of $\mathcal M(\omega_j)$.

To calculate the residue we return to the point-source problem
$\mathcal M(\omega)\mathsf A(\omega)=\mathsf B$
[Eq.~\eqref{eq:fullmatching}]. At a simple zero of
$\det\mathcal M$, the inverse has a simple pole and
$\mathcal M(\omega_j)$ has rank $2N_f-1$
\cite{Beyn:2012integral,Besson:2025Keldysh}.
Indeed, a smaller rank would make all cofactors vanish and hence
give $\partial_\omega\det\mathcal M=0$.
Since $\mathsf B$ is independent of frequency, taking residues
gives $\mathcal M(\omega_j)\mathop{\rm Res}_{\omega_j}\mathsf A=0$.

Each column of the residue thus lies in the one-dimensional null
space spanned by $\bm v_j$ [Eq.~\eqref{eq:fullmatchingmode}].
Writing column $I'$ as $q_{jI'}\bm v_j$ gives
$\mathsf A=\bm v_j\bm q_j^{\rm T}/\Delta\omega+O(1)$, where
$\bm q_j=(q_{j1},\ldots,q_{jN_f})^{\rm T}$ and
$\Delta\omega=\omega-\omega_j$.

To find $\bm q_j^{\rm T}$, we multiply
$\mathcal M(\omega)\mathsf A(\omega)=\mathsf B$
[Eq.~\eqref{eq:fullmatching}] on the left by the fixed row vector
$\bm w_j^{\rm T}$. This gives
$\bm w_j^{\rm T}\mathcal M(\omega)\mathsf A(\omega)
=\bm w_j^{\rm T}\mathsf B$.
Since $\bm w_j^{\rm T}\mathcal M(\omega_j)=0$, we have
$\bm w_j^{\rm T}\mathcal M(\omega)=\Delta\omega\,\bm w_j^{\rm T}
\mathcal M_{,\omega}(\omega_j)+O(\Delta\omega^2)$,
where $\mathcal M_{,\omega}=\partial_\omega\mathcal M$ at fixed
$r_m$ and background. As $\Delta\omega\to0$, the factor
$\Delta\omega$ cancels the $1/\Delta\omega$ in the pole term of
$\mathsf A$, while the regular part contributes zero. Hence
\begin{equation}
 (\bm w_j^{\rm T}\mathcal M_{,\omega}(\omega_j)\bm v_j)\bm q_j^{\rm T}
 =\bm w_j^{\rm T}\mathsf B.
 \label{eq:fullmatchingleftprojection}
\end{equation}

To recover the Green-matrix residue in Eq.~\eqref{eq:greenlaurent},
we use $G_m=U_{\rm in}\mathsf A_{\rm in}$ from the upper block row of
Eq.~\eqref{eq:fullmatching}. Thus $G_m=(U_{\rm in},0)\mathsf A$, where the zero block
multiplies $\mathsf A_{\rm out}$. The first $N_f$ rows of $\mathsf A$ form
$\mathsf A_{\rm in}$, and the first $N_f$ entries of $\bm v_j$ form
$\bm c_{{\rm in},j}$ [Eq.~\eqref{eq:fullmatchingmode}]. Hence
$\mathsf A_{\rm in}=\bm c_{{\rm in},j}\bm q_j^{\rm T}/\Delta\omega+O(1)$.
Since $U_{\rm in}$ is regular at $\omega_j$, we have
$U_{\rm in}(r_m,\omega)=U_{\rm in}(r_m,\omega_j)+O(\Delta\omega)$.
Multiplying the $O(\Delta\omega)$ term by the pole term of
$\mathsf A_{\rm in}$ gives a finite contribution. Thus the coefficient
of $1/\Delta\omega$ in $G_m$ is $U_{\rm in}(r_m,\omega_j)$
times the residue of $\mathsf A_{\rm in}$. Using $U_{\rm in}(r_m,\omega_j)\bm c_{{\rm in},j}=\bm z_j$
and substituting $\bm q_j^{\rm T}$ from
Eq.~\eqref{eq:fullmatchingleftprojection}, we obtain
\begin{equation}
 \begin{aligned}
 \mathcal R_j(r_m,r_m)
 &=U_{\rm in}(r_m,\omega_j)\bm c_{{\rm in},j}\bm q_j^{\rm T}\\
 &=\bm z_j\bm q_j^{\rm T}
 =\frac{\bm z_j\,\bm w_j^{\rm T}\mathsf B}
      {\bm w_j^{\rm T}\mathcal M_{,\omega}(\omega_j)\bm v_j}.
 \end{aligned}
 \label{eq:fullphysicalresidue}
\end{equation}

Appendix~\ref{app:residuecalculation} computes $\mathcal D_j$
from $J_{,\omega}$ [Eq.~\eqref{eq:residueevaluation}]. Here we
obtain $\mathcal D_j$ from the independently calculated residue
in Eq.~\eqref{eq:fullphysicalresidue}. Comparing with
Eq.~\eqref{eq:localresidue} gives
$\bm z_j\bm q_j^{\rm T}=-\bm z_j\bm z_j^{\rm T}/\mathcal D_j$.
Since $\bm z_j\ne0$, we have
$\bm q_j^{\rm T}=-\bm z_j^{\rm T}/\mathcal D_j$.
For the chosen normalization of $\bm v_j$, any nonzero component
$z_{jI'}$ of $\bm z_j$ thus gives $\mathcal D_j=-z_{jI'}/q_{jI'}$.

Numerically we use all components. With $Z_j=\bm z_j\bm z_j^{\rm T}$
and $\mathcal R_{j,m}=\mathcal R_j(r_m,r_m)$, we project $\mathcal R_{j,m}$ onto $Z_j$ to
obtain $-1/\mathcal D_j=\langle Z_j,\mathcal R_{j,m}\rangle_F/\|Z_j\|_F^2$,
where $\langle Z_j,\mathcal R_{j,m}\rangle_F=\sum_{I,I'}(Z_j)_{II'}^*(\mathcal R_{j,m})_{II'}$. Complex
conjugation enters only this numerical projection. The outer product
$Z_j$ uses the ordinary transpose.
Each method then uses its own $\bm\psi_j$ and $\mathcal D_j$ in
Eqs.~\eqref{eq:excitationcoefficient} and~\eqref{eq:sourceoverlap}.

\begin{table}[!htbp]
\centering
\caption{Maximum differences between the spectral calculation and
our original direct radial matching calculation at $\ell=2$ and
$Q/M=0.6$. For each background, we give the largest absolute
frequency difference $\delta\Omega_j$ and the largest relative
excitation-matrix difference $\delta_C^j$ over the 15 modes.
We excite each field separately with $(X_s,\sigma)=(10,2)$
and $\widehat E=1/2$ and evaluate $C^j$ at $X_o=40$.}
\label{tab:independentverif}
\begin{tabular}{lcc}
\toprule
Case $(\bar g,\eta)$ & $\max_j\delta\Omega_j$ & $\max_j\delta_C^j$\\
\midrule
$(5,0)$   & $4.50\times10^{-9}$  & $4.02\times10^{-7}$\\
$(5,0.1)$ & $2.31\times10^{-8}$  & $1.37\times10^{-5}$\\
$(5,0.2)$ & $4.82\times10^{-8}$  & $4.81\times10^{-7}$\\
$(5,0.4)$ & $1.87\times10^{-11}$ & $7.83\times10^{-8}$\\
$(0.9,0)$ & $3.22\times10^{-9}$  & $5.86\times10^{-8}$\\
$(0.9,0.4)$ & $3.12\times10^{-9}$ & $3.59\times10^{-7}$\\
\bottomrule
\end{tabular}
\end{table}

For each of the 90 five-field modes, we compare the dimensionless
frequency $\Omega_j=M\omega_j$ and the excitation matrix $C^j$.
The subscript $\mathrm{ref}$ denotes the reference results from the
spectral calculation in Appendix~\ref{app:residuecalculation},
and $\mathrm{ind}$ denotes the independent results from direct radial
matching. We use the absolute frequency difference
$\delta\Omega_j=|\Omega_{j,{\rm ind}}-\Omega_{j,{\rm ref}}|$.
For the excitation matrices, we use the relative Frobenius norm
$\delta_C^j=\|C^j_{\rm ind}-C^j_{\rm ref}\|_F/\|C^j_{\rm ref}\|_F$.
Table~\ref{tab:independentverif} gives the two maxima over the
15 modes on each background. The matrix norm measures the
overall difference and gives no relative bound on a small entry.
These small differences depend on the numerical implementation.
At $(\bar g,\eta)=(5,0.4)$, for example, an independent implementation
of direct radial matching with the same spectral reference gives
$\max_j\delta_C^j=3.40\times10^{-8}$, compared with
$7.83\times10^{-8}$ in the table.

The largest $\delta_C^j$ is $1.37\times10^{-5}$ for the $g_{\rm o}$
second overtone at $(\bar g,\eta)=(5,0.1)$. Both
Table~\ref{tab:independentverif} and the waveform calculation
use $N_c=96$ for this mode. In a separate convergence test we
increase $N_c$ to 160, refine the horizon data, and extract the
direct residue by contour integration around the pole in the
frequency plane. The difference falls to $8.69\times10^{-10}$.

At $(\bar g,\eta)=(5,0.4)$, increasing $N_c$ from 64 to 96 changes
the second-overtone excitation matrices at $X_o=40$ by less than
$1.14\times10^{-7}$ in relative Frobenius norm for the pulses in
Table~\ref{tab:raw_wave_errors}. Increasing the source quadrature
from 120 to 240 nodes changes the matrices by at most
$1.20\times10^{-11}$.

On the same background, the two calculations of
$\mathcal H_{\alpha j}$ [Eq.~\eqref{eq:asymptotic-metric-coefficients}]
agree to $3.72\times10^{-8}$ in relative Frobenius norm over both
parities and all 15 modes. Both give the same three energy ratios
in Fig.~\ref{fig:asymptoticinterference}(a) to the precision
quoted in Sec.~\ref{sec:asymptoticinterference}.

\textit{Modes near the imaginary axis.}---
At $Q/M=0.6$ and $\eta=0.1$ we follow the growing root of
Eq.~\eqref{eq:spectralqep} from $\Omega\simeq0.06720i$ at
$\bar g=10$ to $0.000555i$ at $\bar g=8.64$. At zero frequency
the equation reduces to $\mathsf L_0\bm u=0$. Locating the sign
change of $\det\mathsf L_0$ gives $\bar g\simeq8.631$ at
$N_c=32,48,64$. At $\eta=0.95$ and $1$, we find no sign change
on the grid $0\leq\bar g\leq5$ with spacing $0.05$ at any of
these resolutions. This does not exclude zeros between grid points.

For each of the 16 backgrounds in Table~\ref{tab:energyfractions},
we solve Eq.~\eqref{eq:spectralqep} at $N_c=64,80,96$ and search
all finite eigenvalues with $|\Omega|<2$. None has
$\operatorname{Im}\Omega>10^{-7}$. To look for weakly damped poles
on the imaginary axis, we select candidates with
$|\operatorname{Re}\Omega|<10^{-6}$ and
$-0.1<\operatorname{Im}\Omega<0$ at $N_c=64$. No candidate
is reproduced within $10^{-5}$ in $\Omega$ at both 80 and 96 nodes.
Discretization of the branch cut can give such moving eigenvalues
\cite{Besson:2025Keldysh}. This test therefore identifies no
isolated slowly damped pole. These finite searches do not establish
stability of the full spectrum.

\textit{Electric benchmark.}---
For the three-field RN benchmark (Sec.~\ref{sec:electric}), the
reference frequencies come from the matrix continued
fraction~\cite{Takahashi:2025resonance}. For all nine modes the
frequencies agree to within $10^{-13}$ in $M\omega$ at truncation
depths of 400 and 1600. Varying the endpoints, matching radius, series orders,
and integration tolerance changes the excitation matrices by at most
$2.6\times10^{-12}$ in relative Frobenius norm. Direct matching
with $N_f=3$ in Eq.~\eqref{eq:fullmatching} gives
$\delta_C^j\leq1.24\times10^{-9}$ relative to the excitation
matrices computed with the continued-fraction frequencies and
the three-field residues of Appendix~\ref{app:residuecalculation}.

\subsection{Convergence of time-domain waveforms and radiated energies}
\label{app:tdaccuracy}

We first check whether grid errors in the TD solution of
Eq.~\eqref{eq:timeevolution} can account for its difference from
the QNM sum~\eqref{eq:reconstruction}. Because the axion-induced even signal
vanishes as $\eta\to0$, we also check its leading coefficient
$f_1$ against the driven RN solution. Finally, we test the
energies separately because differentiation and extrapolation
can amplify waveform errors.

\textit{Finite-radius waveforms.}---
For a fixed pulse and observer, we compare TD waveforms on
two grids. On the finer grid both the spatial grid spacing
and the time step are half their values on the coarser grid
(Sec.~\ref{sec:waveformerrors}). We use the finer grid as reference
in the relative norm defined after Eq.~\eqref{eq:error}.
In the electric benchmark the largest change among the three fields
is below $3.5\times10^{-8}$ over $120\leq T\leq200$
($\Delta X_e=0.05,0.025$) and is $2.1\times10^{-7}$ over
$400\leq T\leq500$ ($\Delta X_e=0.1,0.05$).

For $(\bar g,\eta)=(5,0.4)$ we repeat the five evolutions
of Table~\ref{tab:input_errors} with $(\Delta X,\Delta T)=(0.1,0.04)$
and $(0.05,0.02)$. At $X_o=40$, the largest relative change in
either gravitational master field over $0\leq\tau\leq50$
($50\leq T\leq100$) is below $2.7\times10^{-7}$.
For the axion pulse over $10\leq\tau\leq30$, the change in
$(H_e,H_o)$ is below $3\times10^{-7}$, much smaller than the
$1.31\%$ error of the $N_o=2$ reconstruction
(Sec.~\ref{sec:ringdownwindow}).

\textit{First-order response to magnetic charge.}---
To estimate $f_1$ from full five-field evolutions, we extrapolate
$H_{\rm sc}(\tau;\eta)=H_e^\infty(\tau;\eta)/\eta$ to $\eta=0$ using
$\eta=\delta$ and $2\delta$, with $\delta=0.00625$.
For solutions analytic in $\eta$, Eq.~\eqref{eq:magprojection} and the symmetry
in Appendix~\ref{app:chargereversal} give the expansion at fixed $\tau$,
$H_{\rm sc}(\tau;\eta)=f_1(\tau)+s_2(\tau)\eta^2+O(\eta^4)$.
The leading correction $s_2(\tau)\eta^2$ is four times as large at $2\delta$ as at $\delta$.
It cancels in $[4H_{\rm sc}(\tau;\delta)-H_{\rm sc}(\tau;2\delta)]/3$,
which estimates $f_1(\tau)$ with an $O(\delta^4)$ truncation error.

Independently, we solve Eq.~\eqref{eq:forcedeven} on the electric
RN background for the same axion pulse. Substituting the resulting
$(\psi_2^{(1)})^\infty$ into Eq.~\eqref{eq:magprojection} gives
the RN prediction for $f_1$.
To check the linear response in Fig.~\ref{fig:forcedmagnetic}(a),
we compare the five-field estimate at $(\Delta X,\Delta T)=(0.1,0.04)$
with the RN prediction at $(0.05,0.02)$. They differ by
$2.5\times10^{-6}$ in relative norm over 101 equally spaced
times in $10\leq\tau\leq30$.

For Eq.~\eqref{eq:magmix} we combine centered differences at
$\Delta\eta=0.01$ and $0.005$, with weights $-1/3$ and $4/3$,
respectively. Halving both steps changes $f_1$
by $1.5\times10^{-8}$ in relative norm.

To check the two values of $p_{\rm eff}$ in
Sec.~\ref{sec:first-order-magnetic}, we recompute
$\mathrm{err}_H$ at $\eta=0.0125,0.025,0.05$.
In this test, we use the same grid and extrapolation for the
five-field and driven RN solutions. The reference calculation uses
$(\Delta X,\Delta T)=(0.1,0.04)$ and a quadratic fit in $M/r_o$
at $X_o=120,160,200,240$.
We use $\Delta X=0.05$ or $\Delta T=0.02$ in separate runs
and then combine both refinements.
On the reference grid we also try a quadratic fit including
$X_o=80$ and cubic fits using the outermost four or all six radii
$X_o=40,80,\ldots,240$.

At $\eta=0.0125$ we compare the residual waveform
$\Delta H_{\rm sc}=H_{\rm sc}-f_1$ in each test with the
reference residual, using the same 2001 times as in
Eq.~\eqref{eq:forced-wave-error}. We find
$\|\Delta H_{\rm sc}^{\rm test}-\Delta H_{\rm sc}^{\rm ref}\|/
\|\Delta H_{\rm sc}^{\rm ref}\|<6.1\times10^{-5}$.
For $\mathrm{err}_H(0.0125)$ [Eq.~\eqref{eq:forced-wave-error}], the absolute change
is below $5.5\times10^{-9}$ and the change relative to its reference value is below $10^{-5}$.
The absolute changes in $p_{\rm eff}(0.0125)$ and $p_{\rm eff}(0.025)$
[Eq.~\eqref{eq:magnetic-effective-power}] are both below $2.5\times10^{-7}$.

\textit{Radiated energies.}---
At $(\bar g,\eta)=(5,0.4)$, the $N_o=2$ QNM energy over
$\mathcal T=[10,30]$ is $0.63\%$ below the TD estimate
[Fig.~\ref{fig:asymptoticinterference}(a)]. To test how sensitive
this difference is to the extrapolation to infinity, we hold the
QNM energy in Eq.~\eqref{eq:coherentenergy} fixed and vary only
the TD extrapolation.

In Sec.~\ref{sec:asymptoticinterference}, Eq.~\eqref{eq:energyresidual}
requires the metric waveform derivatives at null infinity.
We therefore extrapolate the TD derivatives at each $\tau$
before integrating the flux~\eqref{eq:GWflux}. We fit cubic
splines to the extrapolated derivatives and integrate the
squared splines by four-point Gauss--Legendre quadrature on
each interval of width $\Delta\tau=0.1$. We integrate the products
of QNM waveform derivatives analytically and evaluate the inner
products in Eq.~\eqref{eq:energy-inner-product} by Simpson's rule
with $\Delta\tau=0.01$.

Of the six radii $X_o=40,80,120,160,200,240$, we use the
outermost 3--5 for linear fits in $M/r_o$, 3--6 for quadratic
fits, and 4--6 for cubic fits. The ten fits give
$0.98999\leq E_{\rm QNM}^\infty/E_{\rm TD}^\infty\leq0.99376$.
The linear fits serve as a sensitivity check. Restricting the
comparison to quadratic and cubic fits gives ratios of
$0.99356$--$0.99376$, a spread of only $0.020$ percentage points
in the energy deficit.

In Fig.~\ref{fig:radiation} and Table~\ref{tab:energyfractions}
we extrapolate the efficiencies after integrating at each radius
[Eq.~\eqref{eq:fractions}]. For all 16 backgrounds we use
$-72\leq X\leq345$ and $(\Delta X,\Delta T)=(0.1,0.04)$.
We obtain $\partial_T H_e$ and $\partial_T H_o$ directly from
the evolved field velocities using Eqs.~\eqref{eq:metricdetectors}
and~\eqref{eq:metricdetectorsodd}. At each radius we apply
Simpson's rule to the flux at every time step, including both
$T=0$ and $T=T_{\rm cut}$. Omitting the final sample at each
radius leaves all entries in Table~\ref{tab:energyfractions}
unchanged at the precision shown.

To check for growth during the flux integration, we monitor
$(H_e,H_o)$ at $X_o=40,80,120$ through $T_{\rm cut}$. We take
the square root of the time average of $H_e^2+H_o^2$ over each
of four successive intervals of length 20 in $0\leq\tau\leq80$.
This amplitude decreases from one interval to the next at
all three radii on each of the 16 backgrounds. Over $60\leq\tau\leq80$ it is less than $20\%$ of its
value over $40\leq\tau\leq60$. The test probes only modes excited
by this pulse and visible in the metric waveforms.

Reducing $\Delta X$ and $\Delta T$ together by a factor of two
changes $f_e$ by less
than $1.7\times10^{-8}$ in absolute terms. Replacing the three
extraction radii $X_o=40,80,120$ by $X_o=120,160,200,240$
in the quadratic fit changes $f_e$ by less than $7.9\times10^{-6}$. Extending the
cutoff from $\tau=80$ to $100$ at the original radii changes
$f_e$ by less than $1.8\times10^{-6}$.

Equal fractional changes in both efficiencies cancel in $f_e$.
We therefore also compare the individual efficiencies at the two
cutoffs. For the six backgrounds in Table~\ref{tab:backgrounds}
the relative change in each nonzero $\epsilon_e$ or $\epsilon_o$
is below $1.2\times10^{-5}$. Over all 16 points in
Fig.~\ref{fig:radiation} the maximum is $4.05\times10^{-5}$
for $\epsilon_o$ at $(\bar g,\eta)=(5,0.6)$.
At $(\bar g,\eta)=(5,0.4)$,
a separate fit to the four outer radii through $\tau=100$ gives
$\epsilon_e=0.635\%$ and $\epsilon_o=0.116\%$, consistent with the table.

For the first-order response at $\bar g=5$
(Sec.~\ref{sec:first-order-magnetic}), we use cubic splines to
interpolate $\partial_T H_e^{(1)}$ at each radius to a common
grid with $\Delta\tau=0.01$ over $\mathcal T$. We extrapolate
to infinity to obtain $\partial_\tau f_1$ and use Simpson's rule
to integrate $(\partial_\tau f_1)^2$ in Eq.~\eqref{eq:magc2}.
Quadratic fits to the outermost four or five radii and cubic fits
to the outermost four or six give
$0.0373162\leq c_2(\mathcal T)\leq0.0373201$.
For $c_2^{(80)}$ [Eq.~\eqref{eq:totalconversionexpansion}], we
apply Simpson's rule at each radius through the last sample
with $T\leq T_{\rm cut}$ before extrapolating. A linear fit to
$X_o=80,120$ gives $0.0605851$ and a quadratic fit to
$X_o=40,80,120$ gives $0.0605637$.
Reducing $\Delta X$ from $0.1$ to $0.05$ changes $c_2(\mathcal T)$ and
$c_2^{(80)}$ by $4.1\times10^{-8}$ and $5.3\times10^{-9}$, respectively,
in absolute terms. For both coefficients, the choice of extrapolation
has a larger effect than grid refinement.

\section{Charge reversal and the response to a small magnetic charge}
\label{app:paritycovariance}

We show why the even gravitational response to an axion pulse
vanishes at both endpoints of the range in Fig.~\ref{fig:radiation},
the electric ($\eta=0$) and magnetic ($\eta=1$) RN solutions.
Charge reversal fixes the allowed powers of $\eta$ in the
waveforms [Eqs.~\eqref{eq:magfieldexpansion} and~\eqref{eq:magprojection}],
the interference terms [Eq.~\eqref{eq:familypairenergy}], and
the efficiencies [Eq.~\eqref{eq:totalconversionexpansion}]. We then
derive the background variations that source the driven RN
equation~\eqref{eq:forcedeven} through Eq.~\eqref{eq:magmix}.

\subsection{Parity selection under charge reversal}
\label{app:chargereversal}

We compare backgrounds at $\eta$ and $-\eta$ on the RN-connected
branch of Sec.~\ref{sec:ematheory}, keeping $Q/M$, $\bar g$, and
$r_h$ fixed, with $q_E>0$, $N(\infty)=1$, and $\phi(\infty)=0$.
Spatial parity reverses $q_M$ and the pseudoscalar $\phi$ while
leaving $q_E$ unchanged. In Eqs.~\eqref{eq:backgroundelectric}--\eqref{eq:backgroundh},
$q_M\phi$, $B^2$, and $\phi'^2$ are unchanged, while both sides
of Eq.~\eqref{eq:backgroundsystem} change sign. Thus $B$ and $\phi$
are odd in $\eta$, whereas $E$, $N$, $h$, and $M$ are even.
With $Q/M$ fixed, $Q$ is also even.
For a background with magnetic fraction $\eta$, we denote the
areal radius $r(X)$ introduced after Eq.~\eqref{eq:timeevolution}
by $r_\eta(X)$. Since $h$, $N$, and $M$ are even in $\eta$,
the map $X(r)=r_*(r)/M$ with $X(3M)=0$
[Eq.~\eqref{eq:coordinates}] is unchanged under magnetic-charge
reversal. Its inverse therefore satisfies $r_{-\eta}(X)=r_\eta(X)$.

To relate the perturbations on these backgrounds, we remove the
common harmonic factor $(-1)^\ell$ from the parity transformation.
In Eq.~\eqref{eq:fixedfields}, $\psi_1$ and $\psi_2$ retain their
signs, while the axion and the two odd fields change sign. Thus
parity acts on the fields through
\begin{equation}
 P=\operatorname{diag}(1,1,-1,-1,-1),\qquad P^2=\mathbf{1}_5.
 \label{eq:paritymatrix}
\end{equation}
Invariance of the quadratic action gives
$\widehat K_{-\eta}=P\widehat K_\eta P$, and likewise for
$\widehat G$, $\widehat C$, and $\widehat M$. Since $M$ and
$r_\eta(X)$ are even, the matrices in Eq.~\eqref{eq:timeevolution}
transform in the same way at fixed $(T,X)$. Hence the diagonal
blocks in Eq.~\eqref{eq:magmatrixblocks} are even in $\eta$ and
the off-diagonal blocks are odd.

For the same axion pulse ($b=3$) at $\pm\eta$, we fix $X_s$,
$\sigma$, the pulse sign, and $\widehat E$. The amplitude in
Eq.~\eqref{eq:amplitudes} is unchanged because $(K_*)_{33}$ is
even. Parity reverses the axion velocity. By linearity we can
reverse the sign of the entire transformed solution to restore
the prescribed pulse,
$-P\bm p_3=\bm p_3$. Thus $-P\bm\psi(T,X;\eta)$ solves the
equations at $-\eta$ with the same initial data. Uniqueness gives
\begin{equation}
 \bm\psi(T,X;-\eta)=-P\bm\psi(T,X;\eta).
 \label{eq:magIVP}
\end{equation}
Hence $\bm\psi_e$ is odd in $\eta$ and $\bm\psi_o$ is even,
giving Eq.~\eqref{eq:magfieldexpansion} for solutions analytic
near $\eta=0$. The metric projections in
Eqs.~\eqref{eq:metricdetectors} and~\eqref{eq:metricdetectorsodd}
have coefficients even in $\eta$. At fixed $(T,X)$ or at null
infinity with $\tau$ held fixed, we therefore have
\begin{equation}
 H_e(-\eta)=-H_e(\eta),\qquad H_o(-\eta)=H_o(\eta).
 \label{eq:parityresponse}
\end{equation}
Expanding about $\eta=0$ gives $H_e^\infty=\eta f_1+O(\eta^3)$ [Eq.~\eqref{eq:magprojection}]
and $H_o^\infty=H_o^\infty(0)+O(\eta^2)$. Since the flux is
quadratic in the time derivatives and $E^{(2)}=\widehat E/M$ is
even, the efficiencies have the expansions in
Eq.~\eqref{eq:totalconversionexpansion}.

To reverse $q_E$ alone, we combine charge conjugation
$A_\mu\to-A_\mu$ with spatial parity. This maps
$(q_E,q_M,\phi)$ to $(-q_E,q_M,-\phi)$ and leaves the metric
unchanged. In Eq.~\eqref{eq:fixedfields} the two electromagnetic
variables acquire an extra minus sign relative to $P$, giving
$P_E=\operatorname{diag}(-1,1,-1,-1,1)$. Restoring the sign of
the axion pulse as in Eq.~\eqref{eq:magIVP} gives
\begin{equation}\label{eq:electricchargereversal}
 \bm\psi(-q_E,q_M)=-P_E\bm\psi(q_E,q_M).
\end{equation}
The coefficient $4hr/[L\Lambda_g(r-r_h)]$ in
Eq.~\eqref{eq:metricdetectors} depends only on the geometry and $L$.
It is unchanged, so $H_e$ changes sign with $\psi_2$.
In Eq.~\eqref{eq:metricdetectorsodd}, $\psi_4$ is unchanged and
both $E$ and $\psi_5$ change sign, leaving $E\psi_5$ invariant.
Hence $H_e$ is odd in each charge and $H_o$ is even in each. On a smooth branch
$H_e$ has a factor $q_Eq_M$, or $\eta\sqrt{1-\eta^2}$ at fixed
$Q/M$, times a function even in both charges. Symmetry does
not determine the shape of that function.

On the purely magnetic RN solution $q_E=E=\phi=0$. Direct
substitution in $\widehat K,\widehat G,\widehat C,\widehat M$
makes every entry connecting $\{1,3,4\}$ to $\{2,5\}$ vanish.
An axion pulse then leaves $\psi_2=\psi_5=0$, confirming the
absence of even gravitational radiation at $\eta=1$.

To determine how the interference between the $g_{\rm o}$ and
$e_{\rm o}$ families in Fig.~\ref{fig:asymptoticinterference}(c)
depends on $\eta$ near RN, we first consider how each pole
contribution transforms under magnetic-charge reversal.
Since $\mathcal E_\omega(-\eta)=P\mathcal E_\omega(\eta)P$
and the radial boundary conditions are unchanged,
Eq.~\eqref{eq:actiongreen} implies
\begin{equation}
 G_E(r,r';\omega;-\eta)=P G_E(r,r';\omega;\eta)P .
 \label{eq:radialgreencov}
\end{equation}
Multiplication on the left and right by $P$ preserves the poles
because $P$ is invertible and independent of $\omega$.
For an isolated, nondegenerate mode continued from RN, the pole
near its RN frequency is unique. Comparing the pole positions
and the coefficients of $(\omega-\omega_j)^{-1}$ in
Eq.~\eqref{eq:radialgreencov} gives $\omega_j(-\eta)=\omega_j(\eta)$
and $\mathcal R_j(-\eta)=P\mathcal R_j(\eta)P$.
The source $\bm S_3$ for the axion pulse ($b=3$) in
Eq.~\eqref{eq:initialdatasource} obeys $\bm S_3(-\eta)=-P\bm S_3(\eta)$.
Since $P^2=\mathbf{1}_5$, the product $\mathcal R_j\bm S_3$ in
Eq.~\eqref{eq:singlepoleresponse} transforms with $-P$.
Thus the parity relation~\eqref{eq:parityresponse} holds for
each such pole contribution separately.
For the $g_{\rm o}$ and $e_{\rm o}$ branches
analytic near RN, both even-parity waveform derivatives are
$O(\eta)$. Their product in Eq.~\eqref{eq:familypairenergy} gives
$E_{g_{\rm o}e_{\rm o}}^{\rm cross,e}=O(\eta^2)$, while the odd
cross energy changes from its RN value by $O(\eta^2)$.

\subsection{First variations of the magnetic and axion fields}
\label{app:rnvariation}

Charge reversal allows a term linear in $\eta$ in $H_e^\infty$
but leaves its coefficient $f_1$ undetermined. To identify the source of $f_1$,
we compute the background derivatives entering $\mathcal V_{eo}$
in Eq.~\eqref{eq:magmix} on the purely electric RN solution
($\eta=0$). Of the background fields $h,N,E,B,\phi$, only $B$ and $\phi$
vary at linear order in $\eta$. Since $r_\eta(X)$ is even, differentiation at fixed $X$ or fixed
$r$ gives the same first variations at $\eta=0$.

We write $q_0=q_E|_{\eta=0}>0$ and
$\phi_1(r)=[\partial_\eta\phi]_0$. Equations~\eqref{eq:backgroundelectric}
and~\eqref{eq:parameters} give $B=\eta q_0/r^2+O(\eta^3)$.
Differentiating Eq.~\eqref{eq:backgroundsystem} with respect to
$\eta$ on RN, where $N=1$, $E=q_0/r^2$, and $r^2h=(r-r_+)(r-r_-)$,
we obtain
\begin{equation}
 \big[(r-r_+)(r-r_-)\phi_1'\big]'=gq_0^2/r^2 ,
 \label{eq:rnscalarode}
\end{equation}
where $r_+=r_h$ and $r_-$ are the outer and inner horizon radii,
respectively.
By regularity, the bracket in Eq.~\eqref{eq:rnscalarode} vanishes at $r_+$.
We integrate from $r_+$ to $r$ and use $q_0^2=2\Mp^2r_+r_-$
to obtain
\begin{equation}
 \phi_1'=\frac{gq_0^2(1/r_+-1/r)}{(r-r_+)(r-r_-)}
        =\frac{2g\Mp^2r_-}{r(r-r_-)} .
 \label{eq:rnscalargradient}
\end{equation}
The expansion of $B$ and the solution of
Eq.~\eqref{eq:rnscalargradient} with $\phi_1(\infty)=0$ give the
two first variations,
\begin{equation}
 \begin{aligned}
 [\partial_\eta B]_0&=\frac{q_0}{r^2},\\
 [\partial_\eta\phi]_0&=\phi_1(r)=2g\Mp^2\log(1-r_-/r).
 \end{aligned}
 \label{eq:rnscalarprofile}
\end{equation}
These variations and their radial derivatives determine
$\mathcal V_{eo}$ in Eq.~\eqref{eq:magmix}. Solving Eq.~\eqref{eq:forcedeven} with the source
$-\mathcal V_{eo}\bm\psi_o^{(0)}$ gives the first-order even
fields $\bm\psi_e^{(1)}$. Their gravitational component
$(\psi_2^{(1)})^\infty$ fixes $f_1$ through Eq.~\eqref{eq:magprojection}.

\FloatBarrier
\bibliographystyle{mybibstyle}
\bibliography{references}
\end{document}